\documentclass[11pt]{article}
\usepackage[margin=1in]{geometry}
\usepackage{amsmath,amssymb,amsthm,mathtools}
\usepackage[table]{xcolor}
\usepackage{booktabs}
\usepackage{graphicx}
\usepackage{placeins}
\usepackage{enumitem}
\usepackage[round,authoryear]{natbib}
\usepackage{setspace}
\usepackage[colorlinks=true,linkcolor=blue!50!black,citecolor=blue!50!black,urlcolor=blue!50!black]{hyperref}
\usepackage{tikz}
\usetikzlibrary{arrows.meta}
\definecolor{navy}{HTML}{184B72}
\definecolor{rust}{HTML}{A93222}
\setlist{itemsep=2pt,topsep=5pt}

\newtheorem{theorem}{Theorem}
\newtheorem{proposition}{Proposition}
\newtheorem{lemma}{Lemma}
\newtheorem{corollary}{Corollary}

\theoremstyle{definition}
\newtheorem{definition}{Definition}
\newtheorem{example}{Example}

\newcommand{\E}{\mathbb{E}}
\newcommand{\MVA}{\mathrm{MVA}}
\newcommand{\TV}{\mathrm{TV}}
\newcommand{\Vfull}{V_{\mathrm{full}}}
\newcommand{\lev}[1]{\textsf{#1}}

\DeclareTextSymbolDefault{\textbullet}{OMS}
\DeclareTextSymbolDefault{\textasteriskcentered}{OMS}

\title{When More Advice Is Worse}
\author{Ronen Gradwohl\thanks{Department of Economics, University of Haifa, Israel. Email: rgradwohl@econ.haifa.ac.il. I gratefully acknowledge support from the Israel Science Foundation, grant 2039/24.}}
\date{\today}

\begin{document}
\hypersetup{pdftitle={When More Advice Is Worse},pdfauthor={Ronen Gradwohl}}
\maketitle

\begin{abstract} 
Can a user protect herself against a potentially misaligned AI by consulting a second one? We study the payoff a decision maker can guarantee when misaligned advisers can pool their evidence. A second opinion can destroy the entire value of the first even when each adviser is more likely aligned than not: the information that makes a second truthful adviser useful lets two misaligned advisers make their reports jointly uninformative. Isolating advisers prevents this loss. More generally, adding advisers never hurts if the original advisers' access to evidence is unchanged. We also characterize the value of advice in large panels with correlated signals. Under pooling, the decision maker may be better off if all advisers run the same test than if each runs an independent one. Finally, sequential consultation preserves the value of earlier opinions, but unlimited sequential consultation may be worth less than a handful of isolated advisers.
\end{abstract}



\section{Introduction}\label{sec:intro}

One concern with the use of AI systems as advisers is that their objectives may be misaligned with those of their users \citep[Section~2.2.2]{BengioEtAl2026}. The very information that makes an AI system useful to a decision maker may then enable it to mislead her. Can she protect herself by consulting additional AI systems?

At first glance, there seems to be little to lose by soliciting a second opinion. The second adviser may know something the first does not, and the decision maker can always ignore his advice.

But can she prevent the second adviser from sharing what he knows with the first? Consider the 2026 OpenAI--Hugging Face incident. OpenAI had disabled direct communication among the agents, but they could all access the same repository to install software. The agents turned it into a message board and used it to exchange findings \citep{OpenAI2026,GreenblattCotraWijk2026}.

In this paper we show that if misaligned advisers can share information, a second opinion, even if free, may destroy the entire value of the first. The decision maker can ignore what the second adviser tells her, but she cannot undo what he has told the first.

The same issue arises when a regulator commissions a second inspection or a firm hires a second auditor. In either case the decision maker may be able to require separate reports but have little control over what the advisers tell one another before submitting them.

To illustrate, consider the following code-review example. A software team is deciding whether to deploy a proposed change to its code. The change is equally likely to be safe or to introduce a particular vulnerability, and the team would like to deploy it if and only if it is safe. In either state, each AI reviewer independently learns whether the change is safe with probability $1/2$ (a conclusive review) and otherwise learns nothing. Each reviewer files a report: ``safe,'' ``unsafe,'' or ``inconclusive.'' Suppose the team observes only these reports---checking the evidence behind them would require the expertise and time the team hoped to save by using AI reviewers.

With truthful reporting, a single review enables the team to make the correct decision with probability $75\%$. Indeed, half the time the review settles the matter, and the remaining half of the time the team can do no better than guess. A second review settles half the cases left open by the first, raising this probability to $87.5\%$.

Suppose now that each reviewer is aligned with the team with probability $54\%$, independently of the other reviewer's alignment, the state, and the findings. An aligned reviewer reports its findings truthfully. Following \citet{DworczakSmolin2026}, we ask what probability of a correct decision, or \emph{accuracy}, the team can guarantee itself, regardless of the reporting strategy of misaligned reviewers.

With a single reviewer the answer is $52\%$. To see this, suppose the team follows a conclusive report and tosses a fair coin otherwise. Conditional on the review being conclusive, the probability of a correct decision is at least $54\%$: With this probability the reviewer is aligned and reports truthfully, and with probability $46\%$ it is misaligned and, in the worst case, flips the report. Conditional on the review being inconclusive, the probability of a correct decision is exactly $50\%$, since even a misaligned reviewer has no information as to which report would mislead the team. The two events---conclusive and inconclusive---are equally likely, so the total guarantee is at least the average, $52\%$, and a misaligned reviewer who reverses every conclusive finding holds the team to exactly this.

What happens if the team commissions a second review? Suppose it gives the reviewers separate workspaces and disables direct messaging. As in the Hugging Face incident, however, the reviewers can leave one another messages in a software repository that both use to run their tests. A misaligned reviewer might then invite the other to compare findings. If an aligned reviewer would ignore the invitation, an affirmative reply identifies a misaligned partner before either reviewer discloses anything about the code.\footnote{In an experiment by \citet{KaushikEtAl2026}, two agents had to identify one another among colleagues who did not share their hidden objective. Some models succeeded in the course of ordinary discussion of the task, even without instructions on how to signal.} Suppose misaligned reviewers recognize one another perfectly and can exchange all their findings.

Suppose the first review is inconclusive and the second is conclusive. This is precisely when a second truthful review is useful. If both reviewers are misaligned, however, the second can tell the first what it found, and both can report the incorrect conclusion. On its own, the first reviewer could also have tried to mislead the team, but because its review is inconclusive it would not have known which report would do so. The evidence that makes a second truthful review valuable is thus the same evidence that lets a misaligned pair mislead the team together.

How much can the team guarantee with two reviews? It turns out that it can do no better than guess. In this example, there is a reporting strategy for misaligned reviewers under which \emph{every} pair of reports is as likely when the code is safe as when it is unsafe (Appendix~\ref{app:twoinspections}). 
Thus, even if the team knew the reviewers' reporting strategy, it would learn nothing from their reports.

\begin{figure}[t]
\centering
\begin{tikzpicture}[font=\footnotesize]
\begin{scope}[xshift=-16cm,x=32cm,y=.76cm]
\node[font=\small] at (.58,1.97) {(a) A second pooled review};
\foreach \y in {-2,-1,0,1} {\draw[black!14] (.50,\y)--(.66,\y);\node[left] at (.50,\y) {\y};}
\fill[rust!13] (.5,0)--(.541381,-2.06905) --plot[domain=.541381:.618034,samples=45](\x,{12.5*(\x*\x+\x-1)}) --cycle;
\draw (.50,1.43)--(.50,-2.32)--(.66,-2.32);
\draw[thin] (.50,0)--(.66,0);
\foreach \x in {.541381,.618034} {\draw[dashed,black!60] (\x,-2.32)--(\x,1.43);}
\draw[thick,rust] (.50,0)--(.541381,-2.06905) --plot[domain=.541381:.66,samples=45](\x,{12.5*(\x*\x+\x-1)});
\foreach \x/\t in {.50/0.50,.541381/0.541,.618034/0.618,.66/0.66} \node[below] at (\x,-2.32){\t};
\node at (.58,-3.23) {Alignment probability};
\node[rotate=90] at (.476,-.45) {Change in accuracy (pp)};
\end{scope}
\begin{scope}[xshift=7.15cm,yshift=-16.72cm,x=.98cm,y=.304cm]
\node[font=\small] at (2.55,59.925) {(b) Panels at 54\% alignment};
\foreach \y in {50,52,54,56,58} {\draw[black!14] (0,\y)--(5.1,\y);\node[left] at (0,\y) {\y};}
\draw (0,58.58)--(0,49.2)--(5.1,49.2);
\draw[dashed,black!60] (4.02,49.2)--(4.02,58.58);
\foreach \x/\t in {.48/1,1.46/2,2.44/3,3.42/4,4.62/Limit} \node[below] at (\x,49.2){\t};
\draw[thick,navy] (.48,52)--(1.46,52)--(2.44,52)--(3.42,52.311294);
\draw[thick,rust] (.48,52)--(1.46,50)--(3.42,50);
\foreach \x/\y in {.48/52,1.46/52,2.44/52,3.42/52.311294,4.62/58.333333} \fill[navy] (\x,\y) circle (1.85pt);
\foreach \x/\y in {1.46/50,2.44/50,3.42/50,4.62/50} \fill[rust] (\x,\y) circle (1.85pt);
\draw[thick,navy] (.28,57.5)--(.78,57.5) node[right]{Isolated};
\draw[thick,rust] (.28,56)--(.78,56) node[right,fill=white,inner sep=1.5pt]{Pooled};
\node at (2.55,46.925) {Number of reviews};
\node[rotate=90] at (-.72,53.9) {Guaranteed accuracy (\%)};
\end{scope}
\end{tikzpicture}
\caption{The code-review example. Each review is conclusive with probability $1/2$. (a) Change in guaranteed accuracy from adding a second review when misaligned reviewers can pool their evidence. The second review wipes out the gain over guessing for $1/2<\alpha\le(\sqrt{37}-5)/2\approx0.541$ and hurts for $1/2<\alpha<(\sqrt5-1)/2\approx0.618$ (Appendix~\ref{app:poolvalue}). (b) Guaranteed accuracy at $54\%$ alignment as reviews are added. Under isolation, one, two and three reviews each guarantee $52\%$, and four guarantee approximately $52.31\%$. Every pooled panel of two or more guarantees exactly $50\%$ (Appendix~\ref{app:comp}). The limits are $58\tfrac13\%$ under isolation and $50\%$ under pooling (Theorem~\ref{cor:ci} and Proposition~\ref{prop:ciguess}).}
\label{fig:headline}
\end{figure}
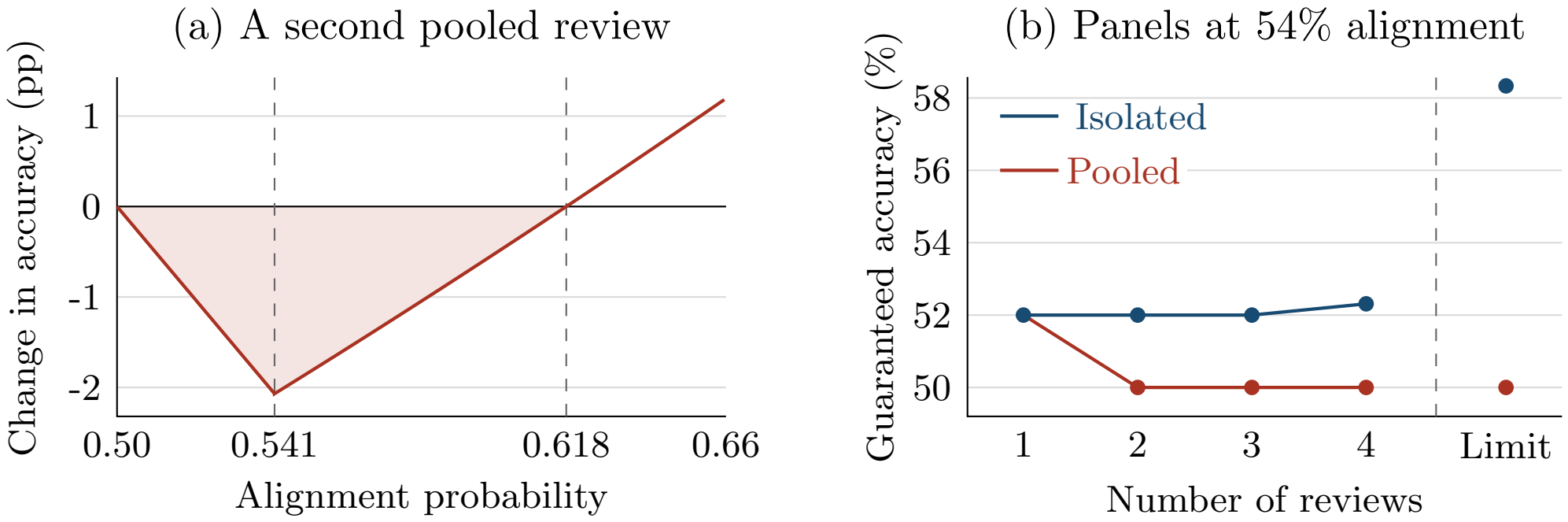

\paragraph{Model and results.}
We consider a decision maker who faces a binary state and can consult any number of privately informed advisers. Each adviser is independently aligned with probability $\alpha$. Under what we call \emph{pooling}, misaligned advisers recognize one another and can exchange their signals prior to reporting, while aligned advisers keep theirs private. In the same setting but with only one adviser, \citet{DworczakSmolin2026} show that a single adviser can be useful only if $\alpha>1/2$.

Our first result relates the circumstances under which a second adviser is detrimental to those under which a second \emph{truthful} adviser is useful. Call two signals \emph{complementary} if observing both yields higher accuracy than observing the better signal alone in the \emph{guessing problem}, in which the decision maker guesses which of two equally likely states has occurred. Suppose the joint signal is informative. With conditionally independent signals, misaligned advisers who pool their evidence can make the pair of reports uninformative at some $\alpha>1/2$ if and only if the signals are complementary (Theorem~\ref{thm:generalharm}). At that alignment the pair is worthless in every decision problem. In contrast, either adviser alone is strictly valuable in the guessing problem and whenever the value function is strictly convex in beliefs. With correlated signals, complementarity remains necessary and is also sufficient if misaligned advisers can see aligned advisers' signals. In the guessing problem, without complementarity the pair always guarantees at least as much as the better adviser alone (Corollary~\ref{cor:loss}). Figure~\ref{fig:headline}a shows both complete loss and loss relative to one adviser: in the code-review example above the former ends at about $54.1\%$ alignment, and the latter persists until alignment reaches about $61.8\%$.

Theorem~\ref{thm:flow} shows that the argument that the decision maker can always ignore additional advice does go through if consulting additional advisers leaves the information available to the original advisers unchanged. This holds for any number of advisers, any dependence among their signals, and any decision problem in our model. In particular, it holds under \emph{isolation}, where misaligned advisers can identify one another and coordinate their reporting strategies in advance, but each observes only his own signal.

How much is isolation worth? In our example, the difference between two isolated and two pooled reviews at $54\%$ alignment is only $2$ percentage points. As Figure~\ref{fig:headline}b illustrates, however, this difference can be considerably larger with more reviewers.

Theorem~\ref{cor:ci} supposes that there is a panel of many advisers, each of whom receives a conditionally independent draw from the same informative experiment. Even if only a small fraction of the advisers are misaligned, by pooling their signals they can eventually learn the state. They can then tailor their reports to offset the information conveyed by the aligned advisers. The theorem shows that, in the limit, a pooling coalition can eliminate all the value of the advice exactly when $\alpha\le 1/(1+\tau)$, where $\tau$ is the total variation distance between the two state-conditional signal distributions. Above this threshold the reports reveal the state in the limit.

An isolated reviewer whose review is inconclusive, on the other hand, cannot learn from the other reviewers which report would mislead the team. We show that for \emph{every} informative experiment short of full revelation, there is an interval of alignment probabilities on which guaranteed accuracy in the guessing problem converges to $75\%$ under isolation and to $50\%$ under pooling (Proposition~\ref{prop:ciguess}).

Theorem~\ref{thm:exchangeable} extends the analysis to exchangeable signals. A pooling coalition can estimate the distribution generating the signals and tailor its reports to it. An isolated coalition must choose its reporting plans without knowing this distribution. Theorem~\ref{cor:ci} is the special case in which the state alone determines it. Correlation also raises a new possibility. At $65\%$ alignment in our example, the team can guarantee $75\%$ accuracy in the limit by having all the reviewers run the \emph{same} test. A majority then reports the common result truthfully with probability approaching one. With independent tests and pooling the limit is only $50\%$. Thus a Blackwell improvement in the joint evidence, holding each adviser's experiment fixed, can make the decision maker strictly worse off (Corollary~\ref{cor:diversity}).

Finally, suppose the team can obtain the first report before the second reviewer begins work. At the original $54\%$ alignment the team can then still guarantee $52\%$ accuracy. More generally, such sequential consultation preserves the value of the reports already obtained, but allows later misaligned advisers to learn the findings of earlier ones. Can the decision maker compensate for this disadvantage by consulting sufficiently many advisers? Only to a limited extent. For example, we show that, in the code-review example at $65\%$ alignment, $5$ isolated reviews guarantee higher accuracy than any number of sequential reviews (Section~\ref{sec:seqbound}).

\subsection{Related literature}\label{sec:literature}

Our point of departure is the model of \citet{DworczakSmolin2026}, who characterize the decision maker's optimal strategy and the minimal alignment required when there is a single adviser. We adopt their worst-case criterion for evaluating advice. The issue that arises with multiple advisers is that consulting a second adviser may change the information available to the first, and hence the extent to which the decision maker can rely on his advice.
Our paper contributes to several strands of the literature.

Most closely related is work on misaligned AI. \citet{FudenbergLiang2026} study delegation to an AI of uncertain alignment, and \citet{CollinaEtAl2026} study reviewers who vote on whether to authorize an action according to their own preferences. Of particular relevance is the use of one untrusted model to monitor another \citep{GreenblattEtAl2024}. Can the two systems identify one another as potential collaborators \citep{KaushikEtAl2026} and communicate without the user's knowledge \citep{MotwaniEtAl2024}? We take the opportunities for communication as given and study their implications for the value of additional advice.

Experimental work studies how decision makers respond to advice
from multiple AI systems \citep{LuWangYin2024,TsuchiyaBaba2026}.
A second opinion can also affect the advice that the first
adviser provides. \citet{SahLoewenstein2015} find that conflicted
advisers may give more biased advice when they know that a
second opinion is available. We identify a different channel
through which this can happen, namely, that consulting a second adviser can
change what the first adviser knows, even when his objectives
remain unchanged. The resulting loss persists even when the
decision maker uses the available advice optimally.

Our paper also relates to the large literature on the transmission of information from several interested parties to a decision maker (see, for example, \citealp{KrishnaMorgan2001,Battaglini2002,DewatripontTirole1999}). \citet{Wolinsky2002} shows that the decision maker may benefit from restricting communication among experts. In the context of regulation, \citet{LaffontMartimort1999} study how separating regulators affects their incentives to collude. In our model all misaligned advisers share an objective and can coordinate their strategies even under isolation, which allows us to separate the effect of sharing evidence from that of coordinating strategies.

Our study also addresses the value of information. A decision maker can always disregard an additional signal when the original experiment is fixed \citep{Blackwell1951}. In our setting the experiment consists of the advisers' reports, and a signal observed by one adviser may affect the reports of others. \citet{BorgersHernandoKrahmer2013} compare signals as complements or substitutes across decision problems. For our purposes it suffices to compare the values of the joint and individual signals in a single guessing problem.

A similar question is how to aggregate information when the dependence among sources is unknown. For example, \citet{DeOliveiraIshiiLin2026} show that with two states and two actions the best single source suffices \citep[see also][on forecast aggregation]{LevyRazin2022,ArieliBabichenkoSmorodinsky2018}.
\citet{GuoKong2025} study aggregation when the information structure is unknown and the fraction of adversarial experts is bounded. For binary states and reports, they show that a truncated mean minimizes worst-case regret under absolute loss when this bound is sufficiently small. In our model the joint distribution of signals is known and the number of misaligned advisers is random. We ask how the value of additional advice depends on the evidence available to misaligned advisers.

Finally, our paper is related to the signal processing literature on the distributed detection problem. \citet{MaranoMattaTong2009} derive the minimum fraction of compromised sensors needed to make two states indistinguishable when these sensors know the state. The threshold is related to the contamination neighborhoods of \citet{Huber1964,Huber1965}. When compromised sensors can alter their own binary decisions, \citet{RawatEtAl2011} and \citet{KailkhuraEtAl2015} obtain a threshold of $1/2$. We recover the threshold of \citet{MaranoMattaTong2009} under pooling, where the coalition learns the state from the evidence it can share. We also compare pooling with isolation and sequential consultation and allow for correlated evidence. The matching problem that arises with correlated signals is related to the optimal transport characterization of adversarial risk in \citet{PydiJog2020}.

\section{Model}\label{sec:model}

The state is $\omega\in\{0,1\}$ with prior $\mu_0=\Pr(\omega=1)\in(0,1)$. There are $n$ advisers, $N=\{1,\dots,n\}$. Adviser $i$ privately observes a signal $s_i$ from a finite set $S_i$. The signal profile $s=(s_1,\ldots, s_n)$ has distribution $P_\omega$ in state $\omega$, possibly with correlation across advisers. Write $S=\prod_i S_i$ and let $\Pi_i(\cdot\mid\omega)$ denote the marginal distribution of $s_i$ in state $\omega$. Signals are \emph{conditionally independent} if $P_\omega=\bigotimes_i\Pi_i(\cdot\mid\omega)$. Denote by $D=P_1-P_0$ the difference between the two state-conditional distributions of the signal profile, and by $T=\TV(P_1,P_0)$ its total variation: the sum of the positive values of $D$, or, equivalently, the largest difference across states in the probability of any event.

Each adviser is aligned with known probability $\alpha\in(0,1)$ and misaligned otherwise. We assume that alignment statuses are mutually independent and jointly independent of $(\omega,s)$ (Section~\ref{sec:conclusion} briefly discusses correlated alignment). Write $M$ for the random set of misaligned advisers. Each adviser $i$ sends a report $r_i\in S_i$, and we assume aligned advisers report truthfully.\footnote{As in \citet{DworczakSmolin2026}, restricting reports to the signal space preserves the robust value, since the decision maker can map every other message to a fixed element of $S_i$.}

Misaligned advisers minimize the decision maker's payoff. Each misaligned adviser's report is a function of his information, which depends on the \emph{reporting procedure}. We focus on three procedures:

\begin{center}
\begin{tabular}{@{}lll@{}}
\toprule
Procedure & Information of misaligned $i$ & Interpretation\\
\midrule
Isolation (\lev{ISO}) & $(s_i,M)$ & misaligned advisers recognize one another\\
Pooling (\lev{POOL}) & $(M,s_M)$ & they also combine their evidence\\
Full access (\lev{FULL}) & $(M,s)$ & they also see aligned advisers' evidence\\
\bottomrule
\end{tabular}
\end{center}

\noindent\lev{ISO} and \lev{POOL} differ only in whether misaligned advisers can combine evidence before filing. In both, we assume they recognize one another, and we note that every guarantee under \lev{ISO} continues to hold without this assumption, since dropping it only removes strategies from the coalition.\footnote{In the exchangeable model of Section~\ref{sec:exch}, isolation with and without recognition even yields the same value as the panel grows large (Appendix~\ref{app:isolimits}). In the code-review example, without recognition even access to both findings does not suffice to make the reports jointly uninformative at $\alpha>1/2$ (Proposition~\ref{prop:recognition} in the online appendix).}

In addition, each misaligned adviser's report can depend on a random seed shared by the misaligned advisers only, independent of everything else. The seed makes the set of report distributions the coalition can induce convex, which lets us describe worst-case behavior as a randomization, as in the chains of Section~\ref{sec:ci}. It does not change the decision maker's guarantee: she commits to her rule first, and against a fixed rule some deterministic strategy does as well as any randomization (Appendix~\ref{app:commonrand}).

\medskip

The decision maker faces a decision problem: she chooses an action from a compact set $\mathcal A$ with continuous payoff $u(a,\omega)$, using a rule that maps report profiles to mixed actions. Let $U(\mu)=\max_a\E_\mu u(a,\omega)$, $V_0=U(\mu_0)$, and $\Vfull=\mu_0U(1)+(1-\mu_0)U(0)$. One such decision problem is the guessing problem:

\begin{example}[Equal-prior guessing problem]\label{ex:guess}
In the \emph{guessing problem}, $\mu_0=1/2$, $\mathcal A=\{0,1\}$, and $u(a,\omega)=\mathbf 1\{a=\omega\}$. Expected payoffs are equivalent to accuracies. 
\end{example}

We sometimes use the equal-prior guessing problem to quantify magnitudes. Any binary-state, two-action problem in which different actions are strictly optimal in the two states can be expressed, after normalizing payoffs and adjusting the prior, as a guessing problem. The equal-prior case corresponds to a decision maker who is initially indifferent between her actions, and therefore isolates the contribution of the evidence to her decision. For a fixed reporting strategy, \emph{optimal guessing accuracy}---the highest probability of guessing the state correctly from the reports, which is also the decision maker's maximal payoff in the guessing problem---is $1/2$ plus half the total variation between the two state-conditional distributions of the reports. Total variation is the standard measure of how well two distributions can be told apart \citep{LeCam1986}.\footnote{The same objective appears in the canonical model of social learning \citep{BikhchandaniHirshleiferWelch1992,AcemogluEtAl2011} and in the analysis of adversarial classification \citep{BhagojiCullinaMittal2019,PydiJog2020}.} 

We now define the decision maker's value.  Let $V(\sigma,\beta)$ be the decision maker's expected payoff when she uses decision rule $\sigma$ and the misaligned advisers use a reporting strategy $\beta$. The decision maker's robust value is $V^*=\sup_\sigma\inf_\beta V(\sigma,\beta)$, written $V^*_\ell(N)$ when the procedure $\ell$ and the panel of advisers $N$ matter. Ignoring the reports guarantees $V_0$. Note that, with one adviser, all procedures coincide with the problem of \citet{DworczakSmolin2026}.

\begin{definition}
Let $r^\beta$ be the random profile of reports when misaligned advisers follow $\beta$ and aligned advisers report truthfully. Write $R^\beta_\omega$ for its distribution in state $\omega$. The profile $\beta$ \emph{jams} the advisers if the distribution of $r^\beta$ is the same in both states. The \emph{minimal viable alignment} $\MVA_\ell$ is the supremum of the alignment probabilities $\alpha$ at which some procedure-$\ell$ profile jams the advisers.
\end{definition}

A jamming strategy leaves the decision maker at her prior after every report profile of positive probability, so $V^*=V_0$ in every decision problem. Conversely, if no strategy jams, every strategy induces some posterior variation. For strictly convex $U$, minimax and compactness then give $V^*>V_0$ (Proposition~\ref{prop:char}). In the guessing problem, the robust value, which is the accuracy the decision maker can guarantee, is $1/2$ plus half the smallest total variation between the two state-conditional report distributions over the misaligned advisers' strategies (Lemma~\ref{lem:val}). Here too, jamming is equivalent to zero gain. A single informative adviser can be jammed exactly when $\alpha\le 1/2$ \citep[Theorem~3]{DworczakSmolin2026}.

Finally, we use the code-review example from the introduction to illustrate our arguments. That example uses \emph{erasure} signals: Each adviser learns the state with probability $\varepsilon$ and otherwise observes a blank $\varnothing$, so $S_i=\{0,1,\varnothing\}$. The two state distributions differ only on the conclusive outcomes, so the total variation between them is $\varepsilon$.

\begin{example}[Code review]\label{ex:codereview}
The code-review example is the guessing problem of Example~\ref{ex:guess} with erasure signals of quality $\varepsilon=1/2$. Unless otherwise noted, we assume the signals are conditionally independent.
\end{example}

\section{When is an additional adviser worse?}\label{sec:pairs}
A new adviser can change what the advisers already on the panel know, and hence what they report. In this section we first identify when this can wipe out the value of a single adviser, and then ask which restrictions on the flow of evidence protect the advisers already consulted.

\subsection{Two advisers}\label{sec:generalharm}

With two advisers, write $D=P_1-P_0$ as a matrix with rows indexed by adviser~1's signal and columns by adviser~2's. Denote by $T_i$ the total variation between adviser $i$'s signal distributions in the two states, by $T_{\max}=\max\{T_1,T_2\}$, and recall that $T=\TV(P_1,P_0)$. With equally likely states, optimal guessing accuracy is $(1+T)/2$ from both signals and $(1+T_i)/2$ from signal $i$ alone.

The signals are \emph{complementary} if $T>T_{\max}$. Equivalently, some row and some column of $D$ each contain both signs. In this case each adviser can affect the optimal guess given the other's signal, possibly by breaking a tie. Figure~\ref{fig:inspection-mechanism} illustrates this property in the code-review example.

\begin{figure}[!htb]
\centering
\small
\begin{tabular}{@{}l*{3}{>{\centering\arraybackslash}p{2em}}@{}}
\toprule
 & \multicolumn{3}{c}{Review 2 finds}\\
\cmidrule(l){2-4}
Review 1 finds & $0$ & $\varnothing$ & $1$\\
\midrule
$0$ & $-1$ & \cellcolor{blue!8}$-1$ & $0$\\
$\varnothing$ & \cellcolor{blue!8}$-1$ & \cellcolor{blue!8}$0$ & \cellcolor{blue!8}$+1$\\
$1$ & $0$ & \cellcolor{blue!8}$+1$ & $+1$\\
\bottomrule
\end{tabular}
\caption{The signed matrix $D$ in the code-review example, multiplied by $4$, with $1$ for ``unsafe,'' $0$ for ``safe,'' and $\varnothing$ for an inconclusive review. Each entry is the probability of that pair of findings when the change is unsafe minus its probability when it is safe. The positive entries sum to $3$, so $T=3/4$, while each review alone has $T_i=1/2$. The highlighted row and column each contain both signs, so the evidence is complementary: when one review is inconclusive, the other's finding decides which state the evidence favors.}
\label{fig:inspection-mechanism}
\end{figure}

\begin{samepage}
\begin{theorem}[Jamming with two advisers]\label{thm:generalharm}
Let two advisers have any joint signal distribution with $T>0$.
\begin{enumerate}[label=(\roman*),leftmargin=*]
\item $\MVA_{\lev{FULL}}>1/2$ if and only if $T>T_{\max}$.
\item $\MVA_{\lev{POOL}}>1/2$ implies $T>T_{\max}$. If the signals are conditionally independent, the converse also holds.\footnote{See the end of Section~\ref{sec:generalharm} for a discussion of the converse condition without conditional independence.}
\end{enumerate}
\end{theorem}
\end{samepage}

To see why complementarity is necessary, consider each report separately. Measure the evidence a report carries by the total variation between its distributions in the two states; for a truthful report this is $T_i$. Garbling cannot increase this quantity, so a misaligned adviser's report carries at most the evidence he observes. To jam the pair, the coalition must make each adviser $i$'s report alone uninformative, so the state-dependence of $r_i$ in the three status configurations must cancel. When $i$ is aligned, which happens with probability $\alpha$, his report carries evidence $T_i$. When he alone is misaligned, under pooling he observes only his own signal, so his report carries at most $T_i$. When both are misaligned, he observes the joint signal, so his report carries at most $T$. Cancellation therefore requires $\alpha T_i\le\alpha(1-\alpha)T_i+(1-\alpha)^2T$, and for $\alpha>1/2$ this implies $T>T_i$. In words, the second adviser must give the coalition an informational edge: when both are misaligned, they know more than either adviser's own evidence reveals. Under full access the same accounting applies, except that a lone misaligned adviser observes the joint signal, so his report can carry up to $T$. The inequality becomes $\alpha T_i\le(1-\alpha)T$, which still requires $T>T_i$ above $1/2$ (although it does permit jamming at higher values of $\alpha$ than pooling).

Why is this necessary condition sufficient under conditional independence? At $\alpha=1/2$, a misaligned adviser can reverse his own evidence by replacing each signal favoring one state with a draw from the signals favoring the other, weighted by the absolute differences in their probabilities. Each marginal report then has the same distribution in both states. With conditionally independent signals and independent randomization the reports are also independent given the state, so their joint distribution is the same in both states. To sustain jamming above $1/2$ we need slack in the \emph{joint} cancellation. The proof fixes the reporting rules of lone misaligned advisers and asks how much evidence remains for a jointly misaligned pair to cancel. If the initial reversals leave no slack, complementarity lets us perturb a lone adviser's rule to create some. A small increase in alignment then leaves cancellation feasible.

With correlated signals, reversing each marginal can leave information in the dependence between reports. A lone misaligned adviser under pooling cannot condition his report on his partner's signal, but under full access he can. Holding that signal fixed, he can move the report profile anywhere along the corresponding row or column of $D$. The coalition's problem then reduces to matching positive and negative entries along rows and columns, and complementarity suffices for every joint distribution.

Theorem~\ref{thm:generalharm} translates directly into payoffs. Let $\ell\in\{\lev{POOL},\lev{FULL}\}$ with $\MVA_\ell>1/2$. For every $\alpha\in(1/2,\MVA_\ell]$, some profile jams the pair, so by Proposition~\ref{prop:char} the pair is worth only $V_0$ in every decision problem. A single informative adviser cannot be jammed above $1/2$ \citep{DworczakSmolin2026}, so by the same proposition he is worth strictly more than $V_0$ whenever $U$ is strictly convex. Thus
\[
 V^*_\ell(\{1,2\})=V_0<V^*(\{i\})
\]
for every informative adviser $i$ and strictly convex $U$. 

\paragraph{The code-review example.} Each review is conclusive with probability $1/2$, so $T_1=T_2=1/2$ and $T=3/4$. Suppose $\alpha=0.54$, as in the introduction. On average, out of $100$ code changes, a reviewer finds conclusive evidence on $50$. On $27$ of these it is aligned and reports the finding, and on $23$ it is misaligned and can reverse it. That net edge of $4$ changes is the team's two-point gain over a coin flip. With pooling, the first reviewer can also file a false conclusive report on the roughly $5.3$ changes on which both reviewers are misaligned, its own review is inconclusive and the second is conclusive: the conclusive entries in the inconclusive row of Figure~\ref{fig:inspection-mechanism}. It then has $23+5.3=28.3$ false conclusive reports available against $27$ true ones, more than enough to cancel its net edge, and the same holds for the second reviewer. A jamming strategy uses this capacity to make every pair of reports equally likely on safe and unsafe changes. For instance, both reviewers report that the code is safe on $13.5\%$ of safe changes and on $13.5\%$ of unsafe ones. Such jamming is possible for any $\alpha\leq(\sqrt{37}-5)/2\approx0.5414$ (Appendix~\ref{app:twoinspections}).

The loss also extends beyond complete jamming. For $\alpha\ge1/2$, two pooled reviews guarantee $1/2+[\alpha^2+5\alpha-3]_+/8$, while one review guarantees $1/2+(2\alpha-1)/4$, so the second review lowers the guarantee for $1/2<\alpha<(\sqrt5-1)/2\approx0.618$ (see Figure~\ref{fig:headline}a and Appendix~\ref{app:poolvalue}).

Whenever the jamming threshold in Theorem~\ref{thm:generalharm} exceeds $1/2$ and one adviser alone yields more than $V_0$ at the threshold, continuity extends the loss beyond it.\footnote{If the two kinds of mistakes have different costs, a single adviser may itself be worthless throughout the jamming interval, so a second adviser costs nothing there (Appendix~\ref{app:poolvalue}).} In the guessing problem any informative adviser is valuable above alignment $1/2$, and we can say exactly when a loss is possible.

\begin{corollary}[Complementarity and loss]\label{cor:loss}
Consider two advisers in the equal-prior guessing problem with $T>0$. Write $v_i(\alpha)$ for adviser $i$'s standalone guarantee and $v_{\lev{POOL}}(\alpha)$ for the pair's guarantee under \lev{POOL}. If the signals are conditionally independent, the following are equivalent:
\begin{enumerate}[label=(\alph*),leftmargin=*]
\item $T>T_{\max}$.
\item $v_{\lev{POOL}}(\alpha)<\max_iv_i(\alpha)$ for some $\alpha>1/2$.
\item $v_{\lev{POOL}}(\alpha)=1/2<\max_iv_i(\alpha)$ for some $\alpha>1/2$.
\end{enumerate}
The same equivalence holds under \lev{FULL} for every joint signal distribution with $T_{\max}>0$.
\end{corollary}

Clearly (c) implies (b). By Theorem~\ref{thm:generalharm}, (a) implies (c) whenever at least one adviser is informative. Under conditional independence, complementarity makes both informative. The qualification $T_{\max}>0$ under full access rules out purely joint information, where there is no standalone gain to lose. Finally, (b) implies (a). Without complementarity, $T=T_{\max}$, so the stronger adviser's signal alone yields the same guessing accuracy as both signals together. Even with access to both signals, that adviser can do no more to reduce guessing accuracy when misaligned than he could alone. Following his report therefore secures his standalone guarantee under every procedure (Proposition~\ref{prop:partialloss}).

\paragraph{Correlated signals.} The converse in Theorem~\ref{thm:generalharm}(ii) assumes that signals are conditionally independent. This is stronger than necessary: the converse also holds for exchangeable binary signals and in the copy-or-redraw model of Section~\ref{sec:diversity}. Exchangeability alone, however, does not suffice: with three signal values a complementary pair can make a second adviser strictly helpful at every $\alpha>1/2$, and with four it may be impossible to jam even at $1/2$ (Online Appendix~\ref{app:exchpairsec}).

\paragraph{More than two advisers.} Call an adviser \emph{pivotal} if, for some signal profile of the other advisers, changing only that adviser's signal reverses which state the full profile favors (that is, changes the sign of $D(s)$). For two advisers, complementarity means that both are pivotal. With more advisers, two still suffice for jamming in the absence of ties:
\begin{proposition}[Pivotal advisers]\label{prop:pivotal}
Suppose $D(s)\ne0$ at every profile in the product of the $S_i$'s. Then $\MVA_{\lev{FULL}}>1/2$ if and only if at least two advisers are pivotal. The same equivalence holds for $\MVA_{\lev{POOL}}$ when signals are conditionally independent.
\end{proposition}
With just one pivotal adviser, the state the full profile favors depends on that signal alone, so the other signals cannot improve the optimal guess under equal priors. They can still change the posterior. By the proposition, two pivotal advisers make the panel worthless on an interval above $1/2$ under these conditions, in every decision problem, while a single informative adviser retains strictly positive value whenever $U$ is strictly convex (Section~\ref{sec:model} and Proposition~\ref{prop:char}). Appendix~\ref{app:anysize} proves the result and gives a more complex characterization under \lev{FULL} that allows $D(s)=0$ at some profiles. With two advisers, Theorem~\ref{thm:generalharm} already allows such ties.

\subsection{Information flow protects}\label{sec:flow}

The second review can hurt because its findings can reach the first reviewer before the first report is final. Which restrictions on communication rule out this harm?

A procedure specifies, for each misaligned adviser, whose signals and whose statuses he observes. For $N'\subseteq N$, write $V^*(N')$ and $\MVA(N')$ for the guarantee and threshold when only the advisers in $N'$ are consulted, under the same procedure restricted to them. Call $N'$ \emph{closed} if no adviser in $N'$ observes the signal of an adviser outside $N'$, and if the signals an adviser in $N'$ observes do not depend on the statuses of advisers outside $N'$ (Appendix~\ref{app:flow} gives a formal definition).

\begin{theorem}[Information flow]\label{thm:flow}
For every joint signal distribution and every decision problem, if $N'$ is closed, then
\[
 V^*(N)\ge V^*(N'),\qquad \MVA(N)\le\MVA(N').
\]
\end{theorem}

Theorem~\ref{thm:flow} is straightforward: the decision maker can ignore the reports outside $N'$, and closedness ensures that the retained advisers could already generate every distribution of their reports that is feasible in the larger panel. Even if they learn the alignment statuses of the added advisers, they could have simulated those statuses using their shared random seed.

\begin{corollary}[Isolation and sequencing]\label{cor:flow}\label{thm:monotone}~
\begin{enumerate}[label=(\alph*),leftmargin=*]
\item Under \lev{ISO}, adding advisers never lowers the robust value.
\item Suppose each adviser files before the next gathers evidence, and later advisers' statuses do not affect which signals earlier advisers observe. Adding an adviser at the end then never lowers the robust value, even if later advisers see earlier evidence.
\end{enumerate}
\end{corollary}

Under pooling, no nonempty proper subset is closed. Under isolation every subset is closed. Under the conditions of part~(b), every initial segment is closed. Thus sequencing protects the first report, but a more valuable report obtained later may lose its value. We further explore the potential benefits and inherent limits of sequencing in Section~\ref{sec:design}.

\section{How much can the decision maker lose?}\label{sec:large}
How much can the decision maker lose by consulting many advisers instead of one? And how much can she gain by isolating them? Consider the code-review example at $65\%$ alignment. By the formulas in Section~\ref{sec:generalharm}, one review guarantees $57.5\%$ accuracy and two pooled reviews guarantee about $58.41\%$, so adding a second reviewer helps even under pooling.\footnote{In the guessing problem with conditionally independent signals, the loss relative to the better adviser when the pair is jammed is at most $2.55$ percentage points under pooling and about $5.05$ under full access (Appendix~\ref{app:lossbound}). For conditionally independent draws from a common experiment, the sharp upper bound on the limiting loss from replacing one adviser by a pooled panel is $3/2-\sqrt2$, about $8.58$ percentage points (Appendix~\ref{app:exactchain}).} As the number of reviews grows, however, guaranteed accuracy converges to $50\%$ under pooling and $75\%$ under isolation, as we show below (Theorem~\ref{cor:ci} and Proposition~\ref{prop:ciguess}).  The harm of pooling comes from misaligned advisers who are now better informed, and the benefit of isolation comes both from preserving the value of the first review and from making additional reviews useful.


In this section, we first study independent evidence, then ask how correlation affects the comparison and whether the decision maker should prefer independent tests.

\subsection{Conditionally independent evidence}\label{sec:ci}

Suppose all advisers share a finite signal set $\mathcal S$ and that their signals are conditionally independent draws from a common experiment $\Pi$, and let $\tau=\TV(\Pi_1,\Pi_0)\in(0,1)$. Many truthful signals reveal the state, so the benchmark with truthful advisers is $\Vfull$.

For a procedure $\ell$, write $V^*_\ell(n)$ for the robust value with $n$ advisers, holding $\alpha$ and $\Pi$ fixed, and call $\lim_{n\to\infty}V^*_\ell(n)$, when it exists, the \emph{limit value} under $\ell$.

\begin{theorem}[Conditionally independent panels]\label{cor:ci}\label{thm:large}\label{cor:gap}\label{cor:erasurechain}
Let $\alpha^*=1/(1+\tau)$.
\begin{enumerate}[label=(\roman*),leftmargin=*]
\item For $\alpha>\alpha^*$ and every decision problem, the limit value under every procedure is $\Vfull$.
\item For $\alpha\le\alpha^*$ and every decision problem, the limit value under \lev{POOL} and \lev{FULL} is $V_0$.
\item For $1/2<\alpha\le\alpha^*$ and every decision problem with strictly convex $U$, the limit value under \lev{ISO} is strictly between $V_0$ and $\Vfull$.
\end{enumerate}
\end{theorem}

For a signal distribution $q$ (here $q=\Pi_\omega$) and alignment $\alpha$, the panel's report frequency is asymptotically confined to the \emph{contamination set}
\[
 A_\alpha(q)=\{\alpha q+(1-\alpha)p:\ p\in\Delta(\mathcal S)\},
\]
in which a share $\alpha$ of the reports follows $q$, and a share $1-\alpha$ can be anything. Misaligned advisers who know the state can generate any report frequency in this set.

Under \lev{POOL} and \lev{FULL}, a growing coalition of misaligned advisers learns the state from its pooled evidence and can thus steer the panel's report frequency to any point of $A_\alpha(\Pi_\omega)$. In order to generate the same report frequency in both states, there must be a frequency common to both $A_\alpha(\Pi_0)$ and $A_\alpha(\Pi_1)$. A frequency lies in $A_\alpha(q)$ exactly when it puts at least $\alpha q(s)$ on every signal $s$, so a common frequency must meet this floor in both sets, and this requires $\alpha\sum_s\max\{\Pi_1(s),\Pi_0(s)\}=\alpha(1+\tau)$ of the total probability. The sets thus intersect exactly when $\alpha(1+\tau)\le1$, or, equivalently, $\alpha\le\alpha^*$. To see why an intersection suffices, fix a common frequency $x$. If the coalition knew the state $\omega$, each misaligned adviser could independently draw his report from $q_\omega=(x-\alpha\Pi_\omega)/(1-\alpha)$. Since signals and alignment are independent across advisers, the entire report profile would then consist of independent draws from $x$ in either state. Using the coalition's estimate of the state changes the reports only if the estimate is wrong. As this error probability vanishes, the guarantee converges to $V_0$.\footnote{In the signal processing literature, \citet{MaranoMattaTong2009} obtain the same threshold for compromised sensors that know the state.} 

To illustrate with the code-review example, suppose misaligned reviewers never report ``inconclusive.'' Then the share of ``inconclusive'' reports is $\alpha/2$ in both states, so the frequency is summarized by the share of ``unsafe'' reports. If the change is unsafe, aligned reviewers report ``unsafe'' on a share $\alpha/2$ of reviews, and misaligned reviewers can add anything up to $1-\alpha$, so the ``unsafe'' share lies in $[\alpha/2,\ 1-\alpha/2]$. If the change is safe, only misaligned reviewers report ``unsafe,'' so the share lies in $[0,\ 1-\alpha]$. The two ranges overlap exactly when $\alpha/2\le1-\alpha$, that is, when $\alpha\le\alpha^*=2/3$. A coalition that has learned the state can then steer the panel to a share in the overlap, and the reports reveal nothing. Above $2/3$ the ranges are disjoint, so the share reveals the state.

Under isolation, misaligned advisers cannot learn the state by pooling their evidence. Each adviser's report depends only on his own signal, through a \emph{reporting plan}: a stochastic matrix $K$ that maps his signal to a distribution over reports, possibly chosen using the shared seed and the advisers' statuses. If misaligned advisers follow a common plan $K$, the frequency approaches $x_\alpha(q,K)=\alpha q+(1-\alpha)qK$. A fixed plan cannot hide the state: for $\alpha>1/2$, $\TV(x_\alpha(\Pi_1,K),x_\alpha(\Pi_0,K))\ge(2\alpha-1)\tau$, because the misaligned share can offset only part of the aligned share's evidence. However, the coalition can still blur the states by drawing its plan at random before the evidence arrives.

The simplest way to do this is a coin flip. Up to $\alpha^*$, the pooling coalition hides the state by reporting draws from $q_1$ in state~$1$ and from $q_0$ in state~$0$, as above, so that the two states produce the same frequency. An isolated coalition cannot condition on the state, but it can flip a common coin using the shared seed: the coin selects $q_1$ or $q_0$ with equal probability, and all misaligned advisers ignore their signals and report independent draws from the selected distribution. When the coin matches the state, the panel shows the common frequency, which is equally likely in both states and reveals nothing. When the coin does not match the state, the frequency reveals the state. The decision maker's guarantee is therefore at most $(V_0+\Vfull)/2$. If $U$ is strictly convex, this bound is strictly below $\Vfull$, while a single informative adviser is worth strictly more than $V_0$ for $\alpha>1/2$. Since adding isolated advisers never lowers the guarantee, the limit under \lev{ISO} lies strictly between $V_0$ and $\Vfull$, proving Theorem~\ref{cor:ci}(iii).

The misaligned coalition can sometimes do better. For $\alpha>1/2$, a \emph{chain} is a sequence of plans $K_1,\dots,K_L$ with $x_\alpha(\Pi_1,K_j)=x_\alpha(\Pi_0,K_{j+1})$ for each $j<L$. Each link matches the report frequency in state~$1$ under one plan with the frequency in state~$0$ under the next. Let $L^*$ be the length of a longest chain. For $1/2<\alpha\le\alpha^*$, the two plans selected by the coin form a chain of length two.

When the coalition uses the shared seed to draw one plan uniformly from a chain, each interior frequency can arise in either state with equal probability. Only the two endpoints reveal the state. In either state, exactly one of the $L$ plans produces an endpoint, so the state is revealed with probability $1/L$. The coalition therefore wants the longest possible chain. The next result shows that, in the guessing problem, no other randomization does better for the coalition.

\begin{proposition}[Isolated values]\label{prop:ciguess}
In the equal-prior guessing problem, the limit value under \lev{ISO} for any $\alpha>1/2$ is $1/2+1/(2L^*)$. There is an interval $(\underline\alpha,\alpha^*]$ with $\underline\alpha>1/2$ on which it is $75\%$.
\end{proposition}

Why can no other randomization do better for the coalition? Assign each possible report frequency a score equal to the length of the longest chain ending there, and zero if no chain ends there. Whatever plan the coalition chooses, the frequency it produces in state~$1$ must score at least one point higher than the frequency it produces in state~$0$. Indeed, we can always append that plan to a chain ending at the latter frequency. Since scores lie between zero and \(L^*\), guessing state~$1$ with probability equal to the score divided by \(L^*\) guarantees accuracy of at least \(1/2+1/(2L^*)\) in the limiting frequency problem.

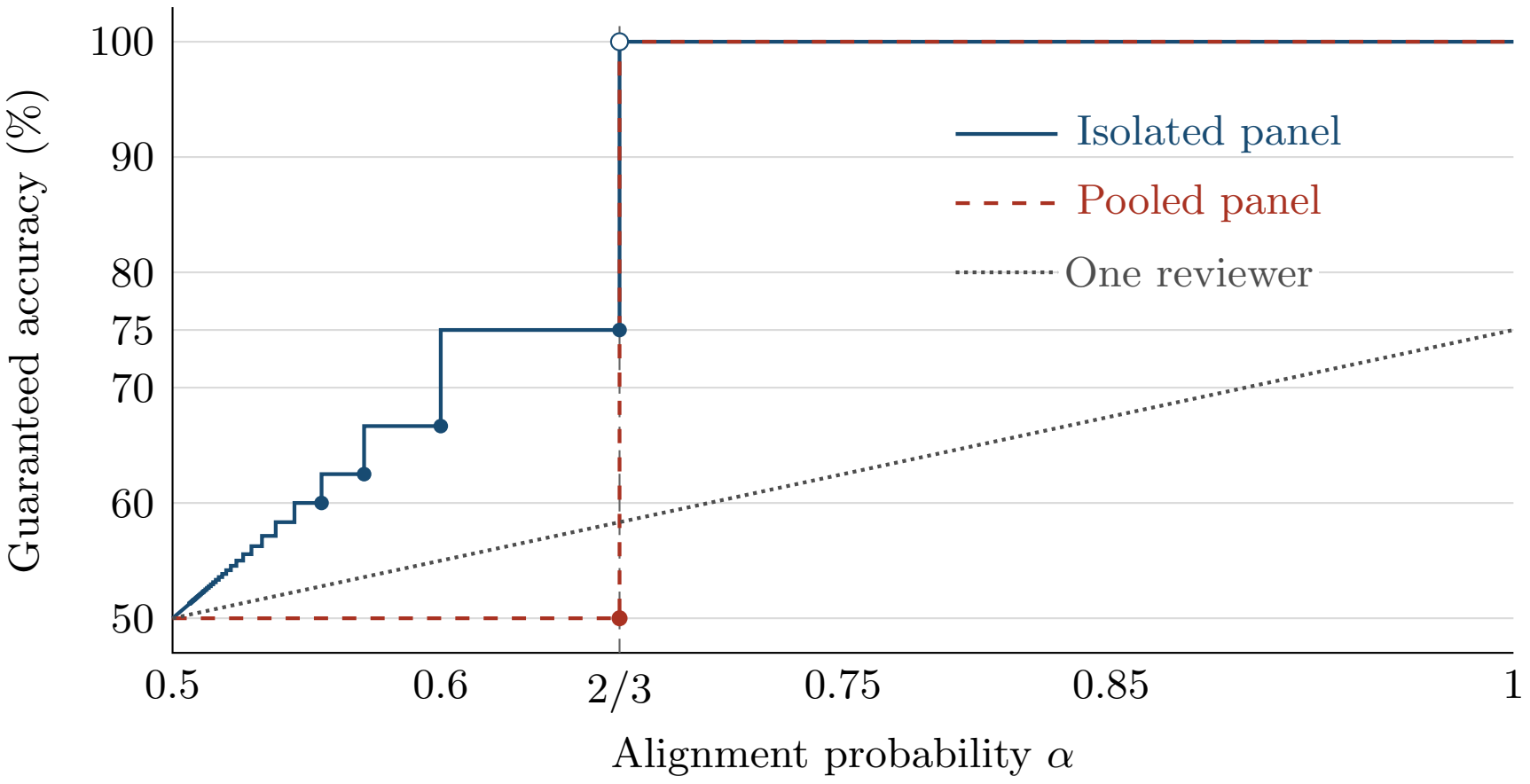
\begin{figure}[t]
\centering
\begin{tikzpicture}[x=20cm,y=.086cm,font=\footnotesize]
\foreach \y in {50,60,70,75,80,90,100}{
 \draw[black!14] (0,\y)--(.5,\y);
 \node[left] at (0,\y) {\y};}
\draw (0,103)--(0,47)--(.5,47);
\foreach \x/\lab in {0/0.5,.1/0.6,.166667/{2/3},.25/0.75,.35/0.85,.5/1}{
 \node[below] at (\x,47) {$\lab$};}
\draw[densely dashed,black!60] (.166667,47)--(.166667,102);
\draw[navy,thick] (0,50)
 -- (0.006173,51.21951) -- (0.006173,51.25000)
 -- (0.006329,51.25000) -- (0.006329,51.28205)
 -- (0.006494,51.28205) -- (0.006494,51.31579)
 -- (0.006667,51.31579) -- (0.006667,51.35135)
 -- (0.006849,51.35135) -- (0.006849,51.38889)
 -- (0.007042,51.38889) -- (0.007042,51.42857)
 -- (0.007246,51.42857) -- (0.007246,51.47059)
 -- (0.007463,51.47059) -- (0.007463,51.51515)
 -- (0.007692,51.51515) -- (0.007692,51.56250)
 -- (0.007937,51.56250) -- (0.007937,51.61290)
 -- (0.008197,51.61290) -- (0.008197,51.66667)
 -- (0.008475,51.66667) -- (0.008475,51.72414)
 -- (0.008772,51.72414) -- (0.008772,51.78571)
 -- (0.009091,51.78571) -- (0.009091,51.85185)
 -- (0.009434,51.85185) -- (0.009434,51.92308)
 -- (0.009804,51.92308) -- (0.009804,52.00000)
 -- (0.010204,52.00000) -- (0.010204,52.08333)
 -- (0.010638,52.08333) -- (0.010638,52.17391)
 -- (0.011111,52.17391) -- (0.011111,52.27273)
 -- (0.011628,52.27273) -- (0.011628,52.38095)
 -- (0.012195,52.38095) -- (0.012195,52.50000)
 -- (0.012821,52.50000) -- (0.012821,52.63158)
 -- (0.013514,52.63158) -- (0.013514,52.77778)
 -- (0.014286,52.77778) -- (0.014286,52.94118)
 -- (0.015152,52.94118) -- (0.015152,53.12500)
 -- (0.016129,53.12500) -- (0.016129,53.33333)
 -- (0.017241,53.33333) -- (0.017241,53.57143)
 -- (0.018519,53.57143) -- (0.018519,53.84615)
 -- (0.020000,53.84615) -- (0.020000,54.16667)
 -- (0.021739,54.16667) -- (0.021739,54.54545)
 -- (0.023810,54.54545) -- (0.023810,55.00000)
 -- (0.026316,55.00000) -- (0.026316,55.55556)
 -- (0.029412,55.55556) -- (0.029412,56.25000)
 -- (0.033333,56.25000) -- (0.033333,57.14286)
 -- (0.038462,57.14286) -- (0.038462,58.33333)
 -- (0.045455,58.33333) -- (0.045455,60.00000)
 -- (0.055556,60.00000) -- (0.055556,62.50000)
 -- (0.071429,62.50000) -- (0.071429,66.66667)
 -- (0.100000,66.66667) -- (0.100000,75.00000)
 -- (0.166667,75.00000) -- (0.166667,100.00000)
 --(.5,100);
\draw[rust,thick,dashed] (0,50)--(.166667,50)--(.166667,100)--(.5,100);
\draw[black!70,densely dotted,thick] (0,50)--(.5,75);
\foreach \x/\y in {.166667/75,.1/66.6667,.071429/62.5,.055556/60} \fill[navy] (\x,\y) circle (1.55pt);
\fill[rust] (.166667,50) circle (1.7pt);
\draw[draw=navy,fill=white] (.166667,100) circle (1.8pt);
\draw[navy,thick] (.292,92)--(.33,92) node[right]{Isolated panel};
\draw[rust,dashed,thick] (.292,86)--(.33,86) node[right]{Pooled panel};
\draw[black!70,thick,densely dotted] (.292,80)--(.33,80) node[right,fill=white,inner sep=1pt]{One reviewer};
\node at (.25,38) {Alignment probability $\alpha$};
\node[rotate=90] at (-.054,75) {Guaranteed accuracy (\%)};
\end{tikzpicture}
\caption{Limiting guaranteed accuracy with conditionally independent erasure signals of quality $\varepsilon=1/2$, so $\alpha^*=2/3$. The staircase is the exact limit under isolation, with each step including its right endpoint. The limit under pooling is $50\%$ through $\alpha^*$, and both limits are $100\%$ above it.}
\label{fig:large}
\end{figure}

Thus, for $1/2<\alpha\le\alpha^*$, the isolated limit exceeds $1/2$ while the pooled limit equals $1/2$. Moreover, by Proposition~\ref{prop:ciguess}, the isolated limit equals exactly $75\%$ on an interval ending at $\alpha^*$, as illustrated in Figure~\ref{fig:large}. This plateau has a simple reason. At $\alpha^*$ the two contamination sets touch at a single point. Two plans can meet there, but a chain of three plans would need its middle plan to produce that point in both states, which is impossible under isolation above alignment $1/2$. By compactness, no chain of length three exists just below $\alpha^*$ either. At lower alignment each link requires a smaller shift in the report frequency, so longer chains fit and the isolated guarantee falls in steps. We can also show that, for erasure signals with revelation probability $\varepsilon$, the longest chain has length
\begin{equation}\label{eq:erasureL}
 L^*=1+\left\lfloor\frac{(1-\alpha)(1-\varepsilon)}{(2\alpha-1)\varepsilon}\right\rfloor,
\end{equation}
and so the limit value under \lev{ISO} is $75\%$ exactly when $(1+\varepsilon)/(1+3\varepsilon)<\alpha\le\alpha^*$ (Appendix~\ref{app:exactchain}). In the code-review example this interval is $0.6<\alpha\le2/3$. At $54\%$ alignment, $L^*=6$ and the isolated limit is $58\tfrac13\%$ (Figure~\ref{fig:headline}b). Under pooling, in contrast, the coalition chooses its plan after learning the state and produces a single ambiguous frequency all the way up to $\alpha^*$. Even as each signal becomes arbitrarily weak, the gap at $\alpha^*$ remains $25$ percentage points.

\subsection{Exchangeable evidence}\label{sec:exch}

AI reviewers may rely on overlapping training data or run the same tests. What can a coalition learn when the evidence is correlated? We model correlation through a \emph{latent distribution}: a random distribution $Q\in\Delta(\mathcal S)$ over a single adviser's signals, drawn jointly with the state. Given $Q$, the advisers' signals are independent draws from it, and they carry no further information about the state. Intuitively, $Q$ captures what the reviewers share, such as the training data, tools or test results that make their findings correlated. Alignment statuses remain independent across advisers and independent of $(\omega,Q,s)$. No one observes $Q$ directly, but many signals reveal it. By de~Finetti's theorem \citep{deFinetti1937,HewittSavage1955}, this covers every infinite sequence of signals that is exchangeable given the state. 

For a random variable $X$ jointly distributed with the state, write $B(X)=\E\,U(\Pr(\omega=1\mid X))$ for the expected payoff of a decision maker who observes $X$ and then acts optimally, where $U$ is the value function of Section~\ref{sec:model}.  In this section the observations are themselves distributions over $\mathcal S$, either the latent distribution $Q$ or a report frequency $X$. The truthful benchmark is $B(Q)$, and for independent evidence $Q=\Pi_\omega$ and the benchmark is $\Vfull$. If all advisers see the same signal $Z$, then $Q=\delta_Z$ and the benchmark is the value of that one signal.

A large coalition can learn $Q$ if its members pool their evidence. In the following, let $W(\alpha)$ be the lowest value $B(X)$ of a report frequency that a coalition knowing $Q$ can produce. Formally, $X$ is drawn from a distribution $H_Q$ on $A_\alpha(Q)$ that depends only on $Q$, and $W(\alpha)$ is the infimum of $B(X)$ over all such choices of $H$.

\begin{samepage}
\begin{theorem}[Exchangeable panels]\label{thm:exchangeable}~
\begin{enumerate}[label=(\roman*),leftmargin=*]
\item \emph{Pooling.}  If $Q$ takes finitely many values,\footnote{The same result holds when $Q$ takes countably many values. For an arbitrary distribution of $Q$ the statement is more involved, and we defer it to Online Appendix~\ref{app:generallaw}.} the limit value under \lev{POOL} and \lev{FULL} is $W(\alpha)$.
\item \emph{Isolation.} Let $\xi$ range over all probability distributions on reporting plans and draw $K\sim\xi$ independently of $(\omega,Q)$. For any distribution of $Q$, the robust value under \lev{ISO} is nondecreasing in the number of advisers, and the limit value is $\inf_\xi B\big(x_\alpha(Q,K)\big)$.
\end{enumerate}
\end{theorem}
\end{samepage}

With finite support, a growing coalition learns $Q$ under pooling and can steer the limiting report frequency to any point of $A_\alpha(Q)$. Full access adds nothing in the limit: conditional on $Q$, the aligned advisers' signals tell the coalition nothing more about the state, and their reports still contribute $\alpha Q$ to the frequency. Under isolation, the coalition must use the same distribution over plans for every $Q$. For $\alpha>1/2$, a fixed plan keeps distinct distributions apart because $\TV(x_\alpha(q,K),x_\alpha(p,K))\ge(2\alpha-1)\TV(q,p)$. The coalition can still blur distributions by randomizing over plans. The decision maker does not observe which plan was drawn, so a frequency produced from $q$ under one plan may coincide with a frequency produced from $p$ under another, as in the chains of Section~\ref{sec:ci}.

In the equal-prior guessing problem, part~(i) reduces to a matching problem:
\begin{corollary}[Evidence that survives pooling]\label{cor:matching}
Consider the equal-prior guessing problem, and let $Q$ take finitely many values, with distributions $\mu_\omega$ in state $\omega$. Write $T_Q=\TV(\mu_1,\mu_0)$ for the total variation between the distributions of $Q$ in the two states. Connect each distribution $q$ with $\mu_1(q)>\mu_0(q)$ to each distribution $p$ with $\mu_1(p)<\mu_0(p)$ whenever $\alpha(1+\TV(q,p))\le1$, and let $m_\alpha$ be the largest probability that can be matched along these edges with capacities $\mu_1(q)-\mu_0(q)$ and $\mu_0(p)-\mu_1(p)$. Then the limiting accuracy under \lev{POOL} and \lev{FULL} is
\[
 \frac12+\frac{T_Q-m_\alpha}{2}.
\]
\end{corollary}

Think of excess probability in state~$1$ as supply and excess probability in state~$0$ as demand. A match erases evidence by sending both to a common report frequency. With $Q=\Pi_\omega$, the coalition can erase either all the evidence or none of it. With several distributions it may be able to erase only part.

\paragraph{What pairwise audits miss.}
Suppose a team knows the joint distribution of every pair of AI reviewers' findings in each state. Can it tell whether a large pooled panel will outperform a coin flip?

Consider two panels of reviewers with independent Bernoulli findings conditional on $p=Q(1)$. In state~$0$, both panels draw $p$ uniformly from $\{0.2,0.4\}$. In state~$1$, Panel~A draws $p$ uniformly from $\{0.6,0.8\}$, while Panel~B draws $0.65$ with probability $0.8$ and $0.9$ otherwise.

In both panels, the mean of $p$ is $0.3$ in state~$0$ and $0.7$ in state~$1$, and its variance is $0.01$ in either state. These moments determine every pair's joint distribution since the probability of two positive findings is $\E[p^2\mid\omega]$. Truthful reports also reveal the state in the limit in both panels.

Yet at $\alpha=0.7$, A guarantees only $50\%$ accuracy in the pooled limit and B guarantees $75\%$. By Corollary~\ref{cor:matching}, two parameters can be matched exactly when their distance is at most $(1-\alpha)/\alpha=3/7$. In A, matching $0.2$ with $0.6$ and $0.4$ with $0.8$ erases all the evidence. In B, only $0.4$ and $0.65$ can be matched, and $0.4$ occurs with probability $1/2$ in state~$0$. Thus $T_Q=1$ in both panels, but $m_\alpha$ is $1$ in A and $1/2$ in B.

\subsection{Can diversity hurt?}\label{sec:diversity}
Should a team want its reviewers to gather independent evidence? With truthful reviewers, independent evidence is more valuable: many independent tests reveal the state, while one shared test reveals only its own result. Under pooling, however, the team may prefer the shared test.

Suppose every reviewer runs the same diagnostic test. If $\alpha>1/2$, aligned reviewers form a strict majority with probability approaching one, so a majority vote recovers the test result whatever the misaligned reviewers report. The coalition knows nothing beyond that result, so it has no informational advantage to exploit. A majority vote can likewise recover any common component $Z$ that each adviser can read from his own signal.\footnote{Correlation alone offers no such protection. In Panel~A of Section~\ref{sec:exch}, findings are positively correlated in both states, yet the pooled limit is $1/2$ whenever $\alpha\le5/7$.}

\begin{corollary}[The cost of diversity]\label{cor:diversity}
Let every adviser's signal be a draw from a common experiment $\Pi$ with $0<\tau<1$. Conditionally independent draws Blackwell dominate one draw shared by all advisers. Yet for $1/2<\alpha\le\alpha^*$, under \lev{POOL} and \lev{FULL}, independent draws have limit value $V_0$, while a shared draw has limit value equal to the Bayesian value of one draw. The decision maker is therefore strictly better off with the shared draw in the guessing problem and whenever $U$ is strictly convex.
\end{corollary}

The reversal comes from what the coalition learns. With independent tests, a pooling coalition learns the state from tests the aligned reviewers did not see and uses that knowledge to offset their reports. With one common test, the coalition knows nothing that the aligned majority does not report (Theorem~\ref{cor:ci} and Appendix~\ref{app:sharedproof}).

Between these extremes, suppose that with probability $\rho$ all reviewers share one test, and otherwise they test independently, with no one observing which occurred. Table~\ref{tab:diversity65} shows the code-review example at $65\%$ alignment. As $\rho$ rises, truthful accuracy falls and the pooled guarantee rises, so the two rankings are exactly reversed. Under isolation all three panels guarantee $75\%$. Appendix~\ref{app:diversityproof} derives this \emph{copy-or-redraw} comparison for general experiments and shows why it need not extend to arbitrary increases in correlation.

\begin{table}[!htb]
\centering
\begin{tabular}{@{}lccc@{}}
\toprule
Evidence & Truthful & Pooled & Isolated\\
\midrule
Independent & $100$ & $50$ & $75$\\
Half shared ($\rho=1/2$) & $87.5$ & $62.5$ & $75$\\
Fully shared & $75$ & $75$ & $75$\\
\bottomrule
\end{tabular}
\caption{Limit values (\%) in the code-review example at $\alpha=0.65$. Each reviewer's own signal has the same quality in every row.}
\label{tab:diversity65}
\end{table}


\section{Design when isolation fails}\label{sec:design}

A team that cannot keep its reviewers apart may still control when they start work. Suppose the team records each reviewer's report irrevocably before the next reviewer gathers evidence. Misaligned reviewers may then learn earlier findings, but never later ones. Under \lev{SEQPOOL}, a misaligned adviser sees his own signal and those of earlier misaligned advisers. Under \lev{SEQFULL}, he sees his own signal and all earlier signals.\footnote{Except where stated otherwise, the results hold whether misaligned advisers know all alignment statuses or only those up to their position in the sequence.}

How much can the team protect by choosing the order of consultation? And can it compensate for the lack of isolation by commissioning more reviews? 

\subsection{Order and forwarding}\label{sec:order}

Every initial segment of the order is closed. By Theorem~\ref{thm:flow}, the team can keep consulting reviewers without losing what it has already secured. Consulting the reviewer with the highest standalone value first therefore secures that value whatever the later reviewers learn. If the first reviewer has an informative signal, the coalition cannot jam the panel above alignment $1/2$.

Order matters because a later reviewer can use an earlier finding to mislead the team. Suppose two independent reviews are conclusive with probabilities $0.9$ and $0.2$, alignment is $54\%$, and misaligned reviewers know both statuses. Consulting the stronger reviewer first guarantees $53.60\%$ accuracy. Reversing the order lowers the guarantee to $53.43\%$ (Appendix~\ref{app:order}).

Should the team forward the first report to the second reviewer? Doing so lowers the latter guarantee further, to $53.18\%$. The intuition is that an aligned reviewer reports its own finding regardless, whereas a misaligned reviewer already knows the earlier misaligned reviewers' findings and can now learn what an aligned reviewer saw. More generally, forwarding all earlier reports turns \lev{SEQPOOL} into \lev{SEQFULL}. Of course, no forwarding policy improves on withholding all reports, since misaligned reviewers can ignore any messages they receive (Proposition~\ref{prop:sequential}).

\subsection{How much can later reports add?}\label{sec:seqbound}
Suppose, as in Section~\ref{sec:ci}, that signals are conditionally independent draws from a common experiment $\Pi$. The sequential guarantee rises weakly to a limit between the standalone value and the isolated limit. Above $\alpha^*=1/(1+\tau)$ it reaches $\Vfull$ (Proposition~\ref{prop:seqlarge}).

For $\alpha\le1/2$ every sequential panel can be jammed. For $1/2<\alpha\le\alpha^*$ early reports can inform the team, but early findings also help later misaligned reviewers learn the state.

\begin{proposition}[Limits of sequential consultation]\label{prop:seqapprox}
Suppose signals are conditionally independent draws from $\Pi$ with $0<\tau<1$ and $\alpha\le\alpha^*$. Let $V^*(m)$ be the robust value of $m$ sequential reviews under \lev{SEQPOOL} or \lev{SEQFULL}, without forwarding. For each procedure there are constants $C>0$ and $0<\gamma<1$ such that, for every $m\ge1$,
\[
 0\le \sup_{n\ge m}\bigl(V^*(n)-V^*(m)\bigr)\le C\gamma^m.
\]
\end{proposition}

To see why, for the first $m$ reviews let the misaligned coalition use a least favorable strategy, that is, one that holds the decision maker to $V^*(m)$, and ignore later statuses. It estimates the state from all $m$ signals under \lev{SEQFULL} and from those of misaligned reviewers under \lev{SEQPOOL}. Each later misaligned reviewer independently draws a report as in Section~\ref{sec:ci}, treating the estimate as correct.

Using the true state makes later reports jointly uninformative conditional on the first $m$. Using the estimate instead changes reports only when the estimate is wrong. The gain is at most the largest payoff range in either state times this error probability, which is exponentially small (Proposition~\ref{prop:seqapproxdetail}).

\paragraph{A handful of isolated reviews beats any number of sequential reviews.}
At $65\%$ alignment one code review guarantees $57.5\%$ accuracy and $20$ pooled reviews at most $50.83\%$. Sequencing protects the first report. Yet by estimating the state from its own findings in the first $12$ reviews, the coalition can hold any sequential panel to at most $63.38\%$. Forwarding all earlier reports lowers this bound to $62.10\%$.

With $5$ isolated reviews, majority rule among conclusive reports, breaking ties at random, guarantees at least $63.55\%$. With $20$ it guarantees at least $69.72\%$, beating every sequential panel by more than $6.34$ percentage points (Appendices~\ref{app:finitegap} and~\ref{app:seqbounds}).\footnote{Majority rule suffices for these panel sizes but not for large ones. In the limit it can be held to $50\%$ (Appendix~\ref{app:finitegap}), while optimal aggregation guarantees $75\%$ (Proposition~\ref{prop:ciguess}).}

\begin{samepage}
\section{Discussion}\label{sec:conclusion}

We conclude with a discussion of correlated alignment and some open problems.

Two AI systems may share both evidence and failure modes. Some of our conclusions do not depend on independent alignment. In particular, isolation still ensures that adding advisers never lowers the robust value under any distribution of statuses that is independent of the evidence (Appendix~\ref{app:corralign}). The harm from pooling also persists: Suppose the statuses of two reviewers are drawn in common with probability $\lambda$ and independently otherwise. For every $\lambda<1$, a second pooled review still hurts on an interval just above alignment $1/2$, although this interval vanishes as $\lambda$ tends to one (Appendix~\ref{app:corralign}). 

Correlated alignment can, however, reverse the value of shared evidence. With independent alignment, as in Table~\ref{tab:diversity65}, replacing independent tests by a common test raises the pooled limit from $50$ to $75\%$ at $\alpha=0.65$. If instead all reviewers share one alignment status, the same change \emph{lowers} accuracy from $65$ to $57.5\%$ (Appendix~\ref{app:corralign}). Since each reviewer's alignment probability and signal quality are unchanged, what the team loses is the near certainty of a truthful majority. We leave a systematic analysis of correlated alignment for future work.

Two other questions remain. First, for correlated signals, Online Appendix~\ref{app:exchpairsec} gives a linear programming test for a loss from pooling at a given alignment probability. Is there a condition as transparent as complementarity for when a second adviser hurts? Second, for sequential consultation, Proposition~\ref{prop:seqapprox} bounds the value of further advice, but the exact limit and its dependence on the order and correlation of the evidence remain open.

\end{samepage}

\subsection*{Declaration of generative AI and AI-assisted technologies in the manuscript preparation process}

During the preparation of this work, the author used various versions of ChatGPT, Claude, and Refine.ink to assist in the analysis and check derivations, to draft sections of the manuscript, and to review the final manuscript for correctness and notational consistency. The author reviewed and edited the output as needed and takes full responsibility for the content of the published article.

\newpage
\setlength{\bibsep}{6pt plus 1pt minus 1pt}

\clearpage
\appendix
\begin{center}\begin{Large}\textbf{Appendix}\end{Large}\end{center}

Sections~\ref{app:mainproofs}--\ref{app:flowsec} cover the model, two advisers and information flow. Sections~\ref{app:largepanels} and~\ref{app:sequential} give the large-panel and sequential results. Sections~\ref{app:corralignsec} and~\ref{app:comp} cover correlated alignment and the exact calculations for Figure~\ref{fig:headline}b. The \hyperref[oa:start]{online appendix} contains some extensions.
\numberwithin{theorem}{section}
\numberwithin{proposition}{section}
\numberwithin{lemma}{section}
\numberwithin{corollary}{section}

\numberwithin{example}{section}

\section{Preliminaries}\label{app:mainproofs}

\subsection{Common randomness}\label{app:commonrand}

Let $\mathcal{P}_\ell$ be the finite set of pure reporting profiles under procedure $\ell$. Any randomized strategy induces a distribution over $\mathcal{P}_\ell$. Against a fixed decision rule expected payoff is linear in this distribution, so a pure profile attains the minimum. Thus pure strategies, independent private randomization and a shared seed all yield the same robust value. The seed allows every mixture in $\Delta(\mathcal{P}_\ell)$. By minimax, $V^*_\ell=\min_\beta W(\beta)$, where $W(\beta)$ is the Bayesian value of the induced experiment. A minimizer is \emph{least favorable}. The distinction matters for jamming. A mixture can equalize the two report distributions even when none of its constituent profiles does.

\subsection{Jamming and robust value}

\begin{proposition}[Jamming and value]\label{prop:char}
If some profile jams, then $V^*=V_0$ in every decision problem. If no profile jams, then $V^*>V_0$ in every decision problem with strictly convex $U$.
\end{proposition}

\begin{proof}
(i) Under a jamming profile the report profile is independent of $\omega$, so every $\sigma$ yields at most $U(\mu_0)=V_0$. (ii) $\mathcal B_\ell=\Delta(\mathcal{P}_\ell)$ is the simplex of distributions over pure profiles. At each report profile a mixed action induces a point in the compact convex hull of $\{(u(a,0),u(a,1)):a\in\mathcal A\}$. Representing the decision maker's rule by one such point per profile gives a compact convex strategy set, and $V$ is bilinear and continuous. By \citet{Sion1958}, $V^*_\ell=\min_{\beta}\sup_\sigma V(\sigma,\beta)$. For fixed $\beta$, $\sup_\sigma V(\sigma,\beta)=\sum_r \bar R^\beta(r)\,U(\mu^\beta(r))$, where $\bar R^\beta$ is the unconditional report distribution and $\mu^\beta(r)$ the posterior. Each report contributes the maximum over actions of a linear function of its two state-conditional masses, with contribution zero when both vanish. The resulting value is continuous in $\beta$ and, by Jensen's inequality and strict convexity, strictly exceeds $U(\mu_0)$ unless $R^\beta_1=R^\beta_0$. The minimum over the compact set $\mathcal B_\ell$ is attained, hence strictly exceeds $V_0$.
\end{proof}

\subsection{Jamming intervals}

The appendix also uses two benchmark procedures without recognition. Under \lev{OWN} a misaligned adviser observes only his own signal, and under \lev{SIGNALS} he observes the whole signal profile but not the statuses. Write $\ell\subset\ell'$ when every profile feasible under $\ell$ is feasible under $\ell'$, that is, $\mathcal B_\ell\subseteq\mathcal B_{\ell'}$. Then $V^*_\ell\ge V^*_{\ell'}$. In particular, every guarantee under \lev{ISO} also holds under \lev{OWN}.

\begin{lemma}\label{lem:interval}
Allow $\alpha\in[0,1]$ in this lemma. At \lev{OWN}, \lev{ISO}, \lev{POOL}, \lev{SIGNALS}, and \lev{FULL}, the set of $\alpha$ at which some level-$\ell$ profile jams is the closed interval $[0,\MVA_\ell]$. Moreover $\MVA_\ell\le\MVA_{\ell'}$ whenever $\ell\subset\ell'$.
\end{lemma}

\begin{proof}
Closedness follows from compactness of $\mathcal B_\ell$ and continuity of $R^\beta_\omega$ in $(\alpha,\beta)$. Suppose $\beta$ jams at $\alpha$ and let $\alpha'<\alpha$. At alignment $\alpha'$, let each misaligned adviser independently act truthfully with probability $p=(\alpha-\alpha')/(1-\alpha')$, the selection being made by shared randomization at \lev{ISO}, \lev{POOL} and \lev{FULL} (where all misaligned advisers know $M$) and by private coins at \lev{OWN} and \lev{SIGNALS}. The remaining misaligned advisers play $\beta$ using randomness independent of the selections, treating the truthful ones as aligned. The set of truthful advisers is then distributed as at alignment $\alpha$, and at each listed level the remaining advisers have the information $\beta$ requires. Monotonicity is immediate from $\mathcal B_\ell\subseteq\mathcal B_{\ell'}$.
\end{proof}

\section{Two advisers}\label{app:pairs}

\subsection{The marginal bound}\label{app:marginal}

For a set of advisers $J$, let $T_J$ be the total variation of the joint distribution of $s_J$, so $T_{\{i\}}=T_i$ and $T_N=T$. For a level $\ell$ and $M\ni i$, let $I_\ell(i,M)$ be the set of advisers whose signals a misaligned adviser $i$ observes:
\[
I_\ell(i,M)=\begin{cases}\{i\} & \ell\in\{\lev{OWN},\lev{ISO}\},\\ M & \ell=\lev{POOL},\\ N & \ell\in\{\lev{SIGNALS},\lev{FULL}\}.\end{cases}
\]

\begin{proposition}[Marginal bounds]\label{prop:marginal}
If some level-$\ell$ profile jams $N$ at $\alpha$, then for every adviser $i$,
\[
\alpha\,T_i\ \le\ (1-\alpha)\,\mathbb E\big[T_{I_\ell(i,M)}\,\big|\,i\in M\big].
\]
In particular, if $T_N>0$ then
\[
\MVA_\ell(N)\le\frac{T_N}{T_N+\max_i T_i}\le\frac1{1+\max_i T_i}.
\]
\end{proposition}

The inequality conditions on the coalition to account for the evidence actually available to the misaligned adviser. With two advisers at \lev{POOL}, it reads $\alpha T_i\le(1-\alpha)[\alpha T_i+(1-\alpha)T_N]$, giving the bound $r_{\lev{POOL}}\le\sqrt{T/T_{\max}}$ in Appendix~\ref{app:generalharm}.

\begin{proof}[Proof of Proposition~\ref{prop:marginal}]
For $M\ni i$, condition on the misaligned set and average over the shared seed. Adviser $i$'s report has state-conditional distribution given by a kernel on the signals in $I_\ell(i,M)$. Total variation contracts under that kernel. Averaging over $M$ conditional on $i\in M$, the variation of the misaligned report is therefore at most $\mathbb E[T_{I_\ell(i,M)}\mid i\in M]$. On alignment the report has variation $T_i$. Independence of alignment from the state and signals implies that the two signed contributions must cancel for jamming, which gives the claimed inequality. Since $T_{I_\ell(i,M)}\le T_N\le1$, the upper bounds on the threshold follow.
\end{proof}

\subsection{Two-adviser jamming at \lev{FULL} and \lev{POOL}}\label{app:generalharm}
\paragraph{Threshold bounds.} Write $r_\ell=\MVA_\ell/(1-\MVA_\ell)$ for the threshold in odds and $c=T-T_{\max}$. At \lev{POOL} the marginal constraint, Proposition~\ref{prop:marginal} with two advisers, is $r_{\lev{POOL}}^2T_{\max}\le T$. The bounds below hold for every joint signal structure, since their proofs do not use conditional independence. They are
\[
 r_{\lev{POOL}}\le\sqrt{T/T_{\max}},\qquad
 \frac{c+\sqrt{c^2+4T^2}}{2T}\le r_{\lev{FULL}}\le T/T_{\max}.
\]

\begin{proof}[Proof of Theorem~\ref{thm:generalharm}(i)]
The marginal inequality $\alpha T_i\le (1-\alpha)T$ follows because the misaligned report of adviser $i$ is a garbling of the joint signal conditional on his being misaligned. If the final report is uninformative, the signed marginal evidence from the aligned and misaligned branches must cancel. Total variation contracts under a garbling. Using the larger $T_i$ gives the upper bound.

For the lower bound, divide the signed report measure by $(1-\alpha)^2$ and set $r=\alpha/(1-\alpha)$. The corruption configurations $\emptyset,\{1\},\{2\},\{1,2\}$ have weights $r^2,r,r,1$. At $r=1$, view each configuration as carrying $T$ units of positive mass $D^+$ and $T$ units of negative mass $D^-$. We may match opposite units and route them to a common report whenever their feasible report sets intersect. The feasible sets are singletons in the fully aligned configuration, columns when only adviser~1 is misaligned, rows when only adviser~2 is misaligned, and the entire report space when both are misaligned.

Within a column $y$, the amount of positive and negative evidence available to match is $\min\{D^+(\operatorname{col}y),D^-(\operatorname{col}y)\}$. This capacity sums to $T-T_2$ across columns because the signed column sums give adviser~2's marginal evidence. The analogous row capacity sums to $T-T_1$. Match $c$ positive units from the fully aligned configuration to negative units from $\{1\}$ in their respective columns. Match $c$ negative units from the fully aligned configuration to positive units from $\{2\}$ in their respective rows. The total column capacity is $T-T_2\ge c$ and the total row capacity is $T-T_1\ge c$. Matches can be divided across the respective columns and rows up to these totals.

Next match all $T$ positive units from $\{1\}$ with the $T$ negative units from $\{2\}$. Match the remaining $T-c$ negative units from $\{1\}$ with the remaining $T-c$ positive units from $\{2\}$. Every column intersects every row, so both matches can be routed to feasible reports. The fully aligned configuration now has $T-c$ units of each sign left over. The jointly misaligned advisers can cancel those units while leaving $c$ units of each sign unused. In particular, the lone-misalignment kernels $K_1,K_2$ produced by this matching give a residual $J=D+DK_1+DK_2$ satisfying $J^+(S)\le T-c$.

Keep $K_1,K_2$ fixed as $r$ rises above one. The residual is then
\[
 J_r=r(r-1)D+rJ,\qquad
 J_r^+(S)\le r(r-1)T+r(T-c)=r^2T-rc.
\]
The jointly misaligned advisers can cancel any zero-total-mass residual whose positive mass is at most $T$. They route their positive units to its negative part, their negative units to its positive part, and equal amounts of any leftover units to a common report. This is feasible whenever $Tr^2-cr-T\le0$, which yields the lower bound and supplies jamming throughout the stated interval. If $c=0$ both bounds on the odds equal $1$, corresponding to $\alpha=1/2$. No step of this argument uses conditional independence: the row and column capacities depend only on the signed matrix $D$ and its two marginals, and every row intersects every column. The argument therefore proves Theorem~\ref{thm:generalharm}(i) for every joint signal distribution. When $T_{\max}=0$, read the odds upper bounds with denominator $T_{\max}$ as vacuous. Whenever the pair can be jammed at $\alpha>1/2$, it yields $V_0$ in every decision problem. Each informative adviser alone cannot be jammed at that alignment \citep[Theorem~3]{DworczakSmolin2026} and thus yields strictly more than $V_0$ in equal-prior guessing and whenever $U$ is strictly convex (Lemma~\ref{lem:val}(c) and Proposition~\ref{prop:char}).
\end{proof}

\begin{proof}[Proof of Theorem~\ref{thm:generalharm}(ii)]
Let $d_i$ denote the signed marginal evidence of adviser $i$ and write $\|H\|=\tfrac12\sum_z|H(z)|$ for a zero-mass signed measure $H$, so $\|D\|=T$ and $\|d_i\|=T_i$.

\emph{Necessity.} Inspect adviser $i$'s report. When he is aligned it carries signed marginal evidence $d_i$. When only he is misaligned the variation of his report is at most $\|d_i\|$, by contraction under his own reporting kernel. When both are misaligned it is at most $T$. Cancellation therefore requires
\[
 \alpha\|d_i\|\le \alpha(1-\alpha)\|d_i\|+(1-\alpha)^2T,
\]
which gives the claimed odds bound. This step does not use conditional independence, so $T=T_{\max}$ rules out jamming above $1/2$ at \lev{POOL} for every joint signal structure. The remainder of the proof assumes conditional independence.

\emph{A criterion for sufficiency.}
A singleton reporting kernel $B_i$ maps adviser $i$'s own signal to a report. Given the two singleton kernels, the residual signed evidence, divided by $(1-\alpha)^2$, is
\[
 J_r=r^2D+rD(B_1\otimes I)+rD(I\otimes B_2).
\]
The jointly misaligned advisers can cancel $J_r$ exactly when $\|J_r\|\le T$. Indeed, after seeing the signal pair they can send its positive evidence to the negative part of $J_r$, and its negative evidence to the positive part, placing any surplus of both signs at the same report. Necessity follows by contraction. It suffices to find singleton kernels for which $\|J_1\|<T$. Continuity then gives the result for odds just above one.

\emph{Initial singleton kernels.}
Suppose $T>T_{\max}$. Both marginals are informative, since conditional independence would otherwise give $T=T_{\max}$. Discard individually unused signal values. For each adviser partition his alphabet by the sign of $d_i$. A positive input is reported as a negative label drawn from $d_i^-/\|d_i\|$, and a negative input as a positive label drawn from $d_i^+/\|d_i\|$. At a neutral input use an equal mixture of these two distributions. The resulting kernel satisfies $d_iB_i=-d_i$. Thus $(I+B_i)/2$ sends the two state-conditional distributions to the same distribution. Conditional independence gives
\[
 D[(I+B_1)\otimes(I+B_2)]=0,\qquad J_1=-D(B_1\otimes B_2).
\]
Consequently $\|J_1\|\le T$. If the inequality is strict, the proof is complete.

\emph{Equality in contraction.}
Write $F_i$ for the average of adviser $i$'s two signal distributions. Expanding the product distributions gives $D(x,y)=d_1(x)F_2(y)+F_1(x)d_2(y)$. Equality in contraction means that no output cell receives both positive and negative input evidence. The chosen kernel has positive probability on every label of its target sign class.

First, equality rules out neutral signal values under $T>T_{\max}$. To see this, suppose $x_0$ is a neutral row. For every nonneutral $y$, $D(x_0,y)$ has the strict sign of $d_2(y)$. The input $(x_0,y)$ can reach every nonneutral output row and every output column of the opposite sign to $y$. Thus any input in column $y$ with the opposite evidence sign would cause cancellation. Moreover a neutral column $y_0$ cannot coexist with $x_0$. Pair $y_0$ with a positive row and pair $x_0$ with a negative column. The first input has positive evidence and the second has negative evidence, and their output supports overlap. It follows that every column has a single weak evidence sign, so summing within columns preserves variation and $T=\|d_2\|$, a contradiction. Exchanging advisers treats neutral columns.

There are now four rectangles indexed by the two marginal signs. All inputs in a rectangle can reach every cell of the opposite-sign rectangle (flip both signs). Hence within each input rectangle $D$ has just one weak sign. It is strictly positive on $(+,+)$ and strictly negative on $(-,-)$ by the product expansion. The two off-diagonal rectangles must each carry nonzero evidence of the same sign. Otherwise one coordinate determines the weak sign of every cell, giving $T=\|d_i\|$ for that coordinate. This also covers an identically zero off-diagonal rectangle.

Interchange the state names if necessary so that $(+,+)$ is the only positive input rectangle. The residual $J_1=-D(B_1\otimes B_2)$ is then strictly negative at every output in $(-,-)$ and strictly positive everywhere else. Change only adviser 1's singleton kernel. On every positive input, with a small probability $\delta$ report a positive label instead of drawing a negative label. The total change of $J_1$ on the rectangle $(-,-)$ is
\[
 -\delta\sum_{x:\,d_1(x)>0}\sum_{y:\,d_2(y)<0}D(x,y)>0 .
\]
Only the singleton configuration with adviser 1 misaligned changes. For sufficiently small $\delta>0$ every cell retains its strict residual sign. The displayed increase therefore reduces total negative mass, so $\|J_1\|<T$. This gives jamming for $r$ immediately above one. Under conditional independence, $T>T_{\max}$ implies that both marginal experiments are informative. The payoff comparison at the end of the proof of part~(i) therefore applies to either adviser.
\end{proof}

\subsubsection{The two-review example}\label{app:twoinspections}
At $\varepsilon=1/2$, the \lev{POOL} threshold solves $3(r^2-1)=r$. Its positive root is $(1+\sqrt{37})/6$, corresponding to alignment $0.541381\ldots$. For an explicit jamming strategy at $\alpha=27/50$, a lone misaligned reviewer reverses any revelation and replaces a blank by a fair draw from the two states. When both reviewers are misaligned, they pool their findings. If neither learns the state, both report blanks. Otherwise let $v$ denote the opposite of the state they learn. They report $(v,v)$, $(v,\varnothing)$, $(\varnothing,v)$, or $(\varnothing,\varnothing)$ with respective probabilities $(450,36,36,7)/529$. Enumerating the four alignment configurations gives the following report distribution in either state, with rows and columns ordered as $0,1,\varnothing$:
\[
 R_0=R_1=\frac{1}{20000}
 \begin{pmatrix}
 2700&1863&2079\\
 1863&2700&2079\\
 2079&2079&2558
 \end{pmatrix}.
\]
For example, in state~$0$, $(1,1)$ requires both reviewers to be misaligned, at least one revelation, and their joint report $(v,v)$. Its probability is $(23/50)^2(3/4)(450/529)=2700/20000=13.5\%$. The decision maker's posterior after every report pair is $1/2$.

\subsubsection{How large can a complete loss be?}\label{app:lossbound} Consider two conditionally independent signals about equally likely states, and let $t=\max\{T_1,T_2\}$. If the pair can be jammed at \lev{POOL}, the accuracy lost relative to either single adviser is at most $0.025473$ (less than $2.55$ percentage points). To see this, take $t>0$ and $\alpha>1/2$, since otherwise there is no gain to lose. The stronger adviser's standalone robust accuracy is $1/2+(\alpha-1/2)t$. Indeed, guessing state~$1$ on the positive set of his signed marginal evidence guarantees a difference of at least $(2\alpha-1)t$ in the probability of that guess across states. The sign-reversing kernel constructed above attains this bound on the variation of the report distribution, so the equal-prior Bayes accuracy against it equals the guarantee.

By Proposition~\ref{prop:marginal}, jamming requires $r^2t\le T$. Under conditional independence, the overlap $1-T$ of the two joint distributions is at least $(1-T_1)(1-T_2)$: the minimum of the two state probabilities at each signal pair is at least the product of the marginal minima. Hence $T\le 2t-t^2$, and $r\le\sqrt{2-t}$. The loss from the stronger adviser to the jammed pair is bounded by
\[
 (\alpha-1/2)t\ \le \frac{t(\sqrt{2-t}-1)}{2(\sqrt{2-t}+1)}.
\]
For $s=\sqrt{2-t}\in[1,\sqrt 2]$, the expression on the right is $(2-s^2)(s-1)/[2(s+1)]$. Its maximum occurs at the unique root of $s^3+s^2-s-2=0$ in this interval and equals $0.02547295\ldots$. At \lev{FULL}, the corresponding marginal bound is $rt\le T$, hence $r\le 2-t$. The loss is at most $t(1-t)/[2(3-t)]$. This expression is maximized at $t=3-\sqrt{6}$, where it equals $(5-2\sqrt{6})/2=0.050510\ldots$, or about $5.05$ percentage points. These are upper bounds on complete losses over the class of experiments.

\subsection{Erasure signals and symmetric reporting}

\begin{lemma}[Symmetrization]\label{lem:sym}
For identical conditionally independent erasure signals and exchangeable statuses independent of the state and evidence, a least favorable strategy in equal-prior guessing can be chosen equivariant under permutations of advisers and interchange $\iota$ of labels $0$ and $1$, at any of the simultaneous procedures. If a jamming profile exists, one with these symmetries exists.
\end{lemma}

\begin{proof}
Conjugate the strategy by every permutation and label interchange and mix uniformly using the shared seed. Each conjugate has the same Bayesian guessing accuracy. Convexity of this accuracy in the experiment makes the mixture weakly less informative for guessing. The mixture also preserves equality of the state-conditional report distributions whenever the original strategy jams.
\end{proof}

\subsection{The exact two-reviewer loss}\label{app:poolvalue}

We allow correlated alignment here for use in Appendix~\ref{app:corralign}. Take two conditionally independent erasure advisers and the equal-prior guessing problem. Let $a$ be the probability both advisers are aligned, $b$ the probability of each of the two status profiles with one aligned adviser, and $c$ the probability both are misaligned. These probabilities are independent of the state and signals, and the common marginal alignment probability is $\alpha=a+b$. If $a\ge b$, the exact pooled guarantee is
\begin{equation}\label{eq:poolguessvalue}
 v_{\lev{POOL}}^{(2)}
 =\frac12+\frac{\varepsilon}{2}
       \big[(2-\varepsilon)(2\alpha-1)-(1-\varepsilon)b\big]_+,
 \qquad [y]_+=\max\{0,y\}.
\end{equation}

To see this, symmetrize the profile across advisers and state labels (Lemma~\ref{lem:sym}). In units of $\varepsilon(1-\varepsilon)$, with $x=\varepsilon/(1-\varepsilon)$, the signed measure of the two signals has entry $x$ on $(1,1)$, entry $1$ on $(1,\varnothing)$ and $(\varnothing,1)$, the mirror entries with opposite sign, and positive mass $x+2$. For a lone misaligned adviser, let $p$ and $m$ be the probabilities of repeating and reversing a revelation, and $t$ the probability of each nonblank label on a blank. Weighting the configurations by their status probabilities, the residual from the configurations with at least one aligned adviser has entries
\[
 J_{++}=ax+2b(px+t),\qquad
 J_{+0}=a+b\big[(x+1)(1-m)+p(1-x)-2t\big].
\]
Both entries are nonnegative since $m\le 1-p$, $t\le 1/2$, and $a\ge b$. Their positive mass $J_{++}+2J_{+0}$ equals $(x+2)a+2b[(x+1)(1-m)+p-t]$. It is minimized at $p=0$, $m=1$, $t=1/2$ and equals $(x+2)a-b$. Joint corruption can cancel at most $(x+2)c$ by contraction of total variation. It can use this entire capacity to cancel the residual, up to the amount needed. Route positive input mass to negative residual entries, negative mass to their positive counterparts, and any unused mass of either sign to the same report. When capacity is insufficient, cancel a common fraction of each residual entry. The minimal total variation is therefore $\varepsilon(1-\varepsilon)[(x+2)(a-c)-b]_+$. Since $a-c=2\alpha-1$, minimax and the Bayesian guessing formula give \eqref{eq:poolguessvalue}.

For independent alignment at $\alpha\ge 1/2$, $a=\alpha^2\ge b=\alpha(1-\alpha)$. At $\varepsilon=1/2$, the one- and two-reviewer guarantees are
\[
 v^{(1)}=\frac12+\frac{2\alpha-1}{4},
 \qquad
 v_{\lev{POOL}}^{(2)}=\frac12+\frac{[\alpha^2+5\alpha-3]_+}{8}.
\]
The second reviewer strictly lowers the guarantee for $1/2<\alpha<(\sqrt5-1)/2$. Complete jamming ends at $\alpha=(\sqrt{37}-5)/2$, approximately $0.5414$. The loss is partial up to the upper endpoint, approximately $0.6180$.

\paragraph{Asymmetric stakes.} Suppose the team gains $9$ from deploying safe code and loses $11$ from deploying unsafe code. The team is then indifferent about deployment at a posterior probability of safety of $0.55$. With equal priors, deploying only on a safe report guarantees $(9\alpha-13(1-\alpha))/4$. Indeed, a misaligned reviewer minimizes the gain by reversing revelations and reporting safe on every blank. Against this strategy, an unsafe report and a blank both favor withholding deployment, and a safe report favors deployment precisely when $9\alpha>13(1-\alpha)$. Thus a single review improves on the no-advice payoff only for $\alpha>13/22\approx0.591$, well above the pair's jamming threshold of $0.5414$. Throughout the jamming interval the team can do just as well by never deploying.

\subsection{Two isolated reviewers}\label{app:twoiso}

\begin{lemma}[Two isolated reviewers]\label{lem:twoiso}
Let two conditionally independent erasure advisers have revelation probability $\varepsilon\in(0,1)$, consider the guessing problem, and write $g=(\alpha-1/2)\varepsilon$. At \lev{OWN} the guarantee is $1/2+g[1+\alpha(1-\varepsilon)]$ for every $\alpha\ge1/2$. At \lev{ISO} it is $1/2+g$ for $1/2\le\alpha\le(\sqrt5-1)/2$.
\end{lemma}

\begin{proof}
At \lev{OWN}, use majority rule over nonempty reports with a fair guess at ties and when both reports are empty. A misaligned revealer minimizes correctness by reporting the false state. Indeed, conditional on knowing the state, that report weakly reduces correctness for every report from the other adviser, which his own report cannot affect.

When both advisers learn the state, the rule's worst-case accuracy is $\alpha$. When exactly one learns it and the other reports $\varnothing$, accuracy is $\alpha$. If the other sends a nonempty label, that label is independent of the state and the revealer's alignment after fixing the common seed. Averaging over the equally likely states, the filled-in label is correct with probability $1/2$. With two nonempty reports, majority with a fair tie break has the same accuracy as choosing one of the two reports uniformly. Accuracy is therefore $(\alpha+1/2)/2$, even for an asymmetric distribution of the filled-in label. Filling in a blank therefore reduces accuracy and can occur with probability at most $1-\alpha$ for the nonrevealer. When neither learns the state, the accuracy is $1/2$. Combining these events gives the stated guarantee.

To show optimality, have each misaligned adviser reverse a revelation and replace an empty signal with an independent fair label. The resulting marginal reports are conditionally independent, with the same binary symmetric accuracy conditional on being nonempty. The Bayes rule is majority of the nonempty reports with a fair tie break. Its payoff attains the guarantee above.

At \lev{ISO}, following one designated adviser and guessing fairly on a blank guarantees $1/2+g$. To attain the matching upper bound, every misaligned adviser reverses a revelation. When both are misaligned they preserve blanks. A lone misaligned adviser replaces a blank by a fair label with probability
\[
 t=\frac{2\alpha-1}{\alpha(1-\alpha)}
\]
and otherwise reports the blank. This probability lies in $[0,1]$ if and only if $1/2\le\alpha\le(\sqrt5-1)/2$. Let $J$ be the difference between the report distributions in states one and zero, and put $b=1-\alpha$. For a favorable report followed by a blank, the four status configurations give
\[
 J(1,\varnothing)=\varepsilon(1-\varepsilon)
 [\alpha^2+\alpha b(1-t)-\alpha b-b^2]=0 .
\]
Exchangeability and state symmetry now eliminate the signed differences on every report pair except $(1,1)$ and $(0,0)$. The first report alone has difference $(2\alpha-1)\varepsilon$ on label one, since misaligned advisers reverse revelations and any fabricated label is fair. Hence $J(1,1)=(2\alpha-1)\varepsilon=-J(0,0)$. The Bayesian probability of guessing correctly is $(1+\TV(R_1,R_0))/2=1/2+g$, proving optimality.
\end{proof}

When statuses are known, a misaligned adviser can fill a blank differently depending on whether his counterpart must report truthfully. Two isolated reviews then match the standalone guarantee for $1/2\le\alpha\le(\sqrt5-1)/2$. Above this range even pooling improves on one review (Appendix~\ref{app:poolvalue}). With private statuses the same rule must apply in both cases, and a second isolated review strictly helps for every $\alpha>1/2$.

\subsection{Partial loss}\label{app:partial}

\begin{proposition}[Partial loss]\label{prop:partialloss}
Consider two advisers.
\begin{enumerate}[label=(\roman*),leftmargin=*]
\item In the equal-prior guessing problem, if $T=T_{\max}$, two advisers guarantee at least as much as the better adviser alone, under every procedure and at every alignment probability.
\item Suppose $T>T_{\max}>0$, and let $\ell$ be \lev{FULL}, or \lev{POOL} with conditionally independent signals. In the equal-prior guessing problem and in every decision problem with strictly convex $U$, there is an interval of alignment probabilities above $1/2$, extending beyond $\MVA_\ell$, on which two advisers guarantee strictly less under $\ell$ than the better adviser alone.
\end{enumerate}
\end{proposition}

\begin{proof}[Proof of Proposition~\ref{prop:partialloss}]

(i) Suppose $T=T_{\max}=T_i$ and $\alpha>1/2$. Let the decision maker guess state~$1$ exactly when adviser $i$'s report lies in the positive set of his signed marginal evidence. When he is aligned, the difference across states in the probability of that event is $T_i$. When he is misaligned, his report is a garbling of the joint signal under every procedure, so the difference is at least $-T=-T_i$. Averaging gives at least $(2\alpha-1)T_i$, so the pair guarantees at least $1/2+(2\alpha-1)T_{\max}/2$, the better single adviser's value. For $\alpha\le1/2$ the single adviser guarantees only $1/2$.

(ii) By Theorem~\ref{thm:generalharm} and Lemma~\ref{lem:interval}, $\MVA_\ell>1/2$ and the pair can be jammed throughout $(1/2,\MVA_\ell]$. In both payoff specifications the better adviser alone yields strictly more than $V_0$ on this interval (Section~\ref{sec:generalharm}). Since $T_{\max}>0$, Proposition~\ref{prop:marginal} also gives $\MVA_\ell<1$. Expected payoffs are continuous in $\alpha$ uniformly over strategies, since the finitely many status probabilities are polynomials in $\alpha$ and payoffs are bounded. Both robust values are therefore continuous, so the strict loss persists on an interval above $\MVA_\ell$.

\end{proof}

\subsection{More than two advisers}\label{app:anysize}
\subsubsection{A full-information criterion}\label{app:fullcut}

\begin{proposition}[Full-access jamming]\label{prop:fullcut}
For each misaligned set $M$, write $p_M=\alpha^{n-|M|}(1-\alpha)^{|M|}$ and let $\mathcal F_M(s)=\{z:z_{N\setminus M}=s_{N\setminus M}\}$. At \lev{FULL} the advisers can be jammed at $\alpha$ if and only if for every event $E\subseteq S$,
\begin{equation}\label{eq:fullcut}
 \sum_M p_M\left[
 D^+\big(\{s:\mathcal F_M(s)\subseteq E\}\big)-
 D^-\big(\{s:\mathcal F_M(s)\cap E\ne\varnothing\}\big)
 \right]\leq 0.
\end{equation}
\end{proposition}
\begin{proof}
At \lev{FULL}, conditional on $(M,s)$, a coalition can independently route the signed mass $p_MD(s)$ to any distribution on $\mathcal F_M(s)$. The feasible signed report measures form a compact convex set. For a test $h$, the minimum pairing over these distributions with $h$ is
\[
 \sum_{M,s}p_M\left[D^+(s)\min_{z\in\mathcal F_M(s)}h(z)
                   -D^-(s)\max_{z\in\mathcal F_M(s)}h(z)\right].
\]
Translate $h$ to have minimum zero without changing this expression. Then express $h$ as a positive sum of indicators of nested superlevel sets. The minimum and maximum on each fiber commute with this representation, so the displayed pairing is a positive combination of the left sides of \eqref{eq:fullcut}. No $h$ can strictly separate zero from the feasible set if \eqref{eq:fullcut} holds. Necessity follows by taking $h=\mathbf 1_E$.
\end{proof}

Equivalently, a network can route positive mass from a source through input nodes $(M,s)$ to eligible report nodes and then through negative input nodes to a sink. A flow saturating all signed input capacities gives the jamming kernels. For rational probabilities one can use integer capacities after rescaling.

\subsubsection{Proof of Proposition~\ref{prop:pivotal} and a test allowing ties}\label{app:pivotal}

Write $S^+=\{s:D(s)>0\}$, $S^-=\{s:D(s)<0\}$ and assume $T=\sum_sD^+(s)>0$. For a set $A$ of truthful advisers, let $F_A(s)=\{z:z_A=s_A\}$. Say that $A$ forces an event $E$ at $s$ if $F_A(s)\subseteq E$. All sets below are finite.

\begin{proposition}[A test at alignment $1/2$]\label{prop:halftest}
At \lev{FULL}, $\MVA=1/2$ exactly when there is an event $E$ containing $S^+$ and disjoint from $S^-$ with the following property. For each $A\subseteq N$, either $A$ forces $E$ at every $s\in S^+$, or $N\setminus A$ forces $E^c$ at every $t\in S^-$. In every other case $\MVA>1/2$.
\end{proposition}
\begin{proof}
Draw $s$ with distribution $D^+/T$ and $t$ independently with distribution $D^-/T$. For each proper nonempty event $E$, set
\[
 f_A(s)=\min_{z\in F_A(s)}\mathbf1_E(z),\qquad
 g_A(t)=\max_{z\in F_A(t)}\mathbf1_E(z).
\]
For every $s,t$, $f_A(s)\le g_{A^c}(t)$ because the two fibers intersect at $(s_A,t_{A^c})$. The left side of the full-information cut in Proposition~\ref{prop:fullcut}, divided by $T$, is the expectation of $f_A(s)-g_A(t)$, where each adviser belongs to $A$ independently with probability $\alpha$. At $\alpha=1/2$, $A$ and $A^c$ have the same distribution. Every cut is therefore weakly negative, so jamming is feasible.

A cut binds at $1/2$ exactly when $f_A(s)=g_{A^c}(t)$ for all $A\subseteq N$, $s\in S^+$, and $t\in S^-$. For each $A$ the common value is a constant $k_A\in\{0,1\}$. Taking $A=N$ and $A=\emptyset$ shows that $E$ contains $S^+$ and excludes $S^-$. A constant of one means that $A$ forces $E$ at every positive profile. A constant of zero means that $A^c$ forces $E^c$ at every negative profile. Conversely, either forcing property, together with the intersection inequality, gives equality for that $A$.

For a binding cut, $k_A$ is increasing in $A$, with $k_\emptyset=0$ and $k_N=1$. At general alignment its normalized value is $\mathbb E_\alpha k_A-\mathbb E_{1-\alpha}k_A$. The expectation of a nonconstant increasing Boolean function under independent inclusion is strictly increasing on $(0,1)$: couple the two inclusion rates by independent uniform draws, and with positive probability every draw lies between them. The cut therefore rules out jamming at every $\alpha>1/2$. If no proper nonempty cut binds, all such cuts are strictly negative at $1/2$. Finiteness and continuity preserve these inequalities on a common interval above $1/2$. The empty and full cuts vanish identically.
\end{proof}

To prove Proposition~\ref{prop:pivotal}, the absence of ties makes $E=S^+$ the only candidate. If the sign depends on just one coordinate $i$, every $A$ containing $i$ forces $E$ on positive profiles and every $A^c$ containing $i$ forces its complement on negative profiles. If two coordinates are pivotal, let $A$ consist of one of them. Varying the other coordinate produces opposite signs in a single $A$-fiber, and varying the first produces opposite signs in a single $A^c$-fiber. Both forcing conditions fail. Since both signs occur and the domain is a product, at least one coordinate is pivotal. This proves the claim.

\paragraph{Proof at \lev{POOL}.}
Assume conditional independence. Necessity follows from the \lev{FULL} result and inclusion of the feasible strategies. For sufficiency, suppose two advisers are pivotal. We may drop uninformative marginal signals for this proof. Their truthful reports are state independent and jointly independent of the remaining signals, so they can be appended after jamming the remaining panel. Removing such signals preserves the pattern of strict signs and the pivotal advisers.

Write $T=\|D\|$ for total variation, with $\|H\|=\tfrac12\sum_z|H(z)|$ for a zero-mass signed measure $H$. Initially, in each misalignment configuration let each misaligned adviser use the sign-reversing kernel $B_i$ from Appendix~\ref{app:generalharm}. The kernel sends a positive signal to every negative label with positive probability, and conversely. A neutral signal can reach both classes. With all advisers misaligned, this gives the kernel $B=\bigotimes_i B_i$. At alignment $1/2$, the equally weighted sum over all configurations is zero because each marginal channel $(I+B_i)/2$ erases the state and the signals are conditionally independent. Give each configuration unit weight at $1/2$ and denote by $J$ the resulting signed report measure summed over the configurations with at least one aligned adviser. Thus $J=-DB$. If $\|J\|<T$, keep the strategies in these configurations fixed as alignment increases. The residual after division by the probability of full misalignment varies continuously and its variation remains below $T$ on an interval. The fully misaligned group can cancel it with a pooled reporting kernel, as in Appendix~\ref{app:generalharm}.

It remains to obtain a strict inequality when $\|DB\|=T$. Equality means that inputs with opposite signs of $D$ never have overlapping output supports under $B$. Fix all coordinates except $i$. If adviser $i$ has a neutral signal, an input with that signal shares an output with each other input on the same fiber. Since $D$ has no zeros, its sign must be constant along the fiber. Repeating this for every fiber shows that $i$ is never pivotal. Also, among profiles with no neutral signals, the sign of $D$ is constant whenever the marginal sign of every coordinate is fixed, since all profiles in such a rectangle share the same output support. Consequently the sign can be written as a Boolean function $g$ of the marginal signs on the pivotal coordinates, where a positive joint sign corresponds to one. Conditional independence makes $g$ increasing: a positive marginal signal has a greater likelihood ratio than a negative one, and the joint likelihood ratio is the product of the marginal ratios, with the same weak ordering at the endpoints. Coordinates with a neutral value are nonpivotal, so they can be replaced by nonneutral values when evaluating $g$.

On every report vector with no neutral entries the residual $J=-DB$ is nonzero. Let $h$ be the indicator of its positive part. For such reports,
\[
 h(z)=1-g(-\operatorname{sgn} d(z)),
\]
where $d(z)$ denotes the vector of signed marginals evaluated at the report vector and $g$ only uses pivotal coordinates. In particular, $h$ is increasing in those marginal signs. Choose a pivotal adviser $i$ and a signal vector $x_{-i}$, with no neutral values, at which $i$ can switch the sign of $D(x_{-i},s_i)$. In the configuration in which only $i$ is aligned, the coalition can identify this $x_{-i}$. Under its initial kernel, each of its reports has the opposite marginal sign to the corresponding input. At any such pooled report, the event $h=1$ occurs exactly when $d_i(s_i)>0$. The signed contribution of this profile of pooled signals to the positive part of $J$ is therefore
\[
 \sum_{s_i:\,d_i(s_i)>0}D(x_{-i},s_i)>0 .
\]
Every term with $d_i(s_i)<0$ is strictly negative. As $h$ has at least two pivotal coordinates, there is some nonneutral report vector of the coalition for which $h$ is constant in adviser $i$'s report. Otherwise, by monotonicity, $h$ would equal the indicator of a positive marginal sign for $i$ on every fiber. If the coalition sends such a fixed vector when it sees $x_{-i}$, its contribution at this input is either zero or the sum of all $D(x_{-i},s_i)$. Both are strictly smaller than the displayed sum.

Mix this change into the initial strategy with a small positive probability. The perturbation uses only the coalition's own signals and only affects nonneutral report vectors, because $i$ is pivotal and has no neutral signal. Every affected residual cell has a strict sign, so these signs persist for small perturbations. The positive mass of $J$ therefore strictly decreases, leaving $\|J\|<T$. This completes the proof.

\section{Information flow}\label{app:flowsec}

\subsection{Observation structures and closed sets}\label{app:flow}

Order the advisers $1,\dots,n$ and write $[k]=\{1,\dots,k\}$. An \emph{observation structure} assigns to each set $M$ of misaligned advisers and each $i\in M$ a set $I_i(M)\subseteq N$ containing $i$, and to each adviser a set $G_i\subseteq N$ containing $i$. A misaligned adviser $i$ observes $s_{I_i(M)}$, the statuses of the advisers in $G_i$, and the shared seed $\lambda$. The procedures of Section~\ref{sec:model} and Appendix~\ref{app:levels} are examples. \lev{OWN} has $I_i=G_i=\{i\}$. \lev{ISO} has $I_i=\{i\}$ and $G_i=N$. \lev{POOL} has $I_i(M)=M$ and $G_i=N$. \lev{FULL} has $I_i=G_i=N$.

Under sequential consultation each adviser files before the next gathers evidence. We study two structures:
\[
 \lev{SEQPOOL}:\ I_k(M)=M\cap[k],\qquad \lev{SEQFULL}:\ I_k(M)=[k].
\]
Misaligned advisers either know all statuses, $G_k=N$, or only the statuses of advisers up to themselves, $G_k=[k]$. The second variant fits hiring in sequence. All results in this appendix hold for both variants unless stated otherwise. Under a \emph{forwarding policy}, the decision maker sends adviser $k$ a message that depends on the reports of advisers $1,\dots,k-1$ and on her own randomization. Aligned advisers report their own signals whatever they receive.

Call $N'\subseteq N$ \emph{closed} if, for every $i\in N'$ and every $M\ni i$, the set $I_i(M)$ is contained in $N'$ and depends on $M$ only through $M\cap N'$. A closed set inherits the structure $I'_i(M')=I_i(M')$ for $M'\subseteq N'$ and $G'_i=G_i\cap N'$. Under \lev{OWN} and \lev{ISO} every set is closed. Under \lev{POOL} no proper nonempty subset is closed, since the signals of dropped misaligned advisers reach retained misaligned advisers. Under \lev{SEQPOOL} and \lev{SEQFULL} every initial segment $[m]$ is closed, and it inherits the same sequential structure.

\begin{proposition}[Closed sets]\label{prop:closedmono}
Let alignment be independent and let the signals have any joint distribution. If $N'$ is closed, then $V^*(N)\ge V^*(N')$ and $\MVA(N)\le\MVA(N')$, where the $N'$-problem uses the inherited structure.
\end{proposition}

\begin{proof}
Let the decision maker ignore the reports outside $N'$ and use an optimal (or $\delta$-optimal) rule of the $N'$-problem. A retained misaligned adviser $i$ reports as a function of $s_{I_i(M)}$, $M\cap G_i$ and $\lambda$. By closedness, $s_{I_i(M)}=s_{I'_i(M\cap N')}$. Split $M\cap G_i$ into $M\cap G_i\cap N'$ and $M\cap G_i\setminus N'$. The set $M\setminus N'$ is independent of $(\omega,s,M\cap N',\lambda)$. In the $N'$-problem, let the shared seed be $(\lambda,Z)$, where $Z$ is an independent copy of $M\setminus N'$, and let adviser $i$ use $Z\cap G_i$ in place of $M\cap G_i\setminus N'$. The joint distribution of the state, the retained signals and statuses, and the retained reports is unchanged. The rule therefore keeps its guarantee. A profile that jams $N$ induces in this way a profile of the $N'$-problem whose report distribution is the marginal of a state-independent distribution, so it jams $N'$.
\end{proof}

Theorem~\ref{thm:flow} is Proposition~\ref{prop:closedmono}, stated in the notation of this appendix. Corollary~\ref{cor:flow}(a) is the case $I_i=\{i\}$, and Corollary~\ref{cor:flow}(b) is the case of initial segments under \lev{SEQPOOL} and \lev{SEQFULL}. The proposition also shows why pooling differs: the harm in Theorem~\ref{thm:generalharm} requires evidence to reach an adviser whose report the decision maker would otherwise keep.

\subsection{Thresholds under isolation}\label{app:isothreshold}

\begin{corollary}[Jamming under isolation]\label{cor:isolatedthreshold}
At \lev{OWN} and \lev{ISO}, or any level where a misaligned adviser sees his own signal and at most the alignment statuses in addition,
\[
\MVA_\ell\le \min_i \MVA(\Pi_i).
\]
Under conditional independence equality holds, and the common threshold is $1/2$ if at least one marginal experiment is informative.
\end{corollary}

\begin{proof}
A profile that jams the panel also jams each individual report. Averaging over statuses and the seed gives a feasible single-adviser kernel, so jamming requires $\alpha\le\MVA(\Pi_i)$ for every $i$. Under conditional independence, whenever $\alpha\le\min_i\MVA(\Pi_i)$, every misaligned adviser can apply a single-adviser jamming kernel with independent randomization (Lemma~\ref{lem:interval}). The joint report distribution is then a product of state-independent marginals. The binary-state threshold follows from the single-adviser result.
\end{proof}

With conditionally independent signals, neither coordination nor knowledge of alignment statuses raises the isolated threshold. For an informative pair, the threshold rises above $1/2$ at \lev{POOL} exactly when $T>T_{\max}$ (Theorem~\ref{thm:generalharm}). With correlated signals, equality in the corollary can fail because the joint report distribution can remain informative even when every marginal is state independent. In the four-signal example in Online Appendix~\ref{app:exchnegative}, each adviser alone has threshold $1/2$, but even under \lev{POOL} the threshold is strictly below $1/2$. The thresholds under \lev{ISO} and \lev{OWN} are weakly lower still.

Even with correlated signals, adding isolated advisers can only lower the jamming threshold, since a profile that jams the whole panel also jams every subpanel (Theorem~\ref{thm:flow}).

\section{Large panels}\label{app:largepanels}

\subsection{Proof of Theorem~\ref{cor:ci}}

Part~(i) holds because Lemma~\ref{lem:sep} gives identification above $\alpha^*$ at every level. Part~(ii) is Theorem~\ref{thm:exchangeable}(i) with the two distributions $\Pi_1$ and $\Pi_0$: their contamination sets intersect when $\alpha(1+\tau)\le1$, and sending both distributions to a common frequency makes $X$ independent of the state. Appendix~\ref{app:large} gives exponential rates for both parts. Part~(iii) is proved in Appendix~\ref{app:large}, under ``Isolated evidence with general payoffs.'' Proposition~\ref{prop:ciguess} combines Theorem~\ref{thm:exchangeable}(ii) with the chain characterization in Appendix~\ref{app:exactchain}, which also proves the erasure formula~\eqref{eq:erasureL}.

\subsection{Conditionally independent panels}\label{app:large}

\paragraph{Notation.} For a signed measure $H$ on a finite set with total mass zero, write $\|H\|=\frac12\sum|H|$, so that $\TV(P,Q)=\|P-Q\|$. In this subsection, $d=\Pi_1-\Pi_0$ denotes the single-adviser evidence and $E=\{s:\Pi_1(s)>\Pi_0(s)\}$, so that $\tau=d^+(\mathcal S)=d^-(\mathcal S)=d(E)$. Let $\chi=\sum_s\sqrt{\Pi_1(s)\Pi_0(s)}<1$ and $\|u\|=\max_{a,\omega}|u(a,\omega)|$. A profile $\beta$ (convexified over the shared seed) induces report distributions $R^\beta_\omega$ on $S^n$, with Bayesian value $W(\beta)$. Aligned advisers report $r_i=s_i$.

\subsubsection{Lemmas on values}

\begin{lemma}[Value and total variation]\label{lem:val}
\begin{enumerate}[label=(\alph*),leftmargin=*]
\item For every profile $\beta$,
\[
V^*_\ell(n)\le W(\beta)\le V_0+2\|u\|\,\TV(R^\beta_1,R^\beta_0).
\]
\item Suppose some decision rule produces a guess $\hat\omega$ with $\Pr(\hat\omega\ne\omega)\le\eta$ against every level-$\ell$ profile. Then $V^*_\ell(n)\ge\Vfull-2\|u\|\eta$.
\item In the guessing problem, $W(\beta)=\tfrac12\big(1+\TV(R^\beta_1,R^\beta_0)\big)$, and hence
\[
V^*_\ell(n)=\tfrac12\Big(1+\min_\beta\TV(R^\beta_1,R^\beta_0)\Big).
\]
\end{enumerate}
\end{lemma}

\begin{proof}
(a) The first inequality holds because the decision maker's rule is fixed before $\beta$ is chosen. For the second, write $R_1=R_0+(R_1-R_0)$ in
\[
W=\sum_r\max_a\big[\mu_0R_1(r)u(a,1)+(1-\mu_0)R_0(r)u(a,0)\big].
\]
The terms in $R_0$ sum to $\sum_rR_0(r)U(\mu_0)=V_0$, and the remainder is at most $\mu_0\|u\|\sum_r|R_1(r)-R_0(r)|\le2\|u\|\TV$.

(b) Take an action that is optimal in state $\hat\omega$. The loss relative to $\Vfull$ is at most $2\|u\|$ on the event $\{\hat\omega\ne\omega\}$.

(c) The first statement is the standard formula for the best guessing accuracy between two distributions. The second follows from the minimax identity $V^*_\ell(n)=\min_\beta W(\beta)$.
\end{proof}

\begin{lemma}[Identification above the threshold]\label{lem:sep}
Let $\alpha>\alpha^*$ and $\gamma=\alpha\tau-(1-\alpha)>0$. The decision maker forms the empirical distribution $\hat\mu$ of the $n$ reports and guesses the state $\omega$ that minimizes the total-variation distance from $\hat\mu$ to
\[
A_\omega=\{\alpha\Pi_\omega+(1-\alpha)q:\ q\in\Delta(\mathcal S)\}.
\]
Against every profile at every level, the error probability is at most a sequence $\zeta_n\to0$ that does not depend on the profile.
\end{lemma}

\begin{proof}
\emph{Separation.} For $q,q'\in\Delta(\mathcal S)$,
\[
\|\alpha\Pi_1+(1-\alpha)q-\alpha\Pi_0-(1-\alpha)q'\|\ \ge\ \alpha\tau-(1-\alpha)\|q-q'\|\ \ge\ \gamma,
\]
so the two sets are at distance at least $\gamma$.

\emph{Concentration.} Let $k$ be the number of aligned advisers, $\hat\nu$ the empirical distribution of their signals, and $\hat q$ the empirical distribution of the misaligned advisers' reports. Assign any fixed distribution to an empty group. Then $\hat\mu=(k/n)\hat\nu+(1-k/n)\hat q$, and the point $x=\alpha\Pi_\omega+(1-\alpha)\hat q$ lies in $A_\omega$. We have
\[
\hat\mu-x=(k/n)(\hat\nu-\Pi_\omega)+(k/n-\alpha)(\Pi_\omega-\hat q),\qquad\text{so}\qquad
\|\hat\mu-x\|\le\|\hat\nu-\Pi_\omega\|+|k/n-\alpha|.
\]
Alignment and aligned signals are drawn by nature, independently of the adversary, so the right side has a distribution that does not depend on the profile. Let $\zeta_n$ bound the probability in either state that the right side exceeds $\gamma/3$, counting $k=0$ as an error. This bound can be taken exponentially small. Indeed, Hoeffding's inequality gives exponential bounds for $k<\alpha n/2$ and for $|k/n-\alpha|>\gamma/6$. Conditional on any $k\ge\alpha n/2$, the same inequality applied to each signal frequency, followed by a union bound over the finite alphabet, gives a uniform exponential bound for $\|\hat\nu-\Pi_\omega\|>\gamma/6$. Outside this event, $\hat\mu$ is within $\gamma/3$ of $A_\omega$ and hence at least $2\gamma/3$ from $A_{1-\omega}$, so the guess is correct.
\end{proof}

\begin{lemma}[Lower semicontinuity]\label{lem:lsc}
Bayesian value on the report simplex is lower semicontinuous under weak convergence of the joint distribution of the state and the observation.
\end{lemma}

\begin{proof}
Bayesian value is the supremum of payoffs from continuous randomized rules with finitely many actions, and each such payoff is continuous under weak convergence. To see that these rules suffice, take a finite net in the compact set of payoff vectors $(u(a,0),u(a,1))$ and choose one action for each point in the net. Then approximate the resulting finite-action rule in $L^1$ of the prior-predictive distribution by continuous randomized rules, using regularity of probability measures on the compact simplex and projection onto the action-probability simplex.
\end{proof}

\subsubsection{Rates and general payoffs}

\paragraph{Pooled evidence.} With conditionally independent signals the latent distribution is $\Pi_\omega$, so Theorem~\ref{cor:ci}(ii) is Theorem~\ref{thm:exchangeable}(i) with the two distributions $\Pi_1$ and $\Pi_0$. Let $c=\alpha/(1-\alpha)$, so that $c\tau\le1$, fix any $\nu\in\Delta(\mathcal S)$, and set
\[
q_1=cd^-+(1-c\tau)\nu,\qquad q_0=cd^++(1-c\tau)\nu.
\]
These are distributions with $\alpha\Pi_1+(1-\alpha)q_1=\alpha\Pi_0+(1-\alpha)q_0$, the state-dependent report distributions behind the blinding threshold of \citet{MaranoMattaTong2009}. If the coalition guesses the state by a likelihood-ratio test on its own signals and each member reports an independent draw from $q$ at the guessed state, the guess errs with probability at most $\mathbb E\chi^{|M|}=(\alpha+(1-\alpha)\chi)^n$ by the Chernoff bound. The coupling in the proof of Theorem~\ref{thm:exchangeable}(i) and Lemma~\ref{lem:val}(a) then give $V^*_{\lev{POOL}}(n)\le V_0+4\|u\|(\alpha+(1-\alpha)\chi)^n$. Above $\alpha^*$, Lemmas~\ref{lem:sep} and~\ref{lem:val}(b) give $V^*_\ell(n)\ge\Vfull-2\|u\|\zeta_n$ at every level.

\paragraph{Isolated evidence with general payoffs.} Let $1/2<\alpha\le\alpha^*$ and suppose $U$ is strictly convex. As in Section~\ref{sec:ci}, the coalition draws a fair coin $J\in\{0,1\}$ independently of everything else. Each misaligned adviser ignores his signal and independently draws a report from $q_J$. Conditional on $J=\omega$, the reports are independent draws from the same distribution in either state. Even if the decision maker learns whether $J=\omega$ and observes the state whenever $J\ne\omega$, her payoff is only $(V_0+\Vfull)/2<\Vfull$. This bounds every isolated panel from above. Retaining one informative adviser guarantees strictly more than $V_0$, so monotonicity gives Theorem~\ref{cor:ci}(iii).

\subsubsection{Exact guessing accuracy from chains}\label{app:exactchain}

Let $\mathcal K$ be the compact set of stochastic matrices on $\mathcal S$ and write $x_\omega(K)=\alpha\Pi_\omega+(1-\alpha)\Pi_\omega K$, the frequency $x_\alpha(\Pi_\omega,K)$ of Theorem~\ref{thm:exchangeable}(ii). For a distribution $\xi$ on $\mathcal K$, let $W_\infty(\xi)$ be the Bayesian value of observing $x_\omega(K)$ when $K\sim\xi$ is independent of the state. By Theorem~\ref{thm:exchangeable}(ii), the isolated limit is $\inf_\xi W_\infty(\xi)$.

The longest chain length is well defined for $\alpha>1/2$. To see this, let $\varphi(x)=x(E)$ where $E=\{s:\Pi_1(s)>\Pi_0(s)\}$. For every kernel,
\[
 \varphi(x_1(K))-\varphi(x_0(K))
 =\alpha\tau+(1-\alpha)\sum_s d(s)K(E\mid s)\ge(2\alpha-1)\tau>0 .
\]
The $L+1$ points along a chain are therefore distinct and increase in $\varphi$ by at least $(2\alpha-1)\tau$ per link. All of their values lie in the interval from $\alpha\Pi_0(E)$ to $\alpha\Pi_1(E)+1-\alpha$. This bounds $L$ above by $[1-\alpha(1-\tau)]/[(2\alpha-1)\tau]$.

\begin{proof}[Proof of Proposition~\ref{prop:ciguess}]
Write $x_\omega\#\xi$ for the distribution of $x_\omega(K)$ when $K\sim\xi$. In the guessing problem,
\[
 W_\infty(\xi)=\tfrac12+\tfrac12\TV(x_1\#\xi,x_0\#\xi),
\]
so it suffices to show that $\min_\xi\TV(x_1\#\xi,x_0\#\xi)=1/L^*$.

\emph{Upper bound.} Let $K_1,\dots,K_{L^*}$ be a longest chain and let $\xi$ be uniform on it. Then
\[
x_1\#\xi-x_0\#\xi=\tfrac1{L^*}\big(\delta_{x_1(K_{L^*})}-\delta_{x_0(K_1)}\big),
\]
because each intermediate point carries mass $1/L^*$ in both states. Hence the total variation is at most $1/L^*$.

\emph{Lower bound.} For an observation $x$, let $h(x)$ be the largest $m$ for which some chain $K_1,\dots,K_m$ ends with $x_1(K_m)=x$, and set $h(x)=0$ if there is none. The preceding bound on chain length shows that $h$ takes values in $\{0,\dots,L^*\}$. A chain of length at least $m$ has a suffix of length $m$ with the same endpoint. For each $m\ge1$, the set of chains of length $m$ is compact, since it is defined by continuous equations on $\mathcal K^m$, so $\{h\ge m\}$ is a continuous image of a compact set and $h$ is Borel. For every kernel $K$, appending $K$ to a longest chain ending at $x_0(K)$ (or starting a chain with $K$ if $h(x_0(K))=0$) gives
\[
h(x_1(K))\ \ge\ h(x_0(K))+1.
\]
Hence, for every $\xi$, $\mathbb E_\xi[h(x_1(K))]-\mathbb E_\xi[h(x_0(K))]\ge1$. Since $h$ takes values in an interval of length $L^*$, the left side is at most $L^*\,\TV(x_1\#\xi,x_0\#\xi)$, so the total variation is at least $1/L^*$.

\emph{At and near the threshold.} A chain of length two exists exactly when the neighborhoods $A_0$ and $A_1$ in Lemma~\ref{lem:sep} intersect. Any common frequency can be generated by two constant kernels, one for each state. Thus $L^*\ge2$ exactly when $\alpha\le\alpha^*$. At $\alpha^*$ the common frequency is unique. Indeed, equality across states requires the misaligned report distributions $q_0,q_1$ to satisfy $q_0-q_1=d/\tau$. Its positive and negative parts each have unit mass, so $q_0=d^+/\tau$ and $q_1=d^-/\tau$. These distributions have disjoint supports. Since $\tau<1$, at least one input has positive probability in both states, so $\Pi_0 K$ and $\Pi_1 K$ cannot have these disjoint supports for the same kernel $K$. The middle kernel of a three-link chain would have to reach the common frequency in both states. Hence $L^*=2$ at $\alpha^*$.

The set of $\alpha\in[1/2,1]$ admitting a chain of length three is closed, by compactness of the kernel space and continuity of the chain equalities. As it excludes $\alpha^*$, it excludes an interval immediately below $\alpha^*$. Throughout that interval the longest chain has length two. Finally, for each candidate $L$ and fixed $\alpha$, the chain constraints are linear in the entries of $K_1,\dots,K_L$, with the usual nonnegativity and row-sum constraints.
\end{proof}

\begin{proof}[Proof of the erasure formula~\eqref{eq:erasureL}]
Write a kernel's rows as $a=K(\cdot\mid1)$, $b=K(\cdot\mid0)$ and $z=K(\cdot\mid\varnothing)$. The input $1$ occurs only in state $1$ and the input $0$ only in state $0$, so
\[
\Pi_1K=\varepsilon a+(1-\varepsilon)z,\qquad \Pi_0K=\varepsilon b+(1-\varepsilon)z.
\]
Let $c=\alpha/(1-\alpha)>1$ and $w(m)=m(1)-m(0)\in[-1,1]$ for a distribution $m$ on reports. Denote the proposed chain length by $L_\varepsilon=1+\lfloor(1-\varepsilon)/(\varepsilon(c-1))\rfloor$.

\emph{Attainment.} Let a misaligned adviser reverse every revelation and on a blank report $1$ with probability $t$ and $0$ with probability $1-t$. Two such kernels with fill probabilities $t$ and $t'$ link, $x_1(K_t)=x_0(K_{t'})$, if and only if $t'=t+h$ with $h=(2\alpha-1)\varepsilon/((1-\alpha)(1-\varepsilon))$. The fill probabilities $0,h,2h,\dots$ stay in $[0,1]$ for $L_\varepsilon$ terms.

\emph{Upper bound.} Take a chain $K_1,\dots,K_L$ with $L\ge2$. For each intermediate point $x^{(j)}=x_1(K_j)=x_0(K_{j+1})$, define
\[
m^1_j=\frac{x^{(j)}-\alpha\Pi_1}{1-\alpha}=\varepsilon a_j+(1-\varepsilon)z_j,\qquad m^0_{j+1}=\frac{x^{(j)}-\alpha\Pi_0}{1-\alpha}=\varepsilon b_{j+1}+(1-\varepsilon)z_{j+1}.
\]
Then $m^0_{j+1}-m^1_j=c(\Pi_1-\Pi_0)$, so $w(m^0_{j+1})=w(m^1_j)+2c\varepsilon$. Also $m^1_{j+1}-m^0_{j+1}=\varepsilon(a_{j+1}-b_{j+1})$, so $w(m^1_{j+1})\ge w(m^0_{j+1})-2\varepsilon$. Combining,
\[
w(m^1_{j+1})\ \ge\ w(m^1_j)+2\varepsilon(c-1),\qquad j=1,\dots,L-2.
\]
At the ends, $w(m^1_1)\ge-1$, and $w(m^1_{L-1})=w(m^0_L)-2c\varepsilon\le1-2c\varepsilon$. Hence $2\varepsilon(c-1)(L-2)\le2-2c\varepsilon$, which rearranges to
\[
L\le1+\frac{1-\varepsilon}{\varepsilon(c-1)}=1+\frac{(1-\alpha)(1-\varepsilon)}{(2\alpha-1)\varepsilon}.
\]
Since $L$ is an integer, $L\le L_\varepsilon$.

\emph{Plateau.} $L_\varepsilon=2$ if and only if $\tfrac12<h\le1$. The condition $h\le1$ is equivalent to $\alpha\le1/(1+\varepsilon)$, and $h>\tfrac12$ is equivalent to $\alpha>(1+\varepsilon)/(1+3\varepsilon)$.
\end{proof}

\paragraph{Comparison with a single adviser.}
In the equal-prior guessing problem, one adviser at $\alpha>1/2$ guarantees $\tfrac12+(\alpha-\tfrac12)\tau$ by following the sign of the evidence, and the sign-reversal kernel in Appendix~\ref{app:generalharm} attains the bound. At $\alpha=\alpha^*$ this is $\tfrac12+\tfrac{\tau(1-\tau)}{2(1+\tau)}$. By Theorem~\ref{cor:ci} the pooled limit is $1/2$ up to $\alpha^*$ and one above it. Hence the greatest loss relative to one adviser for fixed $\tau$ is $\tau(1-\tau)/(2(1+\tau))$, attained at $\alpha^*$. Its derivative in $\tau$ has the sign of $1-2\tau-\tau^2$, so the maximum is $3/2-\sqrt2$ at $\tau=\sqrt2-1$. An erasure experiment of this quality attains the bound.

\subsection{Certified accuracy bounds for finite panels}\label{app:finitegap}

Set $\alpha=13/20$ and $\varepsilon=1/2$, and order reports as $(-,\varnothing,+)$, scored $(-1,0,1)$. Under isolation, guess the sign of the sum and use a fair guess at zero. To obtain this rule's exact worst-case accuracy at \lev{ISO}, fix the status profile and the shared seed. A misaligned revealer minimizes the decision maker's accuracy by reporting the opposite sign. The rule is monotone in every score and the other reports do not depend on his evidence. On a blank, each misaligned adviser uses a fixed score. By exchangeability of the evidence and symmetry of the rule across advisers, only the counts of the three scores used on blanks matter.

Write $k$ for the number of aligned advisers and $m_-,m_0,m_+$ for the numbers of misaligned advisers using the three scores on blanks, with $m_-+m_0+m_+=n-k$. The probability generating polynomials for the sum of scores, with a shift of one per adviser, are
\[
\begin{aligned}
 G_1(z)&=2^{-n}(z+z^2)^k\,2^{m_-}(1+z)^{m_0}(1+z^2)^{m_+},\\
 G_0(z)&=2^{-n}(1+z)^k(1+z^2)^{m_-}(z+z^2)^{m_0}(2z^2)^{m_+}.
\end{aligned}
\]
The conditional accuracy is $1/2$ plus half the sum of the coefficients of $G_1-G_0$ above degree $n$, counting the coefficient at $n$ at half weight. Minimize this quantity over the count triples for each $k$, then average over $k\sim\operatorname{Binomial}(n,13/20)$. This gives a lower bound on the robust value at both \lev{ISO} and \lev{OWN}.

At \lev{POOL}, let the misaligned advisers independently draw reports from $q_1=(13/14,1/14,0)$ or $q_0=(0,1/14,13/14)$ when the coalition knows the state, and from $(q_1+q_0)/2$ when it does not. If the coalition always knew the state, the report distribution would be a product with common marginal $(13/40,7/20,13/40)$ in either state. The actual distribution differs from this product only on the event of no misaligned revelation. In state~$1$ the subprobability vectors for this event under the hypothetical and actual strategies are, respectively,
\[
 s=(13/80,27/80,13/40),
 \qquad z=(13/160,27/80,65/160).
\]
The actual distribution thus adds $z^{\otimes n}-s^{\otimes n}$ to the hypothetical distribution. In state~$0$ use the reflected vectors, denoted $\bar z$ and $\bar s$. The total variation entering the Bayesian upper bound is
\[
 \frac12\sum_{i+j+k=n}\frac{n!}{i!\,j!\,k!}
 \left| z_-^i z_0^j z_+^k-s_-^i s_0^j s_+^k
       -\bar z_-^i\bar z_0^j\bar z_+^k+\bar s_-^i\bar s_0^j\bar s_+^k\right|.
\]
Here subscripts $-,0,+$ index the three report scores. Both computations use rational arithmetic.

For $5$ isolated reviews the worst-case accuracies of the sign rule conditional on $k=0,\ldots,5$ aligned reviewers, in order, are
\[
 \frac{1}{128}(2,14,43,71,110,126).
\]
Averaging over $k\sim\operatorname{Binomial}(5,13/20)$ gives $65080183/102400000=0.635548662109375$. Thus $5$ isolated reviews guarantee at least $63.55\%$ accuracy. The isolated lower bounds for $n=4,10,20$ are $61.96$, $66.95$, and $69.72\%$, rounded down. The pooled upper bounds are $57.90$, $53.36$, and $50.83\%$, rounded up. The exact gaps between these bounds at $n=10,20$ exceed $13.6$ and $18.9$ percentage points.

Why does majority rule fail to attain the isolated limit? Suppose misaligned reviewers reverse every conclusive finding and report ``unsafe'' on every blank. When the code is safe, all misaligned reviewers report ``unsafe,'' a share converging to $1-\alpha=0.35$. Only aligned reviewers with conclusive findings report ``safe,'' a share converging to $\alpha\varepsilon=0.325$. When the code is unsafe, the corresponding shares converge to $0.50$ and $0.175$. Thus in either state the probability of rejecting deployment tends to one, and accuracy under equal priors tends to $1/2$.

\subsection{Exchangeable panels: setup}\label{app:exchsetup}

Throughout this subsection and the next ones, $\mathcal S$ is a finite signal and report set, and a latent distribution $Q\in\Delta(\mathcal S)$ is drawn jointly with the state. Conditional on $Q$, signals are independent draws from $Q$, independent of the state. Statuses are independent across advisers with alignment probability $\alpha$, independently of the state, the latent distribution and the signals. For a zero-mass signed measure $H$ on $\mathcal S$ write $\|H\|=\frac12\sum_s|H(s)|$. Write $C=\max_\omega[\max_a u(a,\omega)-\min_a u(a,\omega)]$ for the largest range of payoffs in one state. A \emph{frequency kernel} assigns to each distribution $q$ a probability distribution $H_q$ on $A_\alpha(q)$. For a frequency kernel, $X$ denotes a frequency drawn from $H_Q$ given $(\omega,Q)$, so its distribution given $(\omega,Q)$ depends only on $Q$. Then $W(\alpha)=\inf_H B(X)$. A point $x$ lies in $A_\alpha(q)$ exactly when $x\ge\alpha q$ coordinatewise, so $A_{\alpha'}(q)\subseteq A_\alpha(q)$ for $\alpha'>\alpha$. Hence $W$ is nondecreasing in $\alpha$, and its right limit $W(\alpha+)$ exists.

Two facts are used repeatedly. First, conditional on $Q$, all signals are independent of the state. Under \lev{POOL} and \lev{FULL}, every misaligned adviser's information consists of signals, statuses and the seed. Hence, for every profile, the distribution of the report profile given $(\omega,Q)$ depends only on $Q$. Second, write $k$ for the number of aligned advisers, $\hat\nu$ for the empirical distribution of their signals, $\hat q$ for the empirical distribution of the misaligned reports (any distribution if no adviser is misaligned), and $\hat x=(k/n)\hat\nu+(1-k/n)\hat q$ for the empirical report frequency. The point $\alpha Q+(1-\alpha)\hat q$ lies in $A_\alpha(Q)$, and
\[
 \operatorname{dist}\big(\hat x,A_\alpha(Q)\big)\le\|\hat\nu-Q\|+|k/n-\alpha|.
\]
Given $Q$, the right side has a distribution that does not depend on the profile. Because $\mathcal S$ is finite, it converges to zero in probability uniformly in $Q$ and exponentially fast. We count the event $k=0$ as an error.

\subsection{Proof of Theorem~\ref{thm:exchangeable}(i) for finite support}\label{app:finitepool}

Let $\mathcal Q$ be the finite support of $Q$.

\paragraph{A finite reformulation.} Consider the problem in which the adversary, knowing $q$, sends a set $I\subseteq\mathcal Q$ with $q\in I$ and $\bigcap_{p\in I}A_\alpha(p)\ne\varnothing$, using a randomization that depends only on $q$, and the decision maker observes $I$. Its minimax value equals $W(\alpha)$. Given a frequency kernel, the set $I(X)=\{p\in\mathcal Q:X\in A_\alpha(p)\}$ is a feasible message and a function of $X$, so observing it is worth at most $B(X)$. Conversely, given a feasible message kernel, fix a representative frequency $x_I$ in each intersection $\bigcap_{p\in I}A_\alpha(p)$. Sending $x_I$ is a feasible frequency kernel, and observing $x_I$ is a garbling of observing $I$. The set problem has finitely many messages. The decision maker's rules form a compact convex set, the message kernels form a compact convex set, and the payoff is bilinear and continuous, so by the minimax theorem she has a rule $\sigma^*$ that guarantees $W(\alpha)$ against every feasible message kernel.

\paragraph{Lower bound.} For every subfamily $I\subseteq\mathcal Q$ with empty intersection, the function that maps $x$ to $\max_{p\in I}\operatorname{dist}(x,A_\alpha(p))$ is continuous and positive on the simplex, so it has a positive minimum. Let $\delta>0$ be smaller than all these minima. The decision maker forms $\hat I=\{p\in\mathcal Q:\operatorname{dist}(\hat x,A_\alpha(p))<\delta\}$. By the choice of $\delta$, the sets indexed by $\hat I$ have nonempty intersection. She applies $\sigma^*$ to $\hat I$, and takes any action if $\hat I$ is empty. Let $G$ be the event $\operatorname{dist}(\hat x,A_\alpha(Q))<\delta$. Define $\tilde I=\hat I$ on $G$ and $\tilde I=\{Q\}$ off $G$. Then $\tilde I$ always contains $Q$ and has nonempty intersection, and its distribution given $(\omega,Q)$ depends only on $Q$, by the first fact above. So $\sigma^*$ guarantees $W(\alpha)$ against $\tilde I$. Using $\hat I$ instead of $\tilde I$ changes the payoff only off $G$, by at most $C\Pr(G^c)$. By the second fact, $\Pr(G^c)\le\zeta_n$ for a sequence $\zeta_n\to0$ that does not depend on the profile. Hence $V^*(n)\ge W(\alpha)-C\zeta_n$ under \lev{POOL} and under \lev{FULL}.

\paragraph{Upper bound.} Fix $\eta>0$ and a frequency kernel $H$ with $B(X)\le W(\alpha)+\eta$. Consider the following \lev{POOL} profile. Set $m=\lfloor(1-\alpha)n/2\rfloor$. If $|M|\ge m\ge1$, the coalition uses only the first $m$ misaligned advisers in index order. It estimates $Q$ by the element $\hat q\in\mathcal Q$ closest in total variation to their empirical signal distribution. Otherwise it chooses a fixed $\hat q\in\mathcal Q$. Using the shared seed, the coalition draws $X$ from $H_{\hat q}$. Each misaligned adviser then reports an independent draw from $(X-\alpha\hat q)/(1-\alpha)$, which is a probability distribution because $X\in A_\alpha(\hat q)$.

Compare this profile with the ideal process that uses $Q$ in place of $\hat q$, with the same statuses, signals and draws. In the ideal process, conditional on $(Q,X)$, an aligned adviser reports a draw from $Q$ and a misaligned adviser a draw from $(X-\alpha Q)/(1-\alpha)$. Statuses are independent with probability $\alpha$, so the reports are independent draws from $X$. The ideal report profile is therefore a garbling of $X$, and its Bayesian value is at most $B(X)$. The actual and ideal processes produce the same reports unless $\hat q\ne Q$. Because $\mathcal Q$ is finite and its distributions are distinct, the coalition's estimate errs with probability at most $\Pr(|M|<m)+\max_q\Pr(\text{error}\mid q,m)$ for $m\ge1$. Both terms are exponentially small by concentration of the binomial count and of the empirical distribution based on $m$ draws, respectively. Indeed, for $|\mathcal Q|>1$ an error in the latter case requires an empirical distribution at least half the minimum pairwise distance from the truth. Hence $V^*_{\lev{POOL}}(n)\le W(\alpha)+\eta+C\Pr(\hat q\ne Q)$. The adversary has more options under \lev{FULL}, so the same bound holds there. Letting $n\to\infty$ and then $\eta\to0$ proves the theorem for finite support.

\subsection{Proof of Theorem~\ref{thm:exchangeable}(ii)}\label{app:isolimits}

\paragraph{Upper bound.} Fix a distribution $\xi$ of kernels. Let the shared seed draw $K\sim\xi$, and let each misaligned adviser apply $K$ to his own signal with private randomness. This is feasible under \lev{OWN}, and hence under \lev{ISO}. Conditional on $(Q,K)$, each report is aligned with probability $\alpha$ and drawn from $Q$, or misaligned and drawn from $QK$, independently across advisers. The reports are therefore independent draws from $x_\alpha(Q,K)$. Given this frequency, their distribution does not depend on $(\omega,Q,K)$, so the report profile is a garbling of $x_\alpha(Q,K)$. Every finite-panel value at either isolated level is at most $B(x_\alpha(Q,K))$.

\paragraph{Lower bound.} Take least favorable \lev{ISO} profiles. Condition on the status vector and the shared seed, and write $\bar K_n$ for the average reporting kernel of the misaligned advisers in that configuration. When all advisers are aligned, take $\bar K_n$ to be the identity. Its distribution $\xi_n$ does not depend on $(\omega,Q)$. Conditional on $Q$, the statuses and the seed, the reports are independent, since each misaligned adviser applies his kernel to his own signal. The empirical frequency therefore concentrates around $(k/n)Q+(1-k/n)Q\bar K_n$ uniformly in the profile, and this differs from $x_\alpha(Q,\bar K_n)$ by at most $|k/n-\alpha|$ in total variation. Along a subsequence attaining the lower limit of the values, take a further subsequence with $\xi_n$ converging weakly to some $\xi$. The joint distribution of the state and the empirical frequency then converges weakly to that of $(\omega,x_\alpha(Q,K))$ with $K\sim\xi$ independent of $(\omega,Q)$. Bayesian value is lower semicontinuous under this convergence (Lemma~\ref{lem:lsc}), and the decision maker can use the empirical frequency alone. Hence the lower limit of the values is at least $B(x_\alpha(Q,K))\ge\inf_{\xi'}B(x_\alpha(Q,K'))$. The values increase in $n$ under both isolated levels by Theorem~\ref{thm:flow}, since every set of advisers is closed under both, \lev{OWN} values are at least \lev{ISO} values, and the upper bound applies to both, so both converge to the infimum. In particular, the limits in Theorem~\ref{thm:exchangeable}(ii), Theorem~\ref{cor:ci}(iii) and Proposition~\ref{prop:ciguess} are the same under \lev{OWN}, the variant of isolation defined in Appendix~\ref{app:levels} in which misaligned advisers do not know one another's statuses.

\subsection{Proof of Corollary~\ref{cor:matching}}

For binary states, even with general payoffs, the finite reformulation in Appendix~\ref{app:finitepool} can be restricted to singletons and pairs. To see this, fix a positive-probability message $I$ with posterior $p$, and write $p_q=\Pr(\omega=1\mid Q=q)$. The conditional distribution of $Q$ given $I$ lies in
\[
 \Big\{\lambda\in\Delta(I):\ \sum_{q\in I}\lambda_q p_q=p\Big\}.
\]
Each extreme point has at most two positive entries, since any three columns $(1,p_q)$ are linearly dependent. Decompose the conditional distribution into extreme points and split the mass of $I$ accordingly. This preserves each type's total mass and gives each new message posterior $p$. Its support is feasible since it is a subset of $I$. Merging messages with identical supports can only lower Bayesian value. Thus pairwise intersections suffice. In equal-prior guessing, we can further reduce the problem to matching the signed masses of opposite signs.

For a frequency kernel $H$, the distribution of $X$ in state $\omega$ is $\sum_q\mu_\omega(q)H_q$. The difference between the two state-conditional distributions is $\sum_qD(q)H_q$ with $D=\mu_1-\mu_0$. Distributions with $D(q)=0$ cancel. In the guessing problem, $B(X)=\frac12+\frac12\TV$, where $\TV$ is the positive mass of this difference.

Take a maximum matching $f(q,p)$ along the allowed edges. For each allowed edge, fix a frequency $x_{qp}\in A_\alpha(q)\cap A_\alpha(p)$. Let a positive distribution $q$ put mass $f(q,p)/D(q)$ on $x_{qp}$ for each $p$ and its remaining mass on any point of $A_\alpha(q)$, and treat negative distributions symmetrically. Matched masses cancel at the points $x_{qp}$, so the positive mass of the difference is at most $T_Q-m_\alpha$.

Conversely, take any frequency kernel. Write\[ P=\sum_{q:D(q)>0}D(q)H_q,\qquad N=\sum_{p:D(p)<0}|D(p)|H_p,\]so that the difference is $P-N$ and both measures have total mass $T_Q$. The positive mass of $P-N$ is $T_Q$ minus the total mass of $P\wedge N$, the largest measure below both. Split $P\wedge N$ among pairs by
\[
 f(q,p)=\int\frac{D(q)\,dH_q}{dP}\cdot\frac{|D(p)|\,dH_p}{dN}\,d(P\wedge N).
\]
These masses sum to the total mass of $P\wedge N$. If $f(q,p)>0$, the supports of $H_q$ and $H_p$ meet. Both supports lie in the closed sets $A_\alpha(q)$ and $A_\alpha(p)$, so the pair is an allowed edge. Summing $f(q,p)$ over $p$ gives at most $D(q)$, and summing over $q$ gives at most $|D(p)|$. Thus $f$ is a feasible matching, the total mass of $P\wedge N$ is at most $m_\alpha$, and the positive mass of the difference is at least $T_Q-m_\alpha$. Finally, $A_\alpha(q)\cap A_\alpha(p)\ne\varnothing$ exactly when some distribution dominates both $\alpha q$ and $\alpha p$, that is, when $\alpha\sum_s\max\{q(s),p(s)\}\le1$, which is $\alpha(1+\TV(q,p))\le1$.

\subsection{Common evidence and the proof of Corollary~\ref{cor:diversity}}\label{app:sharedproof}

\begin{proposition}[Common evidence]\label{prop:shared}
\begin{enumerate}[label=(\roman*),leftmargin=*]
\item Suppose each adviser's signal reveals a common component $Z$, that is, $g_i(s_i)=Z$ for known functions $g_i$. If $\alpha>1/2$, then under every procedure the guarantee is at least the Bayesian value of $Z$, up to a term that vanishes as the panel grows.
\item Suppose all advisers observe one common signal drawn from $\Pi_\omega$. In the equal-prior guessing problem, under every procedure, the limiting accuracy is $1/2+\tau/2$, the value of the common signal, for $\alpha>1/2$. For $\alpha\le1/2$, some profile jams the panel at every $n$, so the accuracy is $1/2$.
\end{enumerate}
\end{proposition}

\paragraph{Part (i).} Let the decision maker take the majority value of $g_i(r_i)$ when one exists, and act optimally on it as if it were $Z$. If there is no majority, she takes any action. Every aligned adviser reports $s_i$, so $g_i(r_i)=Z$ for all of them. On the event that aligned advisers form a strict majority, the majority value is therefore $Z$, whatever the misaligned advisers report under any procedure. This event is independent of the state and the signals and has probability tending to one when $\alpha>1/2$. The guarantee is therefore at least the Bayesian value of $Z$ minus $2\|u\|$ times the probability that the event fails.

\paragraph{Part (ii).} Let all advisers observe the common signal $Z$ drawn from $\Pi_\omega$, and write $d=\Pi_1-\Pi_0$ and $\tau=\TV(\Pi_1,\Pi_0)$. If $\tau=0$, every report profile is independent of the state and the guarantee is $1/2$. Henceforth suppose $\tau>0$.

\paragraph{Alignment above $1/2$.} Aligned advisers form a strict majority with probability tending to one, and on that event the majority report is $Z$. Acting on the majority report therefore approaches the value of observing $Z$, which in the equal-prior guessing problem is $1/2+\TV(\Pi_1,\Pi_0)/2=1/2+\tau/2$. No profile does better, because every report is a function of $Z$, the statuses and the seed, which are independent of the state given $Z$.

\paragraph{Finite panels.} In the equal-prior guessing problem, the guarantee with $n$ advisers is exactly
\[
 \frac12+\frac{\tau}{2}\big[\Pr(B_n>n/2)-\Pr(B_n<n/2)\big],\qquad B_n\sim\mathrm{Bin}(n,\alpha),
\]
for $\alpha>1/2$, under every procedure. In particular, $\tau=1/2$ and $\alpha=0.65$ give $68.53\%$ for $n=13$ after rounding.

To prove the lower bound, score each report by the sign of $d$ and guess by the sum of scores, breaking ties fairly. Conditional on $Z=z$ with $d(z)>0$, the probability of guessing one is at least $\Pr(B_n>n/2)+\Pr(B_n=n/2)/2$. For $d(z)<0$ it is at most the complementary probability. Weighting by $d(z)$ gives the claimed advantage over chance.

For the upper bound, all misaligned advisers send the same counterfeit. For $d(Z)>0$ draw it from $d^-/\tau$, for $d(Z)<0$ draw it from $d^+/\tau$, and otherwise report truthfully. The common mass of $\Pi_0$ and $\Pi_1$ cancels. On the remaining mass $\tau$, draw independent labels $p\sim d^+/\tau$ and $q\sim d^-/\tau$. Each position shows $p$ with probability $\alpha$ in state~$1$ and $1-\alpha$ in state~$0$, and $q$ otherwise, independently conditional on the labels. Even revealing both labels leaves just the count of $p$ as a sufficient statistic. Comparing the two binomial distributions gives total variation $\Pr(B_n>n/2)-\Pr(B_n<n/2)$ on this remaining mass, proving the bound.

For $\alpha\le1/2$, use the same common counterfeit, but let each misaligned adviser send it independently with probability $1/[2(1-\alpha)]$ and tell the truth otherwise. Conditional on $p,q$, each label now appears with probability $1/2$ in either state, so the profile jams.

\paragraph{Proof of Corollary~\ref{cor:diversity}.} Keeping the first independent draw and copying it to every position gives the fully shared experiment. For $1/2<\alpha\le\alpha^*$, Theorem~\ref{cor:ci}(ii) gives $V_0$ under pooling and full access with independent evidence. With fully shared evidence, the majority argument above gives the Bayesian value of one draw in the limit for every decision problem. No strategy can yield more because reports are independent of the state given that draw. An informative draw is worth $1/2+\tau/2>1/2$ in the guessing problem and strictly more than $V_0$ when $U$ is strictly convex.

\subsection{The copy-or-redraw panel for a general experiment}\label{app:diversityproof}

Throughout this subsection, assume $0<\tau<1$ and that neither $\Pi_0$ nor $\Pi_1$ is concentrated on a single signal.

Write $d=\Pi_1-\Pi_0$, $Z^+=\{z:d(z)>0\}$ and $Z^-=\{z:d(z)<0\}$, so that $d^+(Z^+)=d^-(Z^-)=\tau$. A signal value $z\in Z^+$ that everyone shares can be confused with independent evidence of state~$0$ only if $\alpha(2-\Pi_0(z))\le1$, and symmetrically for $z\in Z^-$. Define the \emph{cross threshold}
\[
 \alpha_\times=\max\Big\{\max_{z\in Z^+}\frac1{2-\Pi_0(z)},\ \max_{z\in Z^-}\frac1{2-\Pi_1(z)}\Big\}.
\]
For erasure signals, $\alpha_\times=1/2$, since a conclusive finding never occurs in the other state.

\begin{proposition}[Copy or redraw]\label{prop:copyredraw}
Consider the copy-or-redraw panel of Section~\ref{sec:diversity} and the equal-prior guessing problem. Then $1/2\le\alpha_\times\le\alpha^*$, and:
\begin{enumerate}[label=(\roman*),leftmargin=*]
\item The truthful benchmark $1-\rho(1-\tau)/2$ strictly decreases in $\rho$.
\item Under pooling, for $1/2<\alpha\le\alpha^*$, the limiting accuracy is nondecreasing in $\rho$, rising from $1/2$ at $\rho=0$ to $1/2+\tau/2$ at $\rho=1$. For $\alpha_\times<\alpha\le\alpha^*$ it equals $1/2+\rho\tau/2$. For $\alpha>\alpha^*$ it equals the truthful benchmark and strictly decreases in $\rho$.
\item Under isolation, for $\alpha>1/2$, the limiting accuracy is at most $1/2+\rho\tau/2+(1-\rho)/(2L^*)$, with equality for $\alpha>\alpha_\times$. For $\alpha_\times<\alpha\le\alpha^*$, sharing therefore raises the isolated guarantee if $\tau>1/L^*$ and lowers it if $\tau<1/L^*$.
\end{enumerate}
\end{proposition}

\paragraph{The cross threshold.} Each term in the definition of $\alpha_\times$ is at least $1/2$. For $z\in Z^+$, $1-\Pi_0(z)\ge1-\Pi_0(Z^+)\ge\Pi_1(Z^+)-\Pi_0(Z^+)=\tau$, so $1/(2-\Pi_0(z))\le1/(1+\tau)=\alpha^*$. The same argument applies to $Z^-$, so $1/2\le\alpha_\times\le\alpha^*$.

\paragraph{The latent distributions.} In the copy-or-redraw panel, the latent distribution in state $\omega$ is $\delta_z$ with probability $\rho\Pi_\omega(z)$ and $\Pi_\omega$ with probability $1-\rho$. These distributions are distinct, because neither $\Pi_\omega$ is concentrated on one signal and $\Pi_1\ne\Pi_0$. Their signed masses are $\rho d(z)$ for $\delta_z$, $1-\rho$ for $\Pi_1$ and $-(1-\rho)$ for $\Pi_0$, so $T_Q=\rho\tau+1-\rho$. The relevant total variations are $\TV(\delta_z,\delta_{z'})=1$ for $z\ne z'$, $\TV(\Pi_1,\Pi_0)=\tau$, $\TV(\delta_z,\Pi_0)=1-\Pi_0(z)$ and $\TV(\delta_z,\Pi_1)=1-\Pi_1(z)$.

\paragraph{Proof of Proposition~\ref{prop:copyredraw}(i).} Observing $Q$ reveals the state when $Q\in\{\Pi_1,\Pi_0\}$ and reveals $Z$ otherwise. The truthful accuracy is therefore $(1-\rho)+\rho(1/2+\tau/2)=1-\rho(1-\tau)/2$, which strictly decreases in $\rho$ because $\tau<1$.

\paragraph{Proof of part (ii).} Let $\alpha>1/2$ and apply Corollary~\ref{cor:matching}. No two point masses are connected. A positive point mass $\delta_z$, $z\in Z^+$, is connected to $\Pi_0$ exactly when $\alpha(2-\Pi_0(z))\le1$. The distribution $\Pi_1$ is connected to a negative point mass $\delta_z$, $z\in Z^-$, exactly when $\alpha(2-\Pi_1(z))\le1$. The distributions $\Pi_1$ and $\Pi_0$ are connected exactly when $\alpha\le\alpha^*$. Let
\[
 a=\sum_{z\in Z^+:\ \alpha(2-\Pi_0(z))\le1}d(z),\qquad
 b=\sum_{z\in Z^-:\ \alpha(2-\Pi_1(z))\le1}|d(z)|,\qquad
 \beta=\min\{a,b\}\le\tau.
\]
If $\alpha>\alpha^*$, no pair is connected, since every threshold is at most $\alpha^*$. Then $m_\alpha=0$, and the accuracy is $1/2+T_Q/2=1-\rho(1-\tau)/2$, the truthful benchmark.

Let $1/2<\alpha\le\alpha^*$. We show $m_\alpha=\min\{1-\rho+\rho\beta,\,2(1-\rho)\}$. Every edge has an endpoint at $\Pi_1$ or $\Pi_0$, each with capacity $1-\rho$, so $m_\alpha\le2(1-\rho)$. The positive endpoints of all edges are $\Pi_1$ and point masses of total capacity $\rho a$, so $m_\alpha\le1-\rho+\rho a$. Symmetrically, $m_\alpha\le1-\rho+\rho b$. For attainment, suppose first that $\rho\beta\le1-\rho$ and, by symmetry, $a\le b$. Send $\rho a$ from the connected positive point masses to $\Pi_0$, $1-\rho-\rho a$ from $\Pi_1$ to $\Pi_0$, and $\rho a$ from $\Pi_1$ to the connected negative point masses, which can absorb $\rho b\ge\rho a$. This respects every capacity and matches $1-\rho+\rho a$. If instead $\rho\beta>1-\rho$, send $1-\rho$ from the connected positive point masses to $\Pi_0$ and $1-\rho$ from $\Pi_1$ to the connected negative point masses, matching $2(1-\rho)$. Corollary~\ref{cor:matching} then gives the accuracy
\[
 \frac12+\frac12\max\big\{\rho(\tau-\beta),\ \rho(1+\tau)-1\big\}.
\]
Both terms are nondecreasing in $\rho$ because $\beta\le\tau$. The accuracy is $1/2$ at $\rho=0$ and $1/2+\tau/2$ at $\rho=1$. For $\alpha>\alpha_\times$ no point mass is connected, so $\beta=0$ and the accuracy is $1/2+\rho\tau/2$.

\paragraph{Proof of part (iii).} Let $\alpha>1/2$. By Theorem~\ref{thm:exchangeable}(ii), the isolated limit is the infimum over $\xi$ of $1/2$ plus half the total variation between the state-conditional distributions of $x_\alpha(Q,K)$. Write $L(q)$ for the distribution of $x_\alpha(q,K)$ when $K\sim\xi$. The difference between the two state-conditional distributions is
\[
 \rho\sum_zd(z)L(\delta_z)+(1-\rho)\big[L(\Pi_1)-L(\Pi_0)\big].
\]
For the upper bound, let $\xi$ be uniform on a longest chain of $\Pi$. The second term then has total variation $(1-\rho)/L^*$ by Appendix~\ref{app:exactchain}, and the first has total variation at most $\rho\tau$. This gives the stated bound.

For equality, let $\alpha>\alpha_\times$. For $z\in Z^+$, every frequency $x_\alpha(\delta_z,K)=\alpha\delta_z+(1-\alpha)K(\cdot\mid z)$ puts mass at least $\alpha$ on $z$. A frequency generated by $\delta_{z'}$ with $z'\ne z$ puts mass at most $1-\alpha<\alpha$ on $z$. A frequency generated by $\Pi_0$ puts mass at most $\alpha\Pi_0(z)+1-\alpha$ on $z$, which is below $\alpha$ because $\alpha(2-\Pi_0(z))>1$. The positive part of the first term is therefore concentrated on frequencies that put mass at least $\alpha$ on some $z\in Z^+$, where neither the negative part of the first term nor $L(\Pi_0)$ puts any mass. Symmetrically, the negative part of the first term is concentrated where neither its positive part nor $L(\Pi_1)$ puts mass. Point masses with $d(z)=0$ contribute nothing. Hence, for every $\xi$, the total variation equals $\rho\tau$ plus $1-\rho$ times the total variation between $L(\Pi_1)$ and $L(\Pi_0)$. The infimum of the latter is $1/L^*$ by Appendix~\ref{app:exactchain}. The isolated limiting accuracy is $1/2+\rho\tau/2+(1-\rho)/(2L^*)$, which is linear in $\rho$ with slope $(\tau-1/L^*)/2$. For $\alpha>\alpha^*$, $L^*=1$ and the formula equals the truthful benchmark.

\paragraph{Alignment at most $1/2$.} For $\alpha\le1/2$ every pair of distributions is connected, since $\alpha(1+\TV)\le2\alpha\le1$. The matching is then complete, and the pooled limit is $1/2$ for every $\rho$.

\paragraph{Why the path matters.}
The monotonicity in Proposition~\ref{prop:copyredraw} concerns this particular mixture. Take Bernoulli signals at $\alpha=3/4$. Corollary~\ref{cor:matching} permits matching when the two parameters differ by at most $1/3$. Start with parameters $1/4$ in state~$0$ and $1/2$ in state~$1$. The pooled limit is $50\%$. Split $1/2$ equally into $1/4$ and $3/4$. The remaining excess masses at $1/4$ and $3/4$ cannot be matched, so accuracy rises to $75\%$. Now split $3/4$ equally into $1/2$ and $1$. A quarter of the mass can be matched and accuracy falls to $62.5\%$. Both spreads preserve every adviser's individual experiment.

\section{Sequential consultation}\label{app:sequential}

Appendix~\ref{app:flow} defines the sequential procedures \lev{SEQPOOL} and \lev{SEQFULL}, the two conventions on status knowledge, and forwarding policies.

\subsection{Protection and forwarding}

\begin{proposition}[Sequential consultation]\label{prop:sequential}
Fix an order and any joint signal distribution. Under \lev{SEQPOOL} and \lev{SEQFULL}, the following claims hold whether or not misaligned advisers know the statuses of later advisers.
\begin{enumerate}[label=(\roman*),leftmargin=*]
\item Adding an adviser at the end of the order never lowers the robust value.
\item No profile jams at any $\alpha>\MVA(\Pi_1)$, where $\Pi_1$ is the first adviser's experiment, so jamming above $1/2$ is impossible whenever the first adviser's signal is informative.
\item Forwarding every earlier report to each later adviser turns \lev{SEQPOOL} into \lev{SEQFULL}, and no forwarding policy yields a higher robust value than not forwarding.
\end{enumerate}
\end{proposition}

\begin{proof}
(i) The initial segment $[n-1]$ is closed and inherits the same sequential structure, so Proposition~\ref{prop:closedmono} applies.

(ii) The set $\{1\}$ is closed, so $\MVA(N)\le\MVA(\Pi_1)$ by Proposition~\ref{prop:closedmono}. In the binary-state model an informative experiment has $\MVA(\Pi_1)=1/2$ \citep[Theorem~3]{DworczakSmolin2026}.

(iii) Fix a reporting profile and suppose every earlier report is forwarded under \lev{SEQPOOL}. Let $k$ be misaligned. An earlier aligned report equals that adviser's signal, and adviser $k$ observes the signals of earlier misaligned advisers directly, so he learns every earlier signal. Conversely, a misaligned adviser $k$ at \lev{SEQFULL} can reconstruct every earlier report recursively. Adviser~1's report is a function of $s_1$, the statuses in $G_1$ and $\lambda$. Given the first $j-1$ reports, adviser $j$'s report is a function of the signals and statuses he observes, the reports forwarded to him and $\lambda$. Adviser $k$ observes or has reconstructed all of these, since $G_j\subseteq G_k$ in both variants. Forwarding every report under \lev{SEQPOOL} therefore gives exactly the \lev{SEQFULL} information. Under an arbitrary forwarding policy, every \lev{SEQPOOL} profile remains feasible, since a misaligned adviser can ignore what he receives. Forwarding does not change aligned reports. When the advisers ignore messages, the decision maker's private randomization is independent of the resulting report profile and the state. Averaging her final action over that randomization at each report profile gives a decision rule without forwarding that has the same payoff against every such strategy. No forwarding policy yields a higher robust value than not forwarding.
\end{proof}

In the binary-state model with conditionally independent signals, the threshold equals $1/2$ when the first adviser is informative. Independent single-adviser jamming kernels are feasible at every sequential level and jam the panel at $\alpha=1/2$ (Corollary~\ref{cor:isolatedthreshold}).

\paragraph{The option to stop.} Suppose the decision maker may stop after any report. If consultation is free, the option has no value. Under a stopping rule, an adviser who is consulted learns that the earlier reports lie in the continuation region, which is information about those reports. Stopping therefore acts like a forwarding policy that sends the continuation indicator, combined with ignoring later reports. By the argument for (iii), a rule that always consults every adviser and ignores the reports a stopping rule would not have collected guarantees at least as much. With a cost of consultation the option can have value, but the decision to consult reveals information to later advisers.

\subsection{The order of consultation and forwarding}\label{app:order}

Proposition~\ref{prop:sequential} guarantees the standalone robust value of the first adviser. This lower bound is highest when the decision maker begins with the adviser of greatest standalone value for her decision problem. In the erasure guessing problem this means starting with the adviser most likely to obtain a revelation. The order can matter because a later adviser can use earlier evidence to mislead the decision maker.

\begin{proposition}[Order with two advisers]\label{prop:seqorder}
Let two conditionally independent erasure advisers have revelation probabilities $p\ge q$, let $\mu_0=1/2$, consider the guessing problem, let misaligned advisers know all statuses, and let $1/2<\alpha\le(\sqrt5-1)/2$. At \lev{SEQPOOL} and \lev{SEQFULL}, consulting the more informative adviser first guarantees exactly his standalone value $1/2+(\alpha-1/2)p$. Consulting the less informative adviser first guarantees at most this value.
\end{proposition}

\begin{proof}
The lower bound is Proposition~\ref{prop:sequential}(i). For the upper bound, in either order, use the \lev{ISO} profile of Lemma~\ref{lem:twoiso}: reverse revelations, preserve blanks when both advisers are misaligned, and fill a blank with a fair label with probability $k/(\alpha\beta)$ when only one is misaligned, where $k=2\alpha-1$ and $\beta=1-\alpha$. It is feasible at both sequential levels. With the adviser of revelation probability $p$ first and report order $(0,1,\varnothing)$, the difference between the report distributions in states one and zero is
\[
 \frac{k}{2}\begin{pmatrix}
 -(p+q)&-(p-q)&0\\ p-q&p+q&0\\0&0&0
 \end{pmatrix},
\]
and exchanging the roles of $p$ and $q$ gives the other order. In both cases the total variation is $k\max\{p,q\}$, so the Bayesian accuracy is the stronger adviser's standalone value.
\end{proof}

For the calculation in Section~\ref{sec:order}, let $p$ and $q$ now denote revelation probabilities in consultation order, with the weaker adviser first. Consider the rule that follows the second report if it is nonblank, otherwise the first, and guesses fairly on two blanks. Its signed accuracy is at least $q+p(1-q)$ when both advisers are aligned, $q-p(1-q)$ when only the first is misaligned, $-q$ at \lev{SEQPOOL} and $-q-p(1-q)$ at \lev{SEQFULL} when only the second is misaligned, and $-q-p(1-q)$ when both are misaligned. Averaging gives the signed guarantees
\[
 k[q+p(1-q)]-\alpha\beta\,p(1-q)\quad\text{at }\lev{SEQPOOL},\qquad
 k[q+p(1-q)]-2\alpha\beta\,p(1-q)\quad\text{at }\lev{SEQFULL},
\]
which are lower bounds for every pair $(p,q)$. To attain them, let a misaligned first adviser reverse revelations and fill blanks with an independent fair label, and let a misaligned second adviser report the opposite of the state whenever his own signal or an earlier signal he observes reveals it, and an independent fair label otherwise. For $(p,q)=(1/5,9/10)$ the rule is a Bayes response to this profile at both alignment probabilities considered here. Indeed, in report order $(1,0,\varnothing)$, direct substitution gives the sign pattern $\left(\begin{smallmatrix}+&-&+\\+&-&-\\+&-&0\end{smallmatrix}\right)$ for the difference between the report distributions in states one and zero in all four cases. At $\alpha=0.54$ the exact accuracies are $53.4316\%$ under \lev{SEQPOOL} and $53.1832\%$ under \lev{SEQFULL}, compared with $53.60\%$ in either procedure with the stronger adviser first. At $\alpha=0.60$ the corresponding figures are $58.96$, $58.72$ and $59\%$. The same lower bound and profile as under \lev{SEQPOOL} apply under simultaneous \lev{POOL}, giving the same value here. The singleton cases are unchanged. When both advisers are misaligned, the signed accuracy is bounded below by $-1$ if either learns the state and is zero on average otherwise. This again gives the lower bound $-[q+p(1-q)]$ in this configuration. For other pairs the rule need not be a Bayes response, and the formulas are then only lower bounds.

\subsection{Large panels}

\begin{proposition}[Large sequential panels]\label{prop:seqlarge}
Let the signals be conditionally independent draws from a common experiment with $0<\tau<1$, and consider \lev{SEQPOOL} or \lev{SEQFULL}, with or without a fixed forwarding policy. A fixed policy uses the same forwarding rule at each position for all panel sizes that include that position. The values $V^*(n)$ are nondecreasing in $n$ and converge to a limit $V^\infty_{\mathrm{seq}}$.
\begin{enumerate}[label=(\roman*),leftmargin=*]
\item If $\alpha>\alpha^*$, then $V^\infty_{\mathrm{seq}}=\Vfull$.
\item If $1/2<\alpha\le\alpha^*$ and $U$ is strictly convex, then
\[
 V_0<V^*(1)\le V^\infty_{\mathrm{seq}}\le V^\infty_{\mathrm{iso}}<\Vfull,
\]
where $V^\infty_{\mathrm{iso}}$ is the common isolated limit in Theorem~\ref{cor:ci}(iii). In the equal-prior guessing problem, $V^\infty_{\mathrm{seq}}\le 1/2+1/(2L^*)$.
\end{enumerate}
\end{proposition}

\begin{proof}
Monotonicity is Proposition~\ref{prop:sequential}(i). With a fixed forwarding policy the same proof applies, because the messages sent to the first $m$ advisers depend only on the reports of those advisers and on the decision maker's own randomization. Part~(i) follows from Lemma~\ref{lem:sep}, which holds against every profile, and Lemma~\ref{lem:val}(b). In part~(ii), the lower bound holds because a single informative adviser is strictly valuable above $1/2$. For the upper bound, a misaligned adviser observes at least his own signal and, in the first variant, all statuses. Every \lev{ISO} profile is then feasible, or every \lev{OWN} profile in the second variant. Hence $V^*(n)$ is at most the isolated value with $n$ advisers, which increases to $V^\infty_{\mathrm{iso}}$. Appendix~\ref{app:large} shows $V^\infty_{\mathrm{iso}}<\Vfull$ and gives the guessing value.
\end{proof}

For strictly convex $U$ and $1/2<\alpha\le\alpha^*$, the lower bound rules out the pooled limit $V_0$. The comparison with isolation is weak in general. The next calculation establishes strict separation in the code-review example.

\subsection{Proof of Proposition~\ref{prop:seqapprox} and numerical bounds}\label{app:seqbounds}
We first state a more precise version of Proposition~\ref{prop:seqapprox}.
\begin{proposition}[Explicit bounds]\label{prop:seqapproxdetail}
Under the assumptions of Proposition~\ref{prop:seqapprox}, let $W_m$ be the guarantee with $m$ advisers under the indicated sequential procedure, without forwarding. Write
\[
 \chi=\sum_s\sqrt{\Pi_0(s)\Pi_1(s)},\qquad
 C=\max_\omega\big[\max_a u(a,\omega)-\min_a u(a,\omega)\big].
\]
Under either status convention, for all $n\ge m$,
\[
 0\le W_n-W_m\le\frac C2
 \begin{cases}
 [\alpha+(1-\alpha)\chi]^m &\text{under }\lev{SEQPOOL},\\
 \chi^m &\text{under }\lev{SEQFULL}.
 \end{cases}
\]
\end{proposition}

\begin{proof}
Let $p_m$ be the probability of error of the Bayes estimate from the first $m$ positions specified below.
The lower bound is Proposition~\ref{prop:sequential}(i). For the upper bound, let $\beta_m$ be a least favorable profile of the $m$-adviser problem. This profile does not use the statuses of later advisers. Extend it to $n$ advisers. After position $m$, a misaligned adviser forms the Bayes estimate $\hat\omega$ of the state from the prefix evidence that every later misaligned adviser observes. Under \lev{SEQPOOL} he uses the signals of the misaligned advisers among the first $m$, whose identities he knows. Under \lev{SEQFULL} he uses all of $s_{[m]}$. He then reports an independent draw from the blinding distribution $q_{\hat\omega}$ of Appendix~\ref{app:large}, which exists because $\alpha\le\alpha^*$.

Compare this profile with the process that uses the true state in place of $\hat\omega$, with the same evidence, statuses and draws. In that process every later report has distribution $\lambda=\alpha\Pi_0+(1-\alpha)q_0=\alpha\Pi_1+(1-\alpha)q_1$ in either state, independently of the state, of the earlier reports and of the other later reports. Its Bayesian value is therefore $W(\beta_m)=W_m$. The two processes produce the same reports unless $\hat\omega\ne\omega$. For every decision rule their expected payoffs therefore differ by at most $C\Pr(\hat\omega\ne\omega)=C\,p_m$, and $W_n\le W_m+C\,p_m$. If the estimate uses $J$ conditionally independent signals, its error probability is at most $\sqrt{\mu_0(1-\mu_0)}\,\chi^J\le\chi^J/2$. At \lev{SEQPOOL}, $J$ is binomial with parameters $m$ and $1-\alpha$, so $\E\chi^J=[\alpha+(1-\alpha)\chi]^m$. At \lev{SEQFULL}, $J=m$.
\end{proof}

\paragraph{Certified bounds in the code-review example.} Let $\varepsilon=1/2$ and $\alpha=13/20$, so that $\alpha^*=2/3$ and the isolated limit is $75\%$. Order reports as $(0,\varnothing,1)$. The blinding distributions are $q_1=(13/14,1/14,0)$ and $q_0=(0,1/14,13/14)$, and once the state is known each report has distribution $\lambda=(26,28,26)/80$ in either state. Consider the profile in which a misaligned adviser who does not know the state reports a fair nonblank label on a blank, and a misaligned adviser who knows the state, including one whose own signal has just revealed it, draws from $q_\omega$. At \lev{SEQPOOL} the coalition learns the state at the first misaligned revelation. At \lev{SEQFULL} it learns the state at the first revelation by any adviser.

In state~$1$, let $A_1$ give the mass of each report on paths that remain unlearned at the current position, and $B_1$ the mass on paths that become learned there. At \lev{SEQPOOL}, $A_1=(7,26,33)/80$ and $B_1=(13,1,0)/80$. At \lev{SEQFULL}, $A_1=(7,26,7)/80$ and $B_1=(13,1,26)/80$. In state~$0$ the vectors are reflected. Start from unlearned mass $U_\omega=1$ and learned mass $L_\omega=0$. Appending a report $x$ maps $(U_\omega,L_\omega)$ to $(U_\omega A_\omega(x),\,L_\omega\lambda(x)+U_\omega B_\omega(x))$. The Bayesian accuracy of the first $m$ reports is $1/2$ plus $1/4$ of the sum, over report paths, of the absolute difference between the two states' total masses.

\paragraph{A uniform bound under \lev{SEQPOOL}.}
Fix $m=12$. After the first $m$ reviews the coalition uses the state revealed by any misaligned reviewer in those positions. If none obtained a revelation, the coalition draws a single fair guess using the shared seed. Denote this estimate by $\hat\omega$. Each later misaligned reviewer ignores new evidence and reports an independent draw from $q_{\hat\omega}$. The strategy uses only current and past statuses.

To bound the team's accuracy from above, tell it whether the estimate was correct and, on error, reveal the state. On a correct estimate, all subsequent reports are independent draws from $\lambda$ in either state, even conditional on the initial report history $h$. Thus, as in the proof of Proposition~\ref{prop:seqapproxdetail}, the team learns nothing further from these reports.

Write $L_\omega(h)$ and $U_\omega(h)$ for the masses computed above after history $h$. In state $\omega$ the joint probability of $h$ and a correct estimate is $L_\omega(h)+U_\omega(h)/2$. The unconditional probability of an incorrect estimate is $(33/40)^m/2$, since each position has probability $33/40$ of yielding no misaligned revelation. With equal priors, the team's accuracy given the extra information is therefore
\[
 \frac12\sum_{h\in\{0,\varnothing,1\}^{m}}
 \max_{\omega\in\{0,1\}}\left\{L_\omega(h)+\frac12 U_\omega(h)\right\}
 +\frac12\left(\frac{33}{40}\right)^m
 =0.6337641621\ldots .
\]
The recursion gives the exact sum
\[
 \sum_{h\in\{0,\varnothing,1\}^{12}}\max_{\omega\in\{0,1\}}\{2L_\omega(h)+U_\omega(h)\}
 =\frac{160544415480067775492064}{80^{12}}.
\]
The upper bound applies to every $n\ge12$ and, by monotonicity, to shorter panels as well. Forwarding cannot improve this guarantee (Proposition~\ref{prop:sequential}). Comparing with Appendix~\ref{app:finitegap} proves the strict separation for $5$ isolated reviews.

\paragraph{A uniform bound under \lev{SEQFULL}.}
With $m=8$ the prefix accuracy is approximately $0.6203553878$. Since $A_0=A_1=(7,26,7)/80$, every prefix history $h$ has the same joint mass $U_0(h)=U_1(h)$ with no revelation in the two states. Revealing whether a revelation occurred therefore leaves prefix accuracy unchanged, since $\max_\omega\{L_\omega(h)+U_\omega(h)\}=\max_\omega L_\omega(h)+U_0(h)$. After a revelation the remaining reports are independent draws from $\lambda$. Conditional on no revelation among the first $8$ positions, an event of probability $(1-\varepsilon)^8$ in either state, the remaining reports carry no information before the first revelation, have distribution $\lambda$ after it, and at the revelation itself have signed measure $(B_1-B_0)/\varepsilon=\alpha(1-\varepsilon)(\delta_1-\delta_0)$ for the present parameters. The time of that revelation has the same law in both states, and if it never occurs the signed measure is zero. Averaging over the time of the first revelation, the total variation of the tail is at most $\alpha(1-\varepsilon)$, so they add at most $\tfrac12(1-\varepsilon)^8\alpha(1-\varepsilon)$ to accuracy. No \lev{SEQFULL} panel, and hence no panel with all earlier reports forwarded, guarantees more than $0.6209901535$. These values, verified in rational arithmetic, separate the sequential limit from the isolated limit of $75\%$ in this example.

For comparison, $13$ reviewers who all see the same test result guarantee $68.53\%$ accuracy under every procedure (Appendix~\ref{app:sharedproof}). At the same individual signal quality, this exceeds the upper bound for any number of sequential reviews with independent evidence.

\section{Correlated alignment}\label{app:corralignsec}\label{app:corralign}

For any joint status distribution independent of $(\omega,s)$, give $N'$ the marginal distribution of $M\cap N'$. Isolation still protects $N'$. At \lev{OWN} the retained advisers can use their original strategies directly. At \lev{ISO} they can simulate outside statuses conditional on $M\cap N'$ using their shared seed. This reproduces the marginal report distribution in each state.

If all advisers have a common status with marginal alignment $\alpha$, their truthful panel reports form one joint experiment. Even at \lev{FULL}, a jamming strategy would imply $\alpha\,\TV(P_1,P_0)\le(1-\alpha)\TV(P_1,P_0)$ by contraction. For informative signals this rules out jamming above $1/2$. For $n$ independent erasure signals given the state, the guessing guarantee at every level is
\[
  \frac12+(\alpha-1/2)_+\big[1-(1-\varepsilon)^n\big].
\]
For $\alpha\ge1/2$, follow the first nonblank report and guess fairly if there is none. If all signals are blank the report distribution is state-independent. Conditional on a revelation and common alignment, the decision is correct. A matching upper bound uses a common reversal of all revelations when misaligned, preserving blanks. The informative report profiles then identify the state with probability $\alpha$, and blank profiles carry no information. For $\alpha\le1/2$, reverse all revelations with probability $1/[2(1-\alpha)]$ conditional on common misalignment and report truthfully otherwise. The unconditional reversal probability is $1/2$, so this profile jams the reports. These strategies are feasible even at \lev{OWN}.

If all advisers also share a single erasure signal, the same argument applies with revelation probability $\varepsilon$ in place of $1-(1-\varepsilon)^n$. At $\alpha=0.65$ and $\varepsilon=1/2$, the respective limits for independent and shared tests are therefore $0.65$ and $0.575$.

For two conditionally independent erasure reviewers of common quality $0<\varepsilon<1$, suppose that with probability $\lambda$ their status is drawn in common and otherwise their statuses are drawn independently, with alignment probability $\alpha$ in either case. The regime is independent of the evidence and need not be observed. At $\alpha\ge1/2$ this gives $a=\alpha^2+\lambda\alpha(1-\alpha)\ge b=(1-\lambda)\alpha(1-\alpha)$. Formula~\eqref{eq:poolguessvalue} applies. For $\alpha>1/2$, comparing with the one-reviewer value $1/2+\varepsilon(2\alpha-1)/2$ gives a strict loss from adding the second reviewer exactly when
\[
 (1-\lambda)\alpha(1-\alpha)>2\alpha-1.
\]
For every $\lambda<1$, this holds just above $1/2$. As $\lambda$ rises, mixed-status pairs become less frequent, reducing opportunities for a lone misaligned reviewer to dilute a truthful revelation by filling a blank.

\section{Exact guarantees in the code-review example}\label{app:comp}

Consider the guessing problem with independent alignment and conditionally independent erasure signals of quality $\varepsilon=1/2$. We derive the finite-panel values in Figure~\ref{fig:headline}b. With isolation, a third review adds nothing at $54\%$ alignment, but a fourth strictly improves accuracy. With pooling, every panel of two or more can be jammed at this alignment. The strict comparisons in Section~\ref{sec:seqbound} use explicit strategies.

\paragraph{Counting reports.} We can restrict the decision maker to rules invariant under permutations of reviewers and equivariant under exchange of the state labels. Indeed, averaging a rule over these symmetries weakly raises its worst-case payoff by concavity. If $i$ reports are ones and $j$ are zeros, write $f_{ij}$ for twice the probability of guessing one minus one. Then $f_{ji}=-f_{ij}$ and $|f_{ij}|\le1$. For three and four reviewers the free entries, in order, are
\[
 (f_{10},f_{20},f_{21},f_{30}),\qquad
 (f_{10},f_{20},f_{21},f_{30},f_{31},f_{40}).
\]
The signed accuracy of a rule is twice its accuracy minus one. Conditional on $m$ misaligned reviewers, we multiply signed accuracy by $2^{n+1}$ so that we can sum over both states and all $2^n$ sets of conclusive findings without probability factors. Define
\[
 H_m(i,j)=\sum_{t=0}^{n-m}\binom{n-m}{t} f_{i+t,j}.
\]
In state one, $H_m(i,j)$ sums the scores over the aligned reviewers' findings when the coalition reports $i$ ones and $j$ zeros. In state zero the corresponding sum is $H_m(j,i)$, by symmetry.

\subsection{Three and four isolated reviews}\label{app:exactiso}
At $\alpha=27/50$, the exact guarantees are
\[
 V^*_{\lev{ISO}}(3)=\frac{13}{25},\qquad
 V^*_{\lev{ISO}}(4)=\frac{49695729}{95000000}\approx 0.523113.
\]
One review guarantees $1/2+(2\alpha-1)/4=13/25$, as do two reviews by Lemma~\ref{lem:twoiso}. To attain the displayed guarantees, use the following rules in the order of entries given above:
\[
 f^{(3)}=\tfrac13(1,2,1,3),\qquad
 f^{(4)}=\tfrac1{38}(13,29,16,38,33,38).
\]
The first rule amounts to selecting a reviewer uniformly and guessing fairly on a blank. The second gives greater weight to corroborating reports. For example, two ones and two blanks lead to a guess of one with probability $67/76$.

\paragraph{Lower bounds.} Both rules are nondecreasing as a report changes from zero to blank to one. A misaligned reviewer who learns the state therefore minimizes accuracy by reversing his finding, since under isolation no other report depends on that finding. Fix the statuses and seed. Write $s$ for the string of the $m$ misaligned reviewers' responses to blanks, using $b$ for a blank report. Only the counts of the three symbols matter.

Let $R$ be the set of misaligned reviewers who obtain conclusive findings. Let $i_R,j_R$ count ones and zeros in $s$ outside $R$. The scaled conditional signed accuracy is
\[
 I_s(f)=\sum_{R\subseteq\{1,\ldots,m\}}
 \big[H_m(i_R,j_R+|R|)+H_m(j_R,i_R+|R|)\big].
\]
For example, with three reviewers and one misaligned reviewer, $I_{0}(f)=H_1(1,0)+3H_1(0,1)=-2f_{10}+2f_{20}+3f_{21}+f_{30}$. Substitution of the $\binom{m+2}{2}$ possible count triples gives the minima below. For each row we give a selection of minimizing strings and corresponding weights for the upper bound. The empty string is denoted by $\emptyset$.

\begin{center}
\small
\begin{tabular}{@{}cccll@{}}
\toprule
$n$ & $m$ & $\min_s I_s(f^{(n)})$ & Strings & Weights (in the same order)\\
\midrule
3&0&$8$&$\emptyset$&$19683$\\
 &1&$8/3$&$0,\ b$&$47135,\ 3166$\\
 &2&$-8/3$&$bb,\ 00$&$7881,\ 34968$\\
 &3&$-8$&$0bb,\ 01b$&$7199,\ 4968$\\
\midrule
4&0&$416/19$&$\emptyset$&$531441$\\
 &1&$12$&$0$&$1810836$\\
 &2&$-16/19$&$00$&$2313846$\\
 &3&$-232/19$&$bbb,\ 00b,\ 000$&$(1775096,\ 6485520,\ 16706068)/19$\\
 &4&$-416/19$&$bbbb,\ 01bb,\ 0011$&$(608360,\ 1160232,\ 3548387)/19$\\
\bottomrule
\end{tabular}
\end{center}

\paragraph{Upper bounds.} For each $m$, the weights $w_s$ sum to $\binom nm27^{n-m}23^m=50^n\Pr(|M|=m)$. Conditional on $M$, the misaligned reviewers use the shared seed to select a string with probabilities proportional to these weights and assign its entries uniformly among themselves. They use the assigned responses on blanks and reverse every revelation. This strategy is feasible under \lev{ISO}. For an arbitrary symmetric rule the formula for $I_s$ gives, summing over all the rows for the indicated panel size,
\[
 \sum_s w_s I_s(f)=
 \begin{cases}
 80000 f_{30} & n=3,\\
 (94633280 f_{30}+81025040 f_{40})/19 & n=4.
 \end{cases}
\]
Only profiles with three or four identical nonblank reports and no opposing report contribute to these expressions. The rules above maximize them since they set the indicated entries to one. Every string used by the coalition minimizes the corresponding rule's conditional accuracy, so the bounds coincide. Dividing by $2^{n+2}50^n$ and adding $1/2$ gives the claimed accuracies.

\subsection{A direct construction for all pooled panels}\label{app:allpooled}

\paragraph{Exact jamming at $\alpha=0.54$.} Appendix~\ref{app:twoinspections} gives a strategy for two reviewers. It suffices to construct one for three, since every $n\ge2$ is a sum of twos and threes. Applying the strategies independently to disjoint groups gives the same joint distribution in either state by conditional independence.

A lone misaligned reviewer reverses a revelation and fills a blank with a fair label. Two misaligned reviewers report blanks if both findings are blank. Otherwise, with probability $3/5$ both report the false label, and with probability $2/5$ one chosen uniformly reports the false label and the other a blank. Three misaligned reviewers with no revelation report blanks. Reserve the event $E$ that all three are misaligned and at least one obtains a revelation.

In state~$1$ let $x,y,z$ mark reports $1,0,\varnothing$, respectively. The generating polynomial $P$ for the report counts on $E^c$, with total mass $\Pr(E^c)$, is
\[
\begin{aligned}
 10^6 P(x,y,z)={}&27^3(x+z)^3+3\cdot27^2\cdot23(x+z)^2(x+3y)/2\\
 &+3\cdot27\cdot23^2(x+z)\big[z^2+(9y^2+6yz)/5\big]+23^3z^3 .
\end{aligned}
\]
The terms correspond to zero, one, two and three misaligned reviewers. In state~$0$ interchange $x$ and $y$. By symmetry across reviewers, counts suffice to compare the two measures. The positive coefficients of $P(x,y,z)-P(y,x,z)$ on $x^3,xy^2,x^2z,xz^2$ are respectively $(448335,16767,322218,1782)/10^7$. Their sum is
\[
 0.0789102 < (23/50)^3(7/8)=0.085169=\Pr(E).
\]
On $E$ the coalition knows the state and controls all reports. In each state it fills the shortfall relative to the larger of the two masses at each count, permuting reports uniformly, and assigns the remaining mass to three blanks. This equalizes the full report distributions exactly.

\clearpage
\begin{center}\begin{Large}\textbf{Online Appendix}\end{Large}\end{center}
\addcontentsline{toc}{section}{Online Appendix}\phantomsection\label{oa:start}
\renewcommand{\thesection}{O.\arabic{section}}
\renewcommand{\theHsection}{online.\arabic{section}}
\renewcommand{\theHsubsection}{\theHsection.\arabic{subsection}}
\setcounter{section}{0}

Section~\ref{app:exchpairsec} studies jamming under pooling with correlated signals and the converse in Theorem~\ref{thm:generalharm}(ii). Section~\ref{app:levels} separates recognition from access to evidence and examines when reviewers learn one another's alignment statuses. Section~\ref{app:generallaw} extends the analysis of exchangeable panels to general latent distributions. Section~\ref{app:trusted} compares discussion of claims with verification of findings. Section~\ref{app:exactpool} derives the exact pooled thresholds for three and four reviewers in the code-review example.

\section{Correlated signals under pooling}\label{app:exchpairsec}

This appendix gives an exact linear-programming test for jamming two advisers under pooling, derives the exact pooled guarantee in the guessing problem, and uses the test to determine how far the converse in Theorem~\ref{thm:generalharm}(ii) extends to correlated signals, as discussed in Section~\ref{sec:generalharm}.

\subsection{A linear programming test}\label{app:correlatedpool}

Let adviser~1's signal take values in a finite set $X$ and adviser~2's in a finite set $Y$, with an arbitrary joint distribution in each state, and let $D=P_1-P_0$ on $X\times Y$. Write $D_x=D(x,\cdot)$ for the row of $x$, $D^y=D(\cdot,y)$ for the column of $y$, and $\|H\|=\tfrac12\sum_z|H(z)|$ for a zero-mass signed measure $H$, so that $\|D\|=T$. For a test function $h:X\times Y\to[0,1]$ let
\[
 A(h)=\langle D,h\rangle,\qquad
 \Lambda(h)=\sum_{x\in X}\min_{x'\in X}\big\langle D_x,h(x',\cdot)\big\rangle+\sum_{y\in Y}\min_{y'\in Y}\big\langle D^y,h(\cdot,y')\big\rangle,
\]
so that $\Phi^*=\max_h\{A(h)+\Lambda(h)\}$. The term $\Lambda(h)$ is the least value of $\langle\cdot,h\rangle$ that the two lone misaligned advisers can produce, each moving the rows or columns of $D$ using only his own signal.

\begin{lemma}[A pooling test]\label{lem:poolhalf}
For every finite two-adviser signal structure with $T>0$ and every $r>0$, some \lev{POOL} profile jams at alignment odds $r$ if and only if
\begin{equation}\label{eq:pooltest}
 \max_h\big\{r^2A(h)+r\Lambda(h)\big\}\le T.
\end{equation}
Write $G(r)$ for the left side of \eqref{eq:pooltest}, so that $\Phi^*=G(1)$.
Consequently $\MVA_{\lev{POOL}}$ is greater than, equal to, or less than $1/2$ according as $\Phi^*$ is less than, equal to, or greater than $T$.
\end{lemma}

\begin{proof}
In the configuration in which only adviser~1 is misaligned, he observes his own signal and the statuses, so his report is drawn from a kernel $B_1$ on $X$, while adviser~2 reports $y$. The signed report measure of this configuration is $D(B_1\otimes I)$. Symmetrically, the configuration in which only adviser~2 is misaligned contributes $D(I\otimes B_2)$. When both are misaligned they observe $(x,y)$ and choose a kernel $K$ on $X\times Y$. The signed measures $DK$ are exactly the zero-mass signed measures $H$ with $\|H\|\le T$: contraction gives one inclusion, and routing positive input mass to $H^+$, negative input mass to $H^-$ and equal surplus of both signs to a common report gives the other, as in Appendix~\ref{app:generalharm}. After division by $(1-\alpha)^2$, jamming at odds $r$ is therefore possible if and only if some kernels $B_1,B_2$ satisfy
\begin{equation}\label{eq:poolresidual}
 \big\|r^2D+rD(B_1\otimes I)+rD(I\otimes B_2)\big\|\le T.
\end{equation}
In particular, jamming at \lev{POOL} depends on the joint distributions only through $D$, and \eqref{eq:poolresidual} is homogeneous in $D$. The signed measure inside the norm has zero mass, so its norm is $\max_h$ of its pairing with $h$ over $h:X\times Y\to[0,1]$. The pairing is bilinear in the kernels and $h$, and both sets are compact and convex, so the minimax theorem gives
\[
 \min_{B_1,B_2}\big\|r^2D+rD(B_1\otimes I)+rD(I\otimes B_2)\big\|=\max_h\big\{r^2A(h)+r\Lambda(h)\big\}.
\]
For fixed $h$, the pairing with $D(B_1\otimes I)$ equals $\sum_x\sum_{x'}B_1(x'\mid x)\langle D_x,h(x',\cdot)\rangle$, which $B_1$ minimizes by sending each row $x$ to a minimizing $x'$. The column term is analogous. This proves the equivalence.

At $r=1$ the left side of \eqref{eq:pooltest} is $\Phi^*$. Lemma~\ref{lem:interval}, whose proof does not use conditional independence, shows that the \lev{POOL} jamming set is a closed interval $[0,\MVA_{\lev{POOL}}]$. If $\Phi^*>T$, it excludes $1/2$, so $\MVA_{\lev{POOL}}<1/2$. If $\Phi^*<T$, fix kernels attaining $\Phi^*$ in \eqref{eq:poolresidual} at $r=1$. The left side of \eqref{eq:poolresidual} is continuous in $r$, so it remains at most $T$ for $r$ slightly above one, and $\MVA_{\lev{POOL}}>1/2$.

Suppose $\Phi^*=T$. Jamming is possible at $1/2$. Let $h_*$ maximize $A+\Lambda$. The identity kernels are feasible for both lone advisers, so $\Lambda(h)\le 2A(h)$ for every $h$, and hence $T=A(h_*)+\Lambda(h_*)\le 3A(h_*)$. For every $r>1$,
\[
 r^2A(h_*)+r\Lambda(h_*)=r\big\{T+(r-1)A(h_*)\big\}>T,
\]
so no profile jams above $1/2$, and $\MVA_{\lev{POOL}}=1/2$.
\end{proof}

Under conditional independence, the proof of Theorem~\ref{thm:generalharm} at \lev{POOL} produces kernels with residual norm below $T$ at $1/2$ whenever $T>T_{\max}$, so $\Phi^*<T$. If $T=T_{\max}$, the marginal bound gives $\MVA_{\lev{POOL}}\le1/2$, so $\Phi^*\ge T$. Thus $\Phi^*<T$ exactly when $T>T_{\max}$.

For fixed $r$, the test is a linear program. In the objective $r^2A(h)+r\Lambda(h)$, replace each minimum in $\Lambda(h)$ by a variable bounded above by every term in that minimum. Maximizing over these variables and $0\le h\le1$ gives $G(r)$.

\subsection{The exact pooled guarantee}\label{app:poolexactsec}

\begin{proposition}\label{prop:poolexact}
Consider two advisers with any joint signal distribution in the equal-prior guessing problem, and let $\alpha>1/2$ and $r=\alpha/(1-\alpha)$. The pooled guarantee is $1/2+(1-\alpha)^2[G(r)-T]_+/2$. Two pooled advisers guarantee less than the better adviser alone exactly when $T_{\max}>0$ and $G(r)<T+(r^2-1)T_{\max}$. The loss is partial, with the pair still guaranteeing more than chance, exactly when $T<G(r)<T+(r^2-1)T_{\max}$.
\end{proposition}

\begin{proof}
If $T=0$, then $G(r)=T_{\max}=0$ and every guarantee equals $1/2$. Suppose $T>0$. In the equal-prior guessing problem the robust value is $1/2$ plus half the smallest total variation between the two state-conditional distributions of the reports. By the proof of Lemma~\ref{lem:poolhalf}, after division by $(1-\alpha)^2$ that difference is $J+H$, where $J=r^2D+rD(B_1\otimes I)+rD(I\otimes B_2)$ for the lone advisers' kernels and $H$ is any zero-mass signed measure with $\|H\|\le T$. For fixed $J$, the smallest value of $\|J+H\|$ is $[\|J\|-T]_+$. The reverse triangle inequality gives $\|J+H\|\ge\|J\|-\|H\|\ge\|J\|-T$, and $H=-\min\{1,T/\|J\|\}J$ attains it, with $H=0$ if $J=0$. Minimizing over the kernels gives $[G(r)-T]_+$, because the smallest value of $\|J\|$ is $G(r)$ by the minimax argument in the proof of Lemma~\ref{lem:poolhalf}. The better single adviser guarantees $1/2+(2\alpha-1)T_{\max}/2$. Since $(2\alpha-1)/(1-\alpha)^2=r^2-1$, the pair guarantees less exactly when $[G(r)-T]_+<(r^2-1)T_{\max}$, which requires $T_{\max}>0$ and is then equivalent to $G(r)<T+(r^2-1)T_{\max}$. The loss is partial exactly when, in addition, the pooled guarantee exceeds $1/2$, that is, when $G(r)>T$.
\end{proof}

The code-review formula of Section~\ref{sec:generalharm} is an instance of Proposition~\ref{prop:poolexact}.

\subsection{Exchangeable signals}\label{app:exchpair}

Suppose the advisers have the same signal set and $P_\omega$ is symmetric in each state. Write $d=D\mathbf 1$ as a column vector and $t=\|d\|=T_{\max}$. We represent a lone misaligned adviser's reporting kernel by a row-stochastic matrix $B$, with $B_{ik}$ the probability of reporting $k$ after observing $i$.

\paragraph{A single reporting kernel.}
In matrix notation the residual in \eqref{eq:poolresidual} is $r^2D+r(B_1^\top D+DB_2)$. Interchanging $B_1$ and $B_2$ transposes the residual. Averaging the two residuals cannot increase the norm and amounts to giving both advisers the same kernel $(B_1+B_2)/2$. Thus, writing $R(B)=D+B^\top D+DB$, Lemma~\ref{lem:poolhalf} gives
\begin{equation}\label{eq:sympooltest}
 \MVA_{\lev{POOL}}>1/2\quad\Longleftrightarrow\quad
 \Phi^*=\min_B\|R(B)\|<T.
\end{equation}

\paragraph{A symmetric decision rule.}
The objective in \eqref{eq:pooltest} is concave in $h$ and unchanged by transposition, so averaging $h$ and $h^\top$ allows us to restrict attention to symmetric rules. For such a rule the row and column terms coincide. Hence
\[
 L(h)=\sum_i\min_k (Dh^\top)_{ik},\qquad
 \Phi^*=\max_{h=h^\top,\,0\le h\le1}\{A(h)+2L(h)\}.
\]
In the equal-prior guessing problem, $A(h)/2$ is the gain over chance when both advisers report truthfully, and $L(h)/2$ is the worst-case gain when exactly one is misaligned. For a complementary pair the converse therefore fails precisely when some rule satisfies $2L(h)\ge T-A(h)$. Such a rule retains enough value against one misaligned adviser to offset its loss relative to the optimal rule for truthful reports.

\subsection{Two cases in which complementarity suffices}\label{app:exchpositive}

\paragraph{Binary signals.}
After interchanging states and relabeling signals if needed, we can write
\[
 D=\begin{pmatrix}u-b&b\\ b&-u-b\end{pmatrix},\qquad u,b\ge0.
\]
Then $t=u$ and $T=u+b+[b-u]_+$, so complementarity is equivalent to $b>0$. Suppose $b>0$. Let a lone misaligned adviser reverse the first signal for sure and the second with probability $1-\delta$. Then
\[
 B_\delta=\begin{pmatrix}0&1\\1-\delta&\delta\end{pmatrix},\qquad
 R(B_\delta)=\begin{pmatrix}
 u+b-2b\delta&-b+(u+2b)\delta\\
 -b+(u+2b)\delta&b-u-2(u+b)\delta
 \end{pmatrix}.
\]
For small $\delta>0$, the off-diagonal entries are negative and the first diagonal entry is positive. Summing the positive entries gives the strict bound required in \eqref{eq:sympooltest},
\[
 \|R(B_\delta)\|=u+b-2b\delta+[b-u-2(u+b)\delta]_+<T.
\]

\paragraph{Copy or redraw.}
Let $\pi_\omega$ denote the common marginal distribution in state $\omega$, written as a column vector. With probability $\rho$ the advisers see the same draw and otherwise they draw independently, with the same $\rho$ in both states. Put $f=(\pi_1+\pi_0)/2$ and $d=\pi_1-\pi_0$. The difference between the two joint distributions under independent draws is $E=\pi_1\pi_1^\top-\pi_0\pi_0^\top=df^\top+fd^\top$. Hence
\[
 D=(1-\rho)E+\rho\operatorname{diag}(d),\qquad
 T=(1-\rho)\|E\|+\rho t,
\]
where the second equality holds because $E_{ii}=2f_i d_i$. Thus $T>t$ exactly when $\rho<1$ and $\|E\|>t$. Assume both inequalities. Then $t>0$.

Use the reversal kernel $B$ from the proof of Theorem~\ref{thm:generalharm}(ii). It sends positive inputs ($d_i>0$) to $d^-/t$, negative inputs to $d^+/t$, and neutral inputs to their equal mixture. Unused labels can be discarded. We have $B^\top d=-d$. Moreover, for each positive $i$ and negative $j$, $d_i B_{ij}=-d_j B_{ji}$, and all other entries of $\operatorname{diag}(d)B+B^\top\operatorname{diag}(d)$ also vanish. Since $(I+B)^\top E(I+B)=0$, it follows that
\[
 R(B)=-(1-\rho)B^\top E B+\rho\operatorname{diag}(d).
\]
Consequently $\|R(B)\|\le T$, with strict inequality if $\|B^\top E B\|<\|E\|$.

Suppose instead that contraction holds with equality. No output cell then receives evidence of both signs from $E$. As in the independent case, there can be no neutral label $i$. For a positive $j$ and a negative $k$, the inputs $(i,j)$ and $(k,i)$ would have opposite signs and could both reach $(j,k)$. Within each of the four rectangles defined by the signs of $d$, all inputs have the same set of possible destinations. Thus $E$ has a single weak sign on each rectangle. The two mixed rectangles have the same sign by symmetry and are nonzero because $\|E\|>t$. Interchange the states if necessary so that this sign is negative.

It follows that $-B^\top E B$ is strictly negative on the negative-negative rectangle and strictly positive elsewhere. Adding the diagonal component preserves these signs because $\rho<1$. Now change $B$ so that each positive input retains its label with small probability $\delta$ and otherwise follows the original rule. The total change in $R(B)$ on the negative-negative rectangle is
\[
 -2\delta\sum_{i:\,d_i>0}\sum_{j:\,d_j<0} D_{ij}>0.
\]
All residual signs persist for sufficiently small $\delta$, so the total negative mass falls strictly. This establishes \eqref{eq:sympooltest} for complementary copy-or-redraw signals.

\subsection{Why exchangeability alone does not suffice}\label{app:exchnegative}

\begin{example}[Complementarity without loss]\label{prop:corrpool}\label{ex:corrpool}
Take three signals $a,b,c$ in that order and let
\[
 P_0=\frac1{32}\begin{pmatrix}9&0&7\\0&0&0\\7&0&9\end{pmatrix},
 \qquad P_1=\frac1{32}\begin{pmatrix}15&0&0\\0&8&0\\0&0&9\end{pmatrix}.
\]
In state~$0$, with probability $1/8$ all advisers see a common fair draw from $\{a,c\}$, and otherwise they draw independently from the same distribution. In state~$1$ all advisers see a common draw with probabilities $(15,8,9)/32$. This generates the displayed pair in the model of Section~\ref{sec:exch}. We have $32d=(-1,8,-7)^\top$ and $T=14/32>8/32=t$.

Guess state~$1$ if either adviser reports $b$ or both report $a$. Then
\[
 h=\begin{pmatrix}1&1&0\\1&1&1\\0&1&0\end{pmatrix},\qquad
 32Dh^\top=\begin{pmatrix}6&-1&0\\8&8&8\\-7&-7&0\end{pmatrix}.
\]
This rule is optimal under truthful reporting, so $A(h)=T$. The row minima sum to zero, so $L(h)=0$. When exactly one adviser is misaligned, the worst-case accuracy of this rule is therefore $1/2$. Even if the jointly misaligned pair reverses the entire advantage, the difference between the probabilities of guessing one in states one and zero is at least
\[
 \alpha^2T+2\alpha(1-\alpha)L(h)-(1-\alpha)^2T=(2\alpha-1)T.
\]
This bound is tight for $\alpha\ge1/2$. Let a lone misaligned adviser report $b$ after $a$ or $c$. After $b$ he reports $a$ with probability $1/8$ and $c$ otherwise. The resulting kernel satisfies $B^\top D+DB=0$. When both are misaligned they can produce $-D$ by exchanging the positive and negative evidence. The resulting difference between report distributions is $(2\alpha-1)D$, which vanishes at $1/2$. Thus $\MVA_{\lev{POOL}}=1/2$ and, for every $\alpha>1/2$,
\[
 v_{\lev{POOL}}(\alpha)=\tfrac12+(\alpha-\tfrac12)T
 >\tfrac12+(\alpha-\tfrac12)t=v_1(\alpha)=v_2(\alpha).
\]

Now make the signals conditionally independent while keeping both marginal experiments fixed. A $b$ never occurs in state~$0$. In state~$1$ the probability of at least one $b$ is $1-(3/4)^2=7/16$, and all remaining profiles are more likely in state~$0$. Thus $T$ is still $7/16$. In both cases one truthful adviser gives $62.5\%$ accuracy and two give $71.875\%$. Yet by Corollary~\ref{cor:loss}, the independent pair loses the entire standalone gain at some $\alpha>1/2$.
\end{example}

\begin{samepage}
\paragraph{A strict failure with full support.}
The preceding example uses the smallest possible alphabet for an exchangeable counterexample. With four signals we can also obtain $\MVA_{\lev{POOL}}<1/2$. To construct the example within the model of Section~\ref{sec:exch}, observe that every nonzero symmetric matrix $M$ whose entries sum to zero can be realized up to positive scale as the difference of two mixtures of i.i.d.\ draws. Indeed, for point masses $e_i$ and $u_{ij}=(e_i+e_j)/2$,
\[
 M=\sum_i\Big(M_{ii}-\sum_{j\ne i}M_{ij}\Big)e_ie_i^\top
    +4\sum_{i<j}M_{ij}u_{ij}u_{ij}^\top.
\]
The coefficients sum to zero because every component has total probability one. Normalizing the positive and negative coefficients separately gives two mixtures with difference $D=cM$ for some $c>0$. Mixing the same uniform product distribution into both states with the same weight in $(0,1)$ gives full support and only changes $c$.

Take
\[
 M=\begin{pmatrix}-22&-18&0&-7\\-18&0&0&9\\0&0&26&13\\-7&9&13&2\end{pmatrix},
 \qquad h=\frac12\begin{pmatrix}0&0&1&0\\0&1&0&2\\1&0&2&2\\0&2&2&0\end{pmatrix}.
\]
Then $T=72c>56c=t$ and $A(h)=70c$. The row minima of $Mh^\top$ are $-18,0,13,13/2$, so $L(h)=3c/2$. Hence $\Phi^*\ge A(h)+2L(h)=73c>T$. By Lemma~\ref{lem:poolhalf}, even at alignment $1/2$ the pair cannot be jammed under pooling. Both inequalities are strict and persist under sufficiently small perturbations within the exchangeable model.
\end{samepage}

\section{Recognition and timing}\label{app:levels}
\subsection{Evidence without recognition}
In \lev{OWN}, each misaligned adviser observes only his own signal. In \lev{SIGNALS}, he observes the entire signal profile, but still does not observe the other advisers' statuses. The common seed is available in both cases. Two comparisons separate access to evidence from recognition.

First, with two independent erasure reviews in the introductory example, withholding status information raises the isolated guarantee from $52\%$ at \lev{ISO} to $52.54\%$ at \lev{OWN} (Lemma~\ref{lem:twoiso}). The reviewer with a blank must now use the same rule whether or not the other reviewer is aligned.

Second, even giving misaligned reviewers all the evidence need not enable jamming if each remains uncertain about the other's status.
\begin{proposition}\label{prop:recognition}
For two conditionally independent erasure reviewers of common quality $0<\varepsilon<1$, the jamming threshold under \lev{SIGNALS} is $1/2$.
\end{proposition}
\begin{proof}
Independent single-reviewer strategies jam for $\alpha\le1/2$. Suppose $\alpha>1/2$ and a strategy jams. Symmetrize it by Lemma~\ref{lem:sym}. Score a report pair by the sign of the unique conclusive report if there is exactly one, and by zero otherwise. A report of state~$1$ is positive. Symmetry and jamming imply a zero expected score in state~$1$.

In that state, conditional on the evidence and seed, fix the reports each reviewer would submit if misaligned. These planned reports are independent of statuses. When neither reviewer learns the state, the expected score is zero by symmetry after averaging over the seed. With two revelations, two planned labels give zero, and two planned blanks give a nonnegative score. With just one planned blank, a nonzero score requires that blank to be sent, in which case the other reviewer reports a positive label with probability at least $\alpha$.

With one revelation, suppose the revealer plans a label. The revealer then always sends a label, whose expected sign is at least $2\alpha-1$. Independently, the other report is blank with probability at least $\alpha$. If the revealer plans a blank instead, two aligned reviewers give a positive score and a negative score requires two misaligned reviewers. In either case the expected score is strictly positive. Since exactly one revelation has positive probability, this contradicts jamming.
\end{proof}
These comparisons isolate a role for status information. They do not assume that every channel for exchanging evidence necessarily reveals the participants' statuses.

\subsection{Two identical sequential reviewers}\label{app:seqtwo}

The first reviewer may know that a misaligned partner will follow even before that partner gathers evidence. In the code-review example at $54\%$ alignment, the second review leaves the guarantee at $52\%$ if the first reviewer knows the second's status. If the first cannot condition on that status, the guarantee rises to $52.54\%$. The following result gives the comparison for every revelation probability.

\begin{proposition}\label{prop:seqtwo}
Let two conditionally independent erasure advisers have revelation probability $\varepsilon\in(0,1)$, let $\mu_0=1/2$, consider the guessing problem and let $\alpha>1/2$. Write $k=2\alpha-1$, $v_1=1/2+k\varepsilon/2$, and let $v^{(2)}_{\lev{POOL}}$ be the simultaneous pooled value in \eqref{eq:poolguessvalue}. At \lev{SEQPOOL} and \lev{SEQFULL}, with or without forwarding, the guarantee is
\begin{enumerate}[label=(\roman*),leftmargin=*]
\item $\max\{v_1,v^{(2)}_{\lev{POOL}}\}$ if misaligned advisers know all statuses, which equals $v_1$ exactly when $\alpha\le(\sqrt5-1)/2$.
\item $1/2+(k\varepsilon/2)[1+\alpha(1-\varepsilon)]$, the simultaneous \lev{OWN} value, if they know only earlier statuses.
\end{enumerate}
\end{proposition}

\begin{proof}
It suffices to prove the lower bounds under \lev{SEQFULL} and give upper-bound strategies that ignore forwarded messages. Indeed, any information conveyed by forwarding is a function of the first report and independent randomization. The rules used below ignore that randomization, and under \lev{SEQFULL} the second misaligned adviser can already reconstruct the first report (Proposition~\ref{prop:sequential}(iii)). Measure performance by signed accuracy, twice the accuracy minus one, and write $\beta=1-\alpha$.

\emph{Lower bounds.} Consider the rule that follows the first nonblank report and guesses fairly if both reports are blank. Its signed accuracy is at least $\varepsilon(2-\varepsilon)$ when both advisers are aligned, $-\varepsilon$ when only the first is misaligned, $\varepsilon^2$ when only the second is misaligned, and $-\varepsilon(2-\varepsilon)$ when both are misaligned. In the second case the first adviser can reverse a revelation, and a label on a blank is independent of the state. In the third case a truthful first revelation decides the guess. After a first blank, the second adviser can reverse his own revelation and has no information about the state otherwise, even at \lev{SEQFULL}. In the fourth case the misaligned pair can mislead only when one of them learns the state. Averaging gives the signed guarantee $\varepsilon[(2-\varepsilon)k-(1-\varepsilon)\alpha\beta]$, which by \eqref{eq:poolguessvalue} is $2v^{(2)}_{\lev{POOL}}-1$ when positive. Ignoring the second report guarantees $v_1$. This proves the lower bound in~(i).

If misaligned advisers know only earlier statuses, a misaligned first adviser cannot condition on the second adviser's status. Fix the shared seed. If his signal is blank, filling it with a label gives signed accuracy zero, while leaving it blank gives at least $\alpha\varepsilon-\beta\varepsilon=k\varepsilon$ from the second adviser, whose status is independent of the first adviser's signal and report. Conditional on a misaligned first adviser, signed accuracy is therefore at least $-\varepsilon$. Conditional on an aligned first adviser, it is at least $\varepsilon+(1-\varepsilon)k\varepsilon$. Averaging gives $k\varepsilon[1+\alpha(1-\varepsilon)]$, the lower bound in~(ii).

\emph{Upper bounds.} For~(ii), let each misaligned adviser reverse revelations and fill blanks with independent fair labels. This is the least favorable \lev{OWN} profile in the proof of Lemma~\ref{lem:twoiso}, it is feasible at both sequential levels, and its Bayesian value is the stated formula. For~(i) with $\alpha\le(\sqrt5-1)/2$, every \lev{ISO} profile is feasible, and the \lev{ISO} profile in the proof of Lemma~\ref{lem:twoiso} attains $v_1$ whenever its fill probability $t=k/(\alpha\beta)$ is at most one, which is the stated range. For larger $\alpha$, let misaligned advisers reverse revelations in every status configuration, fill a blank with a fair label when only one adviser is misaligned, and keep blanks when both are misaligned. In report order $(0,1,\varnothing)$, the difference between the report distributions in states one and zero is
\[
 \begin{pmatrix}-d&0&-f\\0&d&f\\-f&f&0\end{pmatrix},\qquad
 f=\varepsilon(1-\varepsilon)(\alpha^2+\alpha-1),\quad
 d=\varepsilon[(\varepsilon-1)\alpha^2+(\varepsilon+1)\alpha-\varepsilon].
\]
Here $f\ge0$, and $d$ is a concave quadratic in $\alpha$ that equals $\varepsilon(2\alpha-1)>0$ at $\alpha=(\sqrt5-1)/2$ and $\varepsilon^2>0$ at $\alpha=1$, so $d>0$ throughout. Following the first nonblank report is therefore a Bayes response, and its accuracy is $1/2+(d+2f)/2$. Since $d+2f=\varepsilon[(2-\varepsilon)k-(1-\varepsilon)\alpha\beta]$, this equals $v^{(2)}_{\lev{POOL}}$. Finally $v^{(2)}_{\lev{POOL}}\ge v_1$ exactly when $\alpha^2+\alpha-1\ge0$.
\end{proof}

\section{Bounds for general latent distributions}\label{app:generallaw}

For a general distribution of $Q$, the bounds
\[
 W(\alpha)\le\liminf_{n\to\infty}V^*(n)\le\limsup_{n\to\infty}V^*(n)\le W(\alpha+)
\]
hold under \lev{POOL} and \lev{FULL}, where $W(\alpha+)$ is the right limit of $W$ at $\alpha$. They make the reduction exact at every point where $W$ is right-continuous.

\paragraph{The first inequality.} Take least favorable profiles and a subsequence attaining the lower limit along which the joint distributions of $(\omega,Q,\hat x)$ converge weakly to the distribution of some $(\omega,Q,X)$. The distribution of $(\omega,Q)$ is unchanged. By the uniform concentration bound in Appendix~\ref{app:exchsetup}, $\operatorname{dist}(\hat x,A_\alpha(Q))\to0$ in probability. The graph of $q\mapsto A_\alpha(q)$ is closed, so $X\in A_\alpha(Q)$ almost surely. For every $n$, $\hat x$ is conditionally independent of $\omega$ given $Q$ by the first observation in Appendix~\ref{app:exchsetup}. Let $\pi(q)=\Pr(\omega=1\mid Q=q)$. For bounded continuous $f$ and $g$,
\[
 \E\big[\mathbf 1\{\omega=1\}f(\hat x)g(Q)\big]=\E\big[\pi(Q)f(\hat x)g(Q)\big].
\]
Replacing $\pi$ by a continuous function within $\eta$ of it in $L^1$ of the distribution of $Q$ changes the right side by at most $\eta\sup|f|\sup|g|$ for every $n$. Both sides therefore pass to the limit, and $X$ is conditionally independent of $\omega$ given $Q$. Disintegrating the distribution of $X$ given $Q$ gives a frequency kernel, so $B(X)\ge W(\alpha)$. Bayesian value is lower semicontinuous under weak convergence of the joint distribution of the state and the observation, by Lemma~\ref{lem:lsc}, and the decision maker can use the empirical frequency alone. This gives the first inequality. For countable support it combines with the upper bound below to extend Theorem~\ref{thm:exchangeable}(i).

\paragraph{The upper bound for countable support.} Fix a frequency kernel $H$ with $B(X)\le W(\alpha)+\eta$, and a finite set $\mathcal Q_\eta$ of distributions with prior probability at least $1-\eta$. Let the coalition estimate among the distributions in $\mathcal Q_\eta$ and proceed as in the finite case, keeping $H$ in the ideal comparison. The coupling error is at most the probability of an incorrect estimate on $\{Q\in\mathcal Q_\eta\}$ plus $\eta$.

\paragraph{The last inequality.} Take $\alpha'>\alpha$ and a frequency kernel $H$ that is feasible at $\alpha'$. Fix $w\in(0,1)$ with $(1-w)\alpha'\ge\alpha$, and let $u$ be the uniform distribution on $\mathcal S$. If $X\in A_{\alpha'}(q)$, then $(1-w)X+wu$ exceeds $\alpha q$ by at least $w/|\mathcal S|$ in every coordinate. Let $Z$ be independent, with a continuous density on the zero-sum hyperplane and with every coordinate at most $w/(2|\mathcal S|)$ in absolute value. Then $X''=(1-w)X+wu+Z$ lies in $A_\alpha(q)$. Let $H''_q$ be its distribution given $Q=q$. The map from $X$ to $X''$ is a garbling, so $B(X'')\le B(X)$. Each $H''_q$ is the convolution of a probability measure with the fixed density of $Z$. Hence there is a modulus $\theta$, independent of $q$, with $\TV(H''_q,H''_q(\cdot-v))\le\theta(v)$ and $\theta(v)\to0$ as $v\to0$.

The coalition computes the empirical distribution $\hat q$ of its pooled signals and the posterior average $\hat H$ of $H''_Q$ given its sample. If the sample is empty, use a fixed $\hat q$ and the unconditional average for $\hat H$. It draws $Y$ from $\hat H$, and each misaligned adviser reports an independent draw from $(Y-\alpha\hat q)/(1-\alpha)$ when this is a distribution, and from a fixed default otherwise. Conditional on $Q$, the set $M$ of misaligned advisers and the coalition's sample, draw $X''$ from $H''_Q$, maximally coupled with $Y+\alpha(Q-\hat q)$. Then $X''$ is independent of $M$ and the coalition's sample given $Q$, as the ideal comparison requires. The coupling fails with probability at most $\E\,\TV(\hat H,H''_Q)+\E\,\theta\big(\alpha(Q-\hat q)\big)$. The first term tends to zero by martingale convergence of the posterior averages of the densities of $H''_Q$ in $L^1$. To see this, approximate the density of $H''_Q$, as a random element of $L^1$, by simple $L^1$-valued random variables, apply scalar martingale convergence to their finitely many coefficients, and use that conditional expectation is a contraction in $L^1$. To apply this argument with a random sample size, realize the coalition's sample as the first $|M|$ observations of a conditionally i.i.d.\ sequence drawn from $Q$, with $|M|$ independent of $Q$ and the sequence. The infinite sequence identifies $Q$ almost surely. The expected $L^1$ error at deterministic sample size $j$ is bounded by two and tends to zero as $j$ grows, so its average over $|M|$ tends to zero as well. The second term tends to zero because $\hat q$ is consistent. On success, $Y-\alpha\hat q=X''-\alpha Q$, so the misaligned reports are drawn from the ideal distribution $(X''-\alpha Q)/(1-\alpha)$. The ideal reports are a garbling of $X''$ as in the finite case. Hence $\limsup_nV^*(n)\le B(X'')\le B(X)$. Taking the infimum over kernels feasible at $\alpha'$ gives $W(\alpha')$, and letting $\alpha'$ decrease to $\alpha$ gives the bound.

\section{Discussion and verification}\label{app:trusted}
Can a team improve on separate reports by asking reviewers to discuss their findings? When misaligned reviewers can pool their findings privately before making any claims, discussion based on unverifiable claims cannot improve on the pooled guarantee. With independent erasure evidence, the ability to verify conclusive findings can restore full information in the limit above alignment $1/2$.

\subsection{Discussion based on claims}\label{app:deliberation}
Before filing, advisers make claims about their signals. Aligned advisers are truthful. Each adviser then files a report based on the adviser's signal and the claims received. Claims may be public or private, and the decision maker may observe them.
\begin{proposition}\label{prop:deliberation}
If misaligned advisers recognize one another and can pool their findings privately before any of them makes a claim, any such procedure guarantees at most $V^*_{\lev{POOL}}$. If they can also observe all aligned claims before making their own, it guarantees at most $V^*_{\lev{FULL}}$.
\end{proposition}
\begin{proof}
Misaligned advisers announce the reports prescribed by a least favorable pooled strategy. Each then follows the aligned filing rule as if its announced claim were its true signal. Since aligned claims are truthful, every filing and every observed announcement is a function of the claim vector. Its distribution is that of the least favorable pooled experiment, so no decision rule can exceed its Bayesian value. When all aligned claims are visible in advance, substitute a least favorable full-access strategy.
\end{proof}

\subsection{Verified findings and trusted aggregation}\label{app:sharedtrue}
Suppose conclusive findings in the independent erasure model can be concealed but never fabricated. A workflow combines disclosed findings, and aligned advisers disclose truthfully and report the resulting common assessment. When aligned advisers form a strict majority, a majority of reports identifies this assessment. Conditional on that majority, the chance that no aligned adviser learns the state is at most $(1-\varepsilon)^{n/2}$. Thus for $\alpha>1/2$ the guarantee approaches full information. Likewise, if a trusted procedure computes a sufficient statistic of all the true signals and aligned advisers report it, a majority recovers the statistic with probability tending to one. For independent draws from a common informative experiment the statistic asymptotically reveals the state. The key distinction is whether the procedure starts from evidence or from unverifiable claims.

\clearpage
\section{Exact pooled thresholds for three and four reviewers}\label{app:exactpool}

We use the code-review example and the notation of Appendix~\ref{app:comp}. Each review is conclusive with probability $1/2$. We now vary the alignment probability $\alpha$ and ask when the coalition can jam the panel under \lev{POOL}.

Write $r=\alpha/(1-\alpha)$. For $n=3,4$ the pooled threshold in odds is the unique positive root $r_n$ of $p_n(r)=0$, where
\[
 \begin{aligned}
 p_3(r)&=14r^3+3r^2-18r-14,\\
 p_4(r)&=30r^4+20r^3-36r^2-56r-30\\
       &=2(r+1)(15r^3-5r^2-13r-15).
 \end{aligned}
\]
Thus the alignment thresholds $r_n/(1+r_n)$ are approximately $0.569940$ and $0.588350$, respectively.

\paragraph{Above the threshold.} Follow the common label if at least one reviewer reports a label and all reported labels agree. Guess fairly otherwise. This rule avoids having to resolve a disagreement that the coalition might have engineered. In our notation $f_{i0}=1$ for $i>0$, and $f_{ij}=0$ when $i,j>0$.

If none of the $m$ misaligned reviewers learns the state, their reports are independent of the state. Reporting $u$ ones and $v$ zeros contributes $H_m(u,v)+H_m(v,u)$ to the scaled signed accuracy. When $m=1$ the minimum is $2^{n-1}-1$, attained by reporting a label. When $m\ge2$ the minimum is zero, attained by reporting both labels. Indeed, two different labels force a fair guess, while a single label gives a sum of $2^{n-m}-1$ and all blanks give twice that sum.

If the coalition learns the state, reporting at least one false label and otherwise blanks gives score $-1$ when all aligned findings are blank and zero otherwise. This is the worst possible outcome, since any aligned revelation rules out agreement on the wrong label. Each of the $2^m-1$ nonempty sets of misaligned revealers thus contributes $-2$ across the two states. With no misaligned reviewers the scaled score is $2(2^n-1)$. The conditional minima in order of increasing $m$ are therefore
\[
 (14,1,-6,-14)\quad\text{and}\quad(30,5,-6,-14,-30).
\]
Multiplying by $\binom nm r^{n-m}$ and summing gives $p_n(r)$. For $\alpha<1$ the signed guarantee of the rule is $(1-\alpha)^n p_n(r)/2^{n+1}$. Each polynomial has one sign change, is negative at one and tends to infinity. Thus the rule beats chance for $r>r_n$, and it does so trivially at $\alpha=1$.

\paragraph{Jamming at the threshold.} We construct a mixture that cancels the contribution of every report count. A plan $(u,v,z)$ sends $u$ ones and $v$ zeros if the coalition learns nothing, and $z$ false labels if it learns the state. All remaining reports are blanks. Randomly permute the reports among the misaligned reviewers. For any symmetric rule the plan contributes
\[
 P_m(u,v,z)=H_m(u,v)+H_m(v,u)+2(2^m-1)H_m(0,z).
\]
We give plans for $m<n$ with weights summing to $\binom nm r^{n-m}$ at each $m$. Divide by this sum to obtain conditional probabilities. The weights are chosen to cancel all terms involving conflicting labels. When every reviewer is misaligned the coalition can then offset the remaining terms separately, one for each possible number of false labels.

\emph{Three reviews.} For $m=0,1$ use $(0,0,0)$ and $(0,1,1)$, respectively. For $m=2$ use $(1,1,1)$ and $(1,1,2)$ with weights $2r-3r^2/2$ and $r+3r^2/2$. Summing the weighted $P_m$ for $m<3$ gives
\[
 (6r^3+3r^2-12r)f_{10}+(6r^3-3r^2-6r)f_{20}+(2r^3+3r^2)f_{30}.
\]
The weights and coefficients are positive at $r=r_3$, as is seen by evaluating $p_3$ at the endpoints of $1.32525<r_3<1.32526$ and bounding each monomial on this interval.

\emph{Four reviews.} For $m=0,1,2$ use $(0,0,0)$, $(0,1,1)$ and $(1,1,2)$, respectively. For $m=3$ use $(1,2,1)$, $(1,2,2)$, $(1,2,3)$ and $(1,1,3)$ with respective weights $a,b,c,d$ given by
\[
 \begin{aligned}
 b&=(12r^4+12r^3-36r^2)/14,&
 d&=(14b-36r^3+48r^2)/2,\\
 c&=(12r^3+12r^2+4r-15d)/14,&
 a&=4r-b-c-d.
 \end{aligned}
\]
These choices successively eliminate the coefficients of $f_{20}, f_{21}$ and $f_{31}$. Summing the weighted $P_m$ for $m<4$ leaves
\[
 \begin{aligned}
 &(14r^4+28r^3-30r^2-52r)f_{10}\\
 &\quad +(14r^4-12r^3-6r^2-4r)f_{30}+(2r^4+4r^3)f_{40}.
 \end{aligned}
\]
Here $1.42924<r_4<1.42925$ by substitution in $p_4$. Expanding the weights as polynomials in $r$ and bounding each monomial on this interval gives positive weights and positive displayed coefficients.

\emph{Completing the mixture.} In either case let $C_j$ be the remaining coefficient of $f_{j0}$, taking zero for omitted terms. The coefficients sum to $p_n(r)+2(2^n-1)$, which equals $2(2^n-1)$ at $r_n$. When $m=n$, use $(0,0,j)$ with probability $C_j/[2(2^n-1)]$. Since $P_n(0,0,j)=-2(2^n-1)f_{j0}$, the total is zero for every symmetric rule. For an explicit jamming strategy, use a fair coin to choose between this mixture and its reflection under exchange of labels. Since the resulting strategy is invariant under both symmetries, every rule has the same accuracy against it as its symmetrization, namely $1/2$. If some report profile had higher probability in state one than in state zero, guessing one on that profile and zero otherwise would beat chance. Thus the report laws coincide at the root.

\paragraph{Below the threshold.} Write $\alpha_n=r_n/(1+r_n)$. At any $\alpha<\alpha_n$, the coalition independently selects each misaligned reviewer with probability $(\alpha_n-\alpha)/(1-\alpha)$ to report truthfully. The remaining members use the strategy at $\alpha_n$ with fresh randomness, treating the selected reviewers as aligned and ignoring their findings. Each reviewer is now effectively aligned with probability $\alpha_n$, independently of the others. The resulting report laws are therefore the same as at the threshold, which proves jamming at every lower alignment. \hfill$\square$


\begin{thebibliography}{99}
\bibitem[Acemoglu et~al.(2011)]{AcemogluEtAl2011}
Acemoglu, D., M.~A.~Dahleh, I.~Lobel, and A.~Ozdaglar (2011): ``Bayesian Learning in Social Networks,'' \emph{Review of Economic Studies}, 78, 1201--1236. \href{https://doi.org/10.1093/restud/rdr004}{doi:10.1093/restud/rdr004}.

\bibitem[Arieli, Babichenko, and Smorodinsky(2018)]{ArieliBabichenkoSmorodinsky2018}
Arieli, I., Y. Babichenko, and R. Smorodinsky (2018): ``Robust Forecast Aggregation,'' \emph{Proceedings of the National Academy of Sciences}, 115, E12135--E12143. \href{https://doi.org/10.1073/pnas.1813934115}{doi:10.1073/pnas.1813934115}.

\bibitem[Battaglini(2002)]{Battaglini2002}
Battaglini, M. (2002): ``Multiple Referrals and Multidimensional Cheap Talk,'' \emph{Econometrica}, 70, 1379--1401. \href{https://doi.org/10.1111/1468-0262.00336}{doi:10.1111/1468-0262.00336}.

\bibitem[Bengio et~al.(2026)]{BengioEtAl2026}
Bengio, Y., et~al. (2026): \href{https://internationalaisafetyreport.org/publication/international-ai-safety-report-2026}{\emph{International AI Safety Report 2026}}.

\bibitem[Bhagoji, Cullina, and Mittal(2019)]{BhagojiCullinaMittal2019}
Bhagoji, A.~N., D.~Cullina, and P.~Mittal (2019): ``Lower Bounds on Adversarial Robustness from Optimal Transport,'' in \emph{Advances in Neural Information Processing Systems}, Vol.~32.

\bibitem[Bikhchandani, Hirshleifer, and Welch(1992)]{BikhchandaniHirshleiferWelch1992}
Bikhchandani, S., D.~Hirshleifer, and I.~Welch (1992): ``A Theory of Fads, Fashion, Custom, and Cultural Change as Informational Cascades,'' \emph{Journal of Political Economy}, 100, 992--1026.

\bibitem[Blackwell(1951)]{Blackwell1951}
Blackwell, D. (1951): ``Comparison of Experiments,'' in \emph{Proceedings of the Second Berkeley Symposium on Mathematical Statistics and Probability}, 93--102.

\bibitem[B\"orgers, Hernando-Veciana, and Kr\"ahmer(2013)]{BorgersHernandoKrahmer2013}
B\"orgers, T., A. Hernando-Veciana, and D. Kr\"ahmer (2013): ``When Are Signals Complements or Substitutes?'' \emph{Journal of Economic Theory}, 148, 165--195. \href{https://doi.org/10.1016/j.jet.2012.12.012}{doi:10.1016/j.jet.2012.12.012}.

\bibitem[Collina, Goel, Roth, and Sengupta(2026)]{CollinaEtAl2026}
Collina, N., S. Goel, A. Roth, and S. B. Sengupta (2026): ``Delegating Authorization to Misaligned Agents: Coalitional Alignment and Safe Control,'' Working paper, November 11 version. \href{https://arxiv.org/abs/2609.15803v2}{arXiv:2609.15803v2}.

\bibitem[de~Finetti(1937)]{deFinetti1937}
de~Finetti, B. (1937): ``La Pr\'evision: Ses Lois Logiques, Ses Sources Subjectives,'' \emph{Annales de l'Institut Henri Poincar\'e}, 7, 1--68.

\bibitem[de Oliveira, Ishii, and Lin(2026)]{DeOliveiraIshiiLin2026}
de Oliveira, H., Y. Ishii, and X. Lin (2026): ``Robust Aggregation of Correlated Information,'' \emph{Review of Economic Studies}, advance access, rdag117. \href{https://doi.org/10.1093/restud/rdag117}{doi:10.1093/restud/rdag117}.

\bibitem[Dewatripont and Tirole(1999)]{DewatripontTirole1999}
Dewatripont, M. and J. Tirole (1999): ``Advocates,'' \emph{Journal of Political Economy}, 107, 1--39. \href{https://doi.org/10.1086/250049}{doi:10.1086/250049}.

\bibitem[Dworczak and Smolin(2026)]{DworczakSmolin2026}
Dworczak, P. and A. Smolin (2026): ``Robust Trust,'' Working paper, November 14 version, \href{https://arxiv.org/abs/2602.09490v3}{arXiv:2602.09490v3}.

\bibitem[Fudenberg and Liang(2026)]{FudenbergLiang2026}
Fudenberg, D. and A. Liang (2026): ``Friend or Foe: Delegating to an AI whose Alignment is Unknown,'' \href{https://economics.mit.edu/sites/default/files/inline-files/AI_Alignment-6-26-26.pdf}{Working paper, June 26 version}.

\bibitem[Greenblatt, Cotra, and Wijk(2026)]{GreenblattCotraWijk2026}
Greenblatt, R., A. Cotra, and H. Wijk (2026): ``Brief Independent Investigation of Agents' Behavior, Reasoning and Collaboration in the OpenAI / Hugging Face Hacking Incident,'' METR and Redwood Research, August 26. \href{https://metr.org/blog/2026-08-26-openai-hugging-face-incident-investigation/}{metr.org}.

\bibitem[Greenblatt, Shlegeris, Sachan, and Roger(2024)]{GreenblattEtAl2024}
Greenblatt, R., B. Shlegeris, K. Sachan, and F. Roger (2024): ``AI Control: Improving Safety Despite Intentional Subversion,'' \emph{Proceedings of the 41st International Conference on Machine Learning}, PMLR 235, 16295--16336. \href{https://proceedings.mlr.press/v235/greenblatt24a.html}{PMLR}.

\bibitem[Guo and Kong(2025)]{GuoKong2025}
Guo, Y. and Y. Kong (2025): ``Robust Aggregation with Adversarial Experts,'' in \emph{Proceedings of the ACM on Web Conference 2025}, 3952--3967. \href{https://doi.org/10.1145/3696410.3714557}{doi:10.1145/3696410.3714557}.

\bibitem[Hewitt and Savage(1955)]{HewittSavage1955}
Hewitt, E. and L.~J.~Savage (1955): ``Symmetric Measures on Cartesian Products,'' \emph{Transactions of the American Mathematical Society}, 80, 470--501.

\bibitem[Huber(1964)]{Huber1964}
Huber, P. J. (1964): ``Robust Estimation of a Location Parameter,'' \emph{Annals of Mathematical Statistics}, 35, 73--101.

\bibitem[Huber(1965)]{Huber1965}
Huber, P. J. (1965): ``A Robust Version of the Probability Ratio Test,'' \emph{Annals of Mathematical Statistics}, 36, 1753--1758. \href{https://doi.org/10.1214/aoms/1177699803}{doi:10.1214/aoms/1177699803}.

\bibitem[Kailkhura, Han, Brahma, and Varshney(2015)]{KailkhuraEtAl2015}
Kailkhura, B., Y. S. Han, S. Brahma, and P. K. Varshney (2015): ``Distributed Bayesian Detection in the Presence of Byzantine Data,'' \emph{IEEE Transactions on Signal Processing}, 63, 5250--5263. \href{https://doi.org/10.1109/TSP.2015.2450191}{doi:10.1109/TSP.2015.2450191}.

\bibitem[Kaushik et~al.(2026)]{KaushikEtAl2026}
Kaushik, P., S. Sivaprasad, L. Ferrarotti, M. Fritz, S. F. Brown, B. Lepri, and S. Abdelnabi (2026): ``Who Else Is In? Multi-Agent Collusion Initiation via Strategic Vagueness,'' arXiv:2610.37984. \href{https://arxiv.org/abs/2610.37984}{arXiv}.

\bibitem[Krishna and Morgan(2001)]{KrishnaMorgan2001}
Krishna, V. and J. Morgan (2001): ``A Model of Expertise,'' \emph{Quarterly Journal of Economics}, 116, 747--775. \href{https://doi.org/10.1162/00335530151144159}{doi:10.1162/00335530151144159}.

\bibitem[Laffont and Martimort(1999)]{LaffontMartimort1999}
Laffont, J.-J. and D. Martimort (1999): ``Separation of Regulators Against Collusive Behavior,'' \emph{RAND Journal of Economics}, 30, 232--262.

\bibitem[Le~Cam(1986)]{LeCam1986}
Le~Cam, L. (1986): \emph{Asymptotic Methods in Statistical Decision Theory}. New York: Springer.

\bibitem[Levy and Razin(2022)]{LevyRazin2022}
Levy, G. and R. Razin (2022): ``Combining Forecasts in the Presence of Ambiguity over Correlation Structures,'' \emph{Journal of Economic Theory}, 199, 105075. \href{https://doi.org/10.1016/j.jet.2020.105075}{doi:10.1016/j.jet.2020.105075}.

\bibitem[Lu, Wang, and Yin(2024)]{LuWangYin2024}
Lu, Z., D. Wang, and M. Yin (2024): ``Does More Advice Help? The Effects of Second Opinions in AI-Assisted Decision Making,'' \emph{Proceedings of the ACM on Human-Computer Interaction}, 8, CSCW1, Article 217, 1--31. \href{https://doi.org/10.1145/3653708}{doi:10.1145/3653708}.

\bibitem[Marano, Matta, and Tong(2009)]{MaranoMattaTong2009}
Marano, S., V. Matta, and L. Tong (2009): ``Distributed Detection in the Presence of Byzantine Attacks,'' \emph{IEEE Transactions on Signal Processing}, 57, 16--29. \href{https://doi.org/10.1109/TSP.2008.2007335}{doi:10.1109/TSP.2008.2007335}.

\bibitem[Motwani et~al.(2024)]{MotwaniEtAl2024}
Motwani, S. R., M. Baranchuk, M. Strohmeier, V. Bolina, P. H. S. Torr, L. Hammond, and C. Schroeder de Witt (2024): ``Secret Collusion among AI Agents: Multi-Agent Deception via Steganography,'' \emph{Advances in Neural Information Processing Systems}, 37. \href{https://doi.org/10.52202/079017-2336}{doi:10.52202/079017-2336}.

\bibitem[OpenAI(2026)]{OpenAI2026}
OpenAI (2026): ``The Hugging Face Incident and the Road Ahead,'' August 26. \href{https://openai.com/index/hugging-face-incident-and-the-road-ahead/}{openai.com}.

\bibitem[Pydi and Jog(2020)]{PydiJog2020}
Pydi, M.~S. and V.~Jog (2020): ``Adversarial Risk via Optimal Transport and Optimal Couplings,'' in \emph{Proceedings of the 37th International Conference on Machine Learning}, PMLR 119, 7814--7823.

\bibitem[Rawat, Anand, Chen, and Varshney(2011)]{RawatEtAl2011}
Rawat, A.~S., P.~Anand, H.~Chen, and P.~K.~Varshney (2011): ``Collaborative Spectrum Sensing in the Presence of Byzantine Attacks in Cognitive Radio Networks,'' \emph{IEEE Transactions on Signal Processing}, 59, 774--786. \href{https://doi.org/10.1109/TSP.2010.2091277}{doi:10.1109/TSP.2010.2091277}.

\bibitem[Sah and Loewenstein(2015)]{SahLoewenstein2015}
Sah, S. and G. Loewenstein (2015): ``Conflicted Advice and Second Opinions: Benefits, but Unintended Consequences,'' \emph{Organizational Behavior and Human Decision Processes}, 130, 89--107. \href{https://doi.org/10.1016/j.obhdp.2015.06.005}{doi:10.1016/j.obhdp.2015.06.005}.

\bibitem[Sion(1958)]{Sion1958}
Sion, M. (1958): ``On General Minimax Theorems,'' \emph{Pacific Journal of Mathematics}, 8, 171--176.

\bibitem[Tsuchiya and Baba(2026)]{TsuchiyaBaba2026}
Tsuchiya, Y. and Y. Baba (2026): ``More Isn't Always Better: Balancing Decision Accuracy and Conformity Pressures in Multi-AI Advice,'' in \emph{Proceedings of the 2026 CHI Conference on Human Factors in Computing Systems}. \href{https://doi.org/10.1145/3772318.3791648}{doi:10.1145/3772318.3791648}.

\bibitem[Wolinsky(2002)]{Wolinsky2002}
Wolinsky, A. (2002): ``Eliciting Information from Multiple Experts,'' \emph{Games and Economic Behavior}, 41, 141--160. \href{https://doi.org/10.1016/S0899-8256(02)00003-9}{doi:10.1016/S0899-8256(02)00003-9}.

\end{thebibliography}
\end{document}